\documentclass[journal]{IEEEtran}

\usepackage{amsmath,amssymb,amsthm}
\usepackage{graphicx}
\usepackage{pdfpages}
\usepackage{cite}
\usepackage{algorithm}
\usepackage{algorithmic}
\usepackage{booktabs}
\usepackage{multirow}
\usepackage{xcolor}
\usepackage{url}
\usepackage[hidelinks]{hyperref}

\theoremstyle{plain}
\newtheorem{assumption}{Assumption}
\newtheorem{proposition}{Proposition}
\newtheorem{theorem}{Theorem}
\newtheorem{corollary}{Corollary}
\theoremstyle{definition}
\newtheorem{definition}{Definition}

\newcommand{\Q}{\mathrm{Q}}
\newcommand{\E}{\mathbb{E}}
\newcommand{\Bin}{\mathrm{Bin}}
\newcommand{\pr}{\Pr}
\newcommand{\FNP}{\mathrm{FNP}}
\newcommand{\FAR}{\mathrm{FAR}}
\newcommand{\pct}{\,\%}
\newcommand{\proofidea}{\textit{Proof idea.}\ }

\begin{document}

\title{ConformalEDA: Coverage-Guaranteed ML Predictors and Risk-Controlled Decisions in the Physical Design Flow}
\author{Jeffery Wu\\ \texttt{j.wu.nj2022@gmail.com}}

\maketitle

\begin{abstract}
Learned physical-design predictors are scored by accuracy, but flows act on them through decisions with error rates to budget. Conformal prediction and risk control bound such rates in finite samples, but only over exchangeable units, which in physical-design data are neither samples nor tool runs. Samples form exact-duplicate clusters: on CircuitNet-N14, sample-level calibration of a high-capacity regressor covers new placements at 0.505 instead of 0.90, near the leakage lower bound (0.480). Design families are few: a family-max rule over $K$ exchangeable families unseen in training certifies a new family with confidence at most $K/(K+1)$, and on held-out designs only in-design recalibration restored the interval coverage of trained predictors. A label is a distribution: under $\pm0.5\pct$ clock-period perturbations of fourteen OpenROAD designs, the standard deviation of worst negative slack is 1.1--9.2 times that of the period. We define $(\tau,\alpha)$ label-distribution coverage and a multi-draw calibration that certifies it. Calibrated on these designs, 16 perturbed runs each, with two parameter-free predictors, it certifies $(0.75,0.1)$ for a new design exchangeable with them (threshold: the largest of 14 unit scores), whereas calibration on run averages reaches content 0.75 for slack on only 7 of 14 held-out designs. On 43,200 seed-randomized routing runs that emulate the effect, it meets its target on every counting basis, while single-draw calibration falls below it when units hold one input and draw-averaged calibration on every basis. ConformalEDA holds the per-design false-negative rate of congestion hotspots at 0.091 on CircuitNet-N14 and the false-abort rate at 0.088 in a research flow, against 0.1 budgets.
\end{abstract}


\section{Introduction}
Consider a physical-design team that aborts a run after global placement whenever a learned model predicts that the run will not route. The model's AUC reports how well it ranks runs, not how often the rule kills a run that would have closed, the quantity that decides whether the rule can be switched on. A hotspot predictor that drives cell inflation raises the same question about the true hotspots it will miss on the next design. Learned predictors of routing hotspots and design-rule violations (DRVs)~\cite{xie2018routenet,liang2022drv}, of net length and timing~\cite{xie2021net2,xie2022preplacement} and of doomed runs~\cite{lu2021doomed} are now routine, yet they are evaluated by MAE, $R^2$ and AUC~\cite{huang2021survey,kim2026gnn}, none of which bounds the error rate of a decision.

Conformal prediction (CP) and conformal risk control (CRC) supply such bounds: finite-sample, distribution-free guarantees on the coverage of a prediction set or on the expected loss of a decision~\cite{vovk2005,lei2018,angelopoulos2024crc}, under the single assumption that calibration and test units are exchangeable. Conformal methods have reached manufacturing test, hardware security and lithography metrology~\cite{yin2024vmin,vishwakarma2023trojan,akpabio2021}, but not place-and-route predictors, where the assumption is hardest to meet: a physical-design dataset is produced by sweeping flow settings over a few designs, and every label comes from a long tool run.

Our organizing observation is that the \emph{calibration unit}, not the predictor or the score function, decides whether a conformal guarantee holds in physical design. Neither the sample nor the single run is an exchangeable unit, and three structures of EDA data determine what the unit must be.

\emph{Samples come in clusters of exact duplicates.} The 3818 CircuitNet-N14 samples that we use contain only 1484 distinct inputs, because filler-insertion variants and, as our companion audit found~\cite{leakaudit}, two macro-placement identifiers of one design are bit-identical. A split that ignores this structure places copies of calibration samples in the training set, and a high-capacity regressor calibrated in this way covers new placements at 0.505 instead of the nominal 0.90.

\emph{Designs are few.} A guarantee for a design that contributed no calibration data must treat design families as the exchangeable units, and public datasets contain only a handful. In practice the predictor is also trained on the calibration families, and pooled calibration on four CircuitNet families falls to 0.000 coverage on the worst held-out family.

\emph{The label of a design is itself a distribution.} Run-to-run variation is usually attributed to non-deterministic engines~\cite{liang2022stochastic,jung2021metrics}. In our 146 OpenROAD-flow-scripts (ORFS) runs, however, identical inputs reproduced bit-identical results, and the labels still moved under input perturbations that no designer would distinguish, the inherent noise of EDA tools~\cite{kahng2002noise}. Over fourteen designs, a $\pm0.5\pct$ change of the clock period gives the worst negative slack (WNS) a standard deviation 1.1--9.2 times that of the period and the DRV count a coefficient of variation (CV) of up to 73\pct, and 265\pct{} on sky130/jpeg because of one run, while routed wirelength has a CV below 1.2\pct{} on ten of the designs. Marginal coverage averages this distribution away; the statement a designer can act on is that, with high probability, the interval of a new design contains most of the runs that the flow would produce under such perturbations.

ConformalEDA is a calibration layer that wraps a trained predictor and calibrates over the unit that each guarantee requires: duplicate clusters for intervals and hotspot sets, design families for cross-design statements, and repeated nuisance draws for label distributions. The statistical ingredients are established; our contribution is to determine how they must be applied to physical-design data and what each structure costs. The evidence comes from commercial-tool labels (CircuitNet-N14), from a research flow (MiniFlow) whose seeded router emulates nuisance-induced labels over 43,200 routing runs, and from the ORFS runs. We make four contributions.
\begin{itemize}
\item \textbf{The exact-duplicate cluster is the exchangeable unit.} Unit-level calibration covers every member of a new cluster (Proposition~\ref{prop:group}), whereas leaking a fraction $\rho$ of duplicates into training can lower the coverage of new placements to $(1-\alpha-\rho)/(1-\rho)$ (Proposition~\ref{prop:leak}), 0.480 on CircuitNet-N14, just below the measured coverage. Real-flow runs form duplicate units as well (Section~\ref{sec:res-unit}).
\item \textbf{The number of design families limits cross-design guarantees.} Even for exchangeable families on which the predictor was not trained, a family-max rule over $K$ families certifies a new family with confidence at most $K/(K+1)$ (Proposition~\ref{prop:fam}). On held-out CircuitNet families and ORFS designs, interval calibration without data from the new design fails or degenerates, and only in-design recalibration restores the coverage of these trained predictors (Section~\ref{sec:res-family}).
\item \textbf{Label-distribution coverage for nuisance-induced labels.} The $(\tau,\alpha)$ target requires that, with probability $1-\alpha$, the interval of a new design contain at least a $\tau$ fraction of its label distribution. A multi-draw calibration (DC) certifies it in finite samples from $M>\log\alpha/\log\tau$ label draws per unit (Theorem~\ref{thm:ld}, Corollary~\ref{cor:draws}). On MiniFlow, DC meets the target on every counting basis, whereas single-draw and draw-averaged calibration do not; on ORFS we measure the label distributions and certify $(0.75,0.1)$ from fourteen designs (Section~\ref{sec:res-ld}).
\item \textbf{Risk-controlled flow decisions.} Cast as CRC over cluster units, hotspot selection meets a per-design false-negative budget where pixel-pooled calibration and fixed thresholds do not. Cast as label-conditional calibration, run abort after global placement keeps a false-abort budget of 0.10 while stopping 0.878 of doomed runs (Section~\ref{sec:res-dec}).
\end{itemize}
The evidence has three boundaries (Section~\ref{sec:limits}). On ORFS the label-distribution certificate uses fourteen designs and predictors without fitted parameters, and at $\alpha=0.1$ its threshold is still the largest unit score. The $K/(K+1)$ limit is proved, not tested: in every cross-design experiment the predictor is trained on the calibration families. The hotspot and abort decisions are evaluated on recorded CircuitNet-N14 labels and in MiniFlow, not in a running OpenROAD or commercial flow.

\section{Related Work}
Supplementary Material, Section S8 adds further works.

\paragraph{Learned predictors in physical design}
Routability prediction from placement-stage features is an established task~\cite{xie2018routenet,liang2022drv,xie2021net2,xie2022preplacement}, and CircuitNet~\cite{chai2023circuitnet,jiang2024circuitnet2} supplies public commercial-tool labels. Surveys~\cite{huang2021survey,kahng2018ml} document that such models are evaluated almost always by accuracy, AUC, MAE or $R^2$. A recent analysis of graph neural networks for EDA~\cite{kim2026gnn} names calibration among the failure modes it expects to dominate next, with stage leakage, the proxy-to-signoff gap and design shift. None of these works attaches a finite-sample guarantee to a prediction or to the decision taken on it.

\paragraph{Uncertainty quantification and conformal prediction in design automation}
Uncertainty estimates in EDA have mostly been Bayesian or ensemble-based. Like the deep ensembles~\cite{lakshminarayanan2017}, Monte Carlo (MC) dropout~\cite{gal2016} and heteroscedastic likelihood heads~\cite{nix1994,kendall2017} that serve as our baselines, they carry no finite-sample guarantee. Conformal methods have so far appeared at the edges of the design flow: in manufacturing test~\cite{yin2024vmin}, hardware-Trojan detection~\cite{vishwakarma2023trojan}, line-edge-roughness metrology~\cite{akpabio2021}, circuit-level performance prediction~\cite{wang2026peed} and hardware-aware architecture search~\cite{fayyazi2026marco}. We are not aware of a conformal treatment of physical-design predictors (congestion, design-rule-check (DRC) hotspots, routability, timing) or of place-and-route flow decisions. This rests on searches of bibliographic databases and the web (October 2026), not on an exhaustive survey.

\paragraph{Clustered data and leakage}
Split CP~\cite{vovk2005,lei2018} gives marginal coverage under exchangeability; conformalized quantile regression (CQR)~\cite{romano2019cqr} adapts the interval width, Mondrian CP~\cite{vovk2013} conditions on a discrete category, and weighted CP~\cite{tibshirani2019} corrects for covariate shift. When data are grouped, the group is the exchangeable object. Dunn \emph{et al.}~\cite{dunn2023} and Lee \emph{et al.}~\cite{lee2026hier} develop conformal inference under such hierarchical exchangeability, and Gunter and Wilton~\cite{gunter2024atomic} show for FPGA routing that train/test splits which cut through groups of correlated samples overestimate deployed accuracy. We adopt the hierarchical view: Propositions~\ref{prop:group} and~\ref{prop:fam} apply it to duplicate clusters and to design families. The loss of coverage when exchangeability fails has been bounded through total-variation distances~\cite{barber2023beyond} and for calibration sets contaminated by scores from another distribution~\cite{clarkson2024}. The duplicate-leakage bound of Proposition~\ref{prop:leak} belongs to this family. What we add is the EDA mechanism and its size: duplicates shared between training and calibration have near-zero scores, the extremal case of the bound, and they make up most of a sample-level calibration set in a public benchmark.

\paragraph{Tool noise and labels that are distributions}
Kahng and Mantik~\cite{kahng2002noise} measured the inherent noise of EDA tools as the variation of results under semantically equivalent input perturbations. For non-deterministic engines, Liang \emph{et al.}~\cite{liang2022stochastic} train DRV predictors on the stochasticity of the labels, and METRICS2.1~\cite{jung2021metrics} discusses run-to-run variation in OpenROAD~\cite{ajayi2019openroad} flows. These works treat noise in tool assessment or in training; we treat it in calibration, where it changes the coverage target itself. In the conformal literature, calibration on noisy labels is known to be often conservative for a \emph{clean} label~\cite{einbinder2024}, but no clean label exists here: a designer who re-runs the tool draws from the label distribution. Closer to our setting, Monte Carlo CP~\cite{stutz2023} samples $m$ labels per calibration input from a distribution of expert opinions and guarantees coverage averaged over that distribution, at level $1-\alpha$ for $m=1$ and $1-2\alpha$ for $m\ge 2$. Lee \emph{et al.}~\cite{lee2026hier} treat repeated measurements and bound the second moment of the conditional miscoverage, which controls its tail through Markov's inequality. Our target constrains that tail directly: it fixes a content level $\tau$ and bounds the probability that the interval of a new design contains less than $\tau$ of its label distribution. It is a conformal, finite-sample analogue of a $\beta$-content tolerance region~\cite{wilks1941}, proved by joining Wilks' order-statistic argument within a unit to a conformal quantile across units; unlike the classical tolerance interval for a new group under a one-way random-effects model, it assumes no distribution and pays with $M$ draws and $n$ units.

\paragraph{Risk control and early termination}
Risk-controlling prediction sets~\cite{bates2021rcps} and CRC~\cite{angelopoulos2024crc} extend conformal guarantees from miscoverage to monotone losses. Bounding the false-negative rate of a segmentation mask is CRC's own worked example, which our hotspot sets instantiate with the duplicate cluster as the unit and a per-design loss. Early termination of doomed runs was proposed by Kahng~\cite{kahng2018ml}, and Lu \emph{et al.}~\cite{lu2021doomed} predict doomed runs from sequential flow data. Gunter \emph{et al.}~\cite{gunter2024risk} manage the trade-off between wasted runtime and premature termination in FPGA routing through confidence calibration, FAST~\cite{lei2026fast} prunes in-flight OpenROAD runs heuristically, and, outside EDA, Clarke and Stellato~\cite{clarke2026} calibrate a conformal stopping rule for mixed-integer solvers. To our knowledge, none of these methods gives a distribution-free bound on the rate at which place-and-route runs that would have succeeded are aborted; our abort rule does so by label-conditional calibration.

\section{Exchangeable Units and Their Guarantees}\label{sec:theory}
A conformal guarantee concerns the next \emph{unit} and is only as strong as the exchangeability of the calibration units.

\subsection{Setting}
A predictor $f$ is trained on one data set and is then wrapped by a calibration layer fitted on a disjoint calibration set. The basic object is a \emph{unit} $U_i=\{(X_{ij},Y_{ij})\}_{j=1}^{m_i}$, $i=1,\dots,n+1$: a set of samples that share the physical-design state that generated them. Units $1,\dots,n$ form the calibration set and unit $n+1$ is the test unit. A score function $S(x,y)\in\mathbb{R}$ maps a sample to a nonconformity score, with larger values meaning less conforming. Throughout, $\Q_{1-\alpha}(s_1,\dots,s_n)$ is the $\lceil(1-\alpha)(n+1)\rceil$-th smallest of $s_1,\dots,s_n$, with $\Q=+\infty$ when that index exceeds $n$.

\begin{assumption}[Unit exchangeability]\label{ass:unit}
The calibration and test units $U_1,\dots,U_{n+1}$ are exchangeable and independent of the data on which $f$ and $S$ were trained.
\end{assumption}

Assumption~\ref{ass:unit} replaces sample-level exchangeability, and it fits EDA data, where one placement produces several samples: samples drawn at random are exchangeable with one another, but not with the samples of a new placement, the population of interest. It fails as soon as a unit shares a member with the training set, because the score of that unit then has a different distribution than the score of a fresh unit. In CircuitNet-N14 a unit is an \emph{exact-duplicate cluster}, a maximal set of samples linked by bit-identical inputs or by the filler-insertion twin relation (Section~\ref{sec:setup-cn}). In MiniFlow it is a placement, so that all routing-capacity variants and seeds of one placement belong to one unit, and in ORFS it is a set of runs with bit-identical results for the interval task of Section~\ref{sec:setup-orfs} and a design with its 16 perturbed runs in Section~\ref{sec:res-budget}.

\subsection{Duplicate Clusters: Unit-Level Calibration and the Cost of Leakage}
Define the unit score $\bar S_i=\max_{j\le m_i}S(X_{ij},Y_{ij})$, the threshold $\hat q=\Q_{1-\alpha}(\bar S_1,\dots,\bar S_n)$, and the set $C(x)=\{y: S(x,y)\le\hat q\}$.

\begin{proposition}[Group-level validity]\label{prop:group}
Under Assumption~\ref{ass:unit}, $\pr\{Y_{n+1,j}\in C(X_{n+1,j})\ \forall j\le m_{n+1}\}\ge 1-\alpha$. In particular, every member of the test unit is covered with probability at least $1-\alpha$. If the $\bar S_i$ are almost surely distinct and $\alpha\ge1/(n+1)$ (so that $\hat q<+\infty$), the simultaneous coverage is also at most $1-\alpha+1/(n+1)$.
\end{proposition}

\proofidea All members of the test unit are covered if and only if $\bar S_{n+1}\le\hat q$, and the unit scores are exchangeable because they are one symmetric function of exchangeable units, so the standard quantile lemma applies to them~\cite{vovk2005,lei2018}. Supplementary Material, Section S1 contains the full proofs of all formal statements, including Corollary~\ref{cor:draws}.

Under a split that ignores the clusters (by sample, or by filler-insertion twin pair only), some calibration samples have an exact duplicate in the training set, and to $f$ such a sample is a training point.

\begin{proposition}[Duplicate-leakage coverage bound]\label{prop:leak}
Call a calibration sample \textup{leaked} if some member of its duplicate cluster is in the training set, and \textup{fresh} otherwise. Suppose a fraction $\rho\in[0,1-\alpha)$ of the calibration samples are leaked, with score distribution $F_L$, and that fresh calibration samples and fresh test samples share the score distribution $F_F$. Assume $F_L$ and $F_F$ are continuous and $F_L(s)\ge F_F(s)$ for all $s$ (leaked scores are stochastically smaller). Let $q^\star$ be the population $(1-\alpha)$-quantile of the calibration mixture $F_{\mathrm{cal}}=\rho F_L+(1-\rho)F_F$. Then the population coverage of fresh test samples satisfies
\[
\frac{1-\alpha-\rho}{1-\rho}\ \le\ F_F(q^\star)\ \le\ 1-\alpha.
\]
\end{proposition}

\proofidea Continuity gives $F_{\mathrm{cal}}(q^\star)=1-\alpha$, hence $F_F(q^\star)=(1-\alpha-\rho F_L(q^\star))/(1-\rho)$, and the two bounds follow from $F_F\le F_L\le 1$. The lower bound is the mixture argument that converts marginal into subgroup coverage~\cite[Lemma~1]{barber2021limits}, and it is attained in the limiting case in which leaked samples are fitted perfectly (a point mass, which the continuity of $F_L$ excludes; Section S1). A model that fits its training set almost exactly therefore approaches the worst case. Because only the leaked fraction $\rho$ enters, the proposition covers any duplicate structure; with $\alpha=0.1$ and $\rho=0.5$ it allows the coverage of fresh designs to drop to $0.8$ (measured in Section~\ref{sec:res-unit}).

\subsection{Design Families: What Transfers to a New Design}\label{sec:theory-fam}
Let $K$ be the number of design families, and let each sample carry a family label $G\in\{1,\dots,K\}$. Whether a guarantee extends to a family depends on whether it contributed calibration data.

\paragraph{A family with calibration data}
Mondrian CP computes $\hat q_k$ from the calibration units of family $k$ only and uses $\hat q_G$ at test time. If units are exchangeable within each family, Proposition~\ref{prop:group} applied per family gives family-conditional coverage $\pr\{Y\in C(X)\mid G=k\}\ge1-\alpha$ for every $k$~\cite{vovk2013}.

\paragraph{A new family}
Covering a family that has never been seen requires an assumption about how families arise. Suppose that families are themselves exchangeable draws from a population of families, which is the two-layer model of~\cite{dunn2023}. Let $Q_k$ be the population $(1-\alpha)$-quantile of the unit scores $\bar S$ of family $k$, so that a threshold $q\ge Q_k$ covers a random unit of family $k$ with probability at least $1-\alpha$.

\begin{proposition}[Family-max calibration]\label{prop:fam}
Let the families $1,\dots,K+1$ be exchangeable, with a predictor whose training treats them alike, so that $(Q_1,\dots,Q_{K+1})$ is exchangeable, and let $\hat q_k^+$ be any statistic of family $k$'s calibration data with $\pr\{\hat q_k^+\ge Q_k\}\ge1-\delta$ for each $k$. Then the threshold $\hat q_{\max}=\max_{k\le K}\hat q_k^+$ gives family-conditional coverage at least $1-\alpha$ on the new family $K+1$ with probability at least $K/(K+1)-K\delta$. For i.i.d.\ continuous $Q_k$ the bound $K/(K+1)$ on the event $\{Q_{K+1}\le\max_{k\le K}Q_k\}$ is attained.
\end{proposition}

\proofidea By exchangeability, the new family has the strictly largest $Q_k$ with probability at most $1/(K+1)$, and a union bound over the $K$ events $\{\hat q_k^+<Q_k\}$ costs $K\delta$. Outside these events $\hat q_{\max}\ge\max_{k\le K}Q_k\ge Q_{K+1}$, which gives the conditional coverage.

The proposition bounds the family-max rule only. Informally, any rule whose threshold never exceeds $\max_{k\le K}Q_k$ faces the same event, so going beyond $K/(K+1)$ needs additional assumptions, such as a parametric model of between-family variation; we do not prove a general lower bound. The premise constrains the predictor as well: $(Q_1,\dots,Q_{K+1})$ is exchangeable only when the training of $f$ treats all $K+1$ families alike, most simply when $f$ is trained on none of them. A predictor trained on the calibration families gives them systematically smaller $Q_k$; every cross-design experiment of Section~\ref{sec:res-family} is of this kind, so $K/(K+1)$ is an upper limit that they cannot attain. The practical content is that \emph{the number of distinct designs, not the number of samples, limits a cross-design guarantee}. Our CircuitNet-N14 subset has five families, so a leave-one-family-out protocol calibrates on $K=4$, and the confidence for the held-out family could be at most $4/5$ even if the premise held. For $\hat q_k^+$ we use the order statistic of a one-sided binomial bound, with $\delta=0.01$, so that $\pr\{\hat q_k^+\ge Q_k\}\ge1-\delta$ by the classical tolerance-limit argument~\cite{wilks1941}. We also evaluate the \emph{plug-in} family-max rule, $\max_{k\le K}\hat q_k$ with the per-family conformal quantiles $\hat q_k$ of Mondrian CP, the rule a practitioner would try first. A conformal quantile falls below $Q_k$ with a probability that does not vanish as the calibration set grows, so Proposition~\ref{prop:fam} gives this rule no confidence statement.

Under pure covariate shift, weighting each calibration score by the likelihood ratio $w(x)=\mathrm{d}P_X^{\mathrm{test}}/\mathrm{d}P_X^{\mathrm{cal}}(x)$ restores coverage~\cite{tibshirani2019}; we estimate $w$ with a classifier that separates calibration samples from the \emph{unlabeled} test-family placements. A new family violates the required support overlap, and the coverage gap is then bounded only by the non-vanishing total-variation terms of~\cite{barber2023beyond}; weighted CP serves as a baseline.

\subsection{Nuisance-Induced Labels: Label-Distribution Coverage}\label{sec:theory-ld}
\paragraph{Where the label distribution comes from}
In our OpenROAD runs, identical inputs reproduced bit-identical results (Section~\ref{sec:res-orfsdup}), yet the results changed under input perturbations $\nu$ that are semantically irrelevant to the designer, such as a $0.5\pct$ change of the clock period: inherent tool noise in the sense of Kahng and Mantik~\cite{kahng2002noise}, sensitivity to the input rather than randomness between runs. We therefore model the label of a design $x$ as $Y=T(x\oplus\nu)$, where $T$ is the flow, taken as a deterministic map, and $\nu$ is drawn from a \emph{nuisance distribution} $\mathcal{N}$; we write $P(\cdot\mid x)$ for the resulting \emph{nuisance-induced label distribution}. A seeded non-deterministic engine is the special case in which $\nu$ is the seed, and MiniFlow's seeded router (Section~\ref{sec:setup-mf}) emulates the effect in this way. $P(\cdot\mid x)$ is defined relative to the chosen $\mathcal{N}$, a modeling decision.

\begin{definition}[$(\tau,\alpha)$ label-distribution coverage]\label{def:ld}
For a set-valued predictor $C$, let $\pi_C(x)=\pr_{Y\sim P(\cdot\mid x)}\{Y\in C(x)\}$ be its \emph{content} at $x$. A predictor $\hat C$ fitted on calibration data has $(\tau,\alpha)$ label-distribution coverage if $\pr\{\pi_{\hat C}(X_{n+1})\ge\tau\}\ge1-\alpha$ over calibration units and test design.
\end{definition}

This is the conformal analogue of a $\beta$-content tolerance region~\cite{wilks1941}: with high probability, the interval of a new design contains most of the runs that the flow would produce under nuisance perturbations. The probability is marginal over calibration sets; the fraction of designs that one fitted interval covers fluctuates around it (Section~\ref{sec:res-budget}). Marginal coverage constrains only $\E[\pi_C(X)]$, which can be at least $1-\alpha$ while a large fraction of designs have $\pi_C(x)<\tau$.

\paragraph{Calibration from repeated draws}
Fix a point prediction $\hat\mu$ and a scale $\hat s>0$, both functions of the trained predictor $f$ (for example $\hat s=\hat\sigma$ of Section~\ref{sec:layer}), and consider intervals $C_q(x)=[\hat\mu(x)-q\,\hat s(x),\,\hat\mu(x)+q\,\hat s(x)]$. Let $E=|Y-\hat\mu(x)|/\hat s(x)$ with $Y\sim P(\cdot\mid x)$, and let
\[
r(x)=\inf\{q:\ \Pr(E\le q\mid x)\ge\tau\}
\]
be the $\tau$-quantile of the normalized residual at $x$. By right-continuity, $\pi_{C_q}(x)\ge\tau$ if and only if $q\ge r(x)$. Each calibration unit $i$ provides $M$ label draws $Y_{i1},\dots,Y_{iM}$, which are i.i.d.\ from $P(\cdot\mid X_i)$ given $X_i$. For a deterministic flow, this holds when the nuisance perturbations $\nu_{i1},\dots,\nu_{iM}$ are drawn i.i.d.\ from $\mathcal{N}$, even if two draws coincide (ties are allowed). Let $E_{i(1)}\le\dots\le E_{i(M)}$ be the sorted normalized residuals. For an order $k\le M$ define the per-unit score $\hat R_i=E_{i(k)}$ and
\begin{equation}\label{eq:dc}
\hat q=\Q_{1-\alpha'}(\hat R_1,\dots,\hat R_n),\qquad \delta_k=\Pr\{\Bin(M,\tau)\ge k\}.
\end{equation}
We refer to this procedure as \emph{distribution calibration} (DC).

\begin{theorem}[Finite-sample label-distribution coverage]\label{thm:ld}
Assume the tuples $(X_i,Y_{i1},\dots,Y_{iM})$, $i\le n+1$, are exchangeable, and that the draws are i.i.d.\ given $X_i$. Then the interval $C_{\hat q}$ satisfies
\[
\Pr\{\pi_{C_{\hat q}}(X_{n+1})\ge\tau\}\ \ge\ 1-\alpha'-\delta_k,
\]
where the probability is also over the calibration set. In particular, the choice $\alpha'=\alpha-\delta_k$ yields $(\tau,\alpha)$ label-distribution coverage whenever $\delta_k<\alpha$.
\end{theorem}

\proofidea Within a unit, $\hat R_i$ falls below $r(X_i)$ only if at least $k$ of the $M$ residuals do, and each does so with probability at most $\tau$, so this event has probability at most $\delta_k$. Across units, the scores $\hat R_i$ are exchangeable, including a hypothetical score built from $M$ unobserved draws at the test point, so $\hat R_{n+1}>\hat q$ has probability at most $\alpha'$. Outside both events $r(X_{n+1})\le\hat q$, and a union bound gives the claim.

\begin{corollary}[Draw complexity]\label{cor:draws}
Because $\delta_k\ge\delta_M=\tau^M$, Theorem~\ref{thm:ld} certifies $(\tau,\alpha)$ label-distribution coverage only if $M>\log\alpha/\log\tau$. For $\alpha=0.1$, $M\ge4$ at $\tau=0.5$, $M\ge9$ at $\tau=0.75$, $M\ge11$ at $\tau=0.8$, and $M\ge22$ at $\tau=0.9$.
\end{corollary}

Unlike the guarantees of~\cite{stutz2023,lee2026hier} (Section~II), Theorem~\ref{thm:ld} bounds the tail $\Pr\{\pi_C(X)<\tau\}$ directly. Corollary~\ref{cor:draws} is a condition for this procedure to certify the target, not a lower bound on what any procedure needs. The order $k$ trades the two error terms against each other: a small $k$ gives a tight score but a large $\delta_k$, and $k=M$ gives the smallest $\delta_k$ but the most conservative score. We fix $k$ before seeing data as the smallest $k$ with $\delta_k\le\alpha/2$; if no such $k$ exists but $\delta_M<\alpha$, we use $k=M$ (this happens for $M=20$, $\tau=0.9$, $\alpha=0.2$, where $\delta_{20}=0.9^{20}\approx0.12$). In both cases $\alpha'=\alpha-\delta_k>0$ and the rule depends only on $(M,\tau,\alpha)$, so it does not touch calibration data. When a unit has several inputs and its score is the maximum of their scores $E_{(k)}$ (Algorithm~\ref{alg:dc}, line 4), the argument applies to each input of the test unit separately, and the certificate is a statement per input. A union bound over the $m$ inputs gives the joint statement $\Pr\{\min_j\pi(X_{n+1,j})<\tau\}\le\alpha'+m\delta_k$ (0.149 for MiniFlow, $m=3$, $\tau=0.75$), so per-unit rates are empirical.

\paragraph{Shortcuts without the guarantee}
Section~\ref{sec:res-mf} also measures three simpler rules. \emph{Single-draw CP} calibrates on one draw per input. It is valid for marginal coverage, $\E[\pi(X)]\ge1-\alpha$, but in general not for $\Pr\{\pi(X)\ge\tau\}$. \emph{Seed-mean CP} calibrates on the average $\bar Y_i$ of a unit's draws (the draws are router seeds in MiniFlow, hence the name). Its residuals have less dispersion than single-draw residuals, so it under-covers individual runs. The \emph{plug-in} score $E_{i(\lceil\tau M\rceil)}$, used without the $\delta_k$ correction, is close to the target but has no guarantee.

\subsection{Risk Control for Flow Decisions}\label{sec:theory-crc}
Let $L_i(\lambda)\in[0,B]$ be a loss that is non-increasing and right-continuous in a decision parameter $\lambda$, with $L_i$ exchangeable across units. CRC~\cite{angelopoulos2024crc} selects
\begin{equation}\label{eq:crc}
\hat\lambda=\inf\Big\{\lambda:\ \tfrac{n}{n+1}\hat L_n(\lambda)+\tfrac{B}{n+1}\le\alpha\Big\},
\end{equation}
where $\hat L_n(\lambda)=\frac1n\sum_{i\le n}L_i(\lambda)$, and guarantees $\E[L_{n+1}(\hat\lambda)]\le\alpha$. We instantiate it with two flow decisions.

\paragraph{Hotspot sets with a false-negative bound}
A pixel model outputs $\hat p(x)_g\in[0,1]$ for each tile $g$, and the hotspot set is $\mathcal{H}_\lambda(x)=\{g:\hat p(x)_g\ge1-\lambda\}$. Let $\mathcal{Y}$ be the true hotspot set. The per-sample false-negative proportion is $\FNP(\lambda)=1-|\mathcal{H}_\lambda\cap\mathcal{Y}|/|\mathcal{Y}|$, set to 0 when $\mathcal{Y}=\emptyset$. It is non-increasing in $\lambda$, $B=1$. For multi-sample units we use the unit loss $\bar L_i(\lambda)=\frac{1}{m_i}\sum_j\FNP_{ij}(\lambda)$, which is also monotone. CRC on unit losses then bounds the expected FNP of a random member of a fresh unit, $\E[\FNP]\le\alpha$, the per-design (macro) false-negative rate (FNR), not the pixel-pooled (micro) FNR that a pixel-level calibration controls. For a family without calibration data we also evaluate a \emph{family-min} rule, the most cautious of the per-family thresholds ($\max_k\hat\lambda_k$, the lowest probability threshold); like the plug-in family-max rule, it has no guarantee for a new family.

\paragraph{Doomed-run abort with a false-abort bound}
At an early stage, a model outputs a doom score $\hat d(x)$, and the flow aborts if $\hat d(x)>\lambda$. Let $D\in\{0,1\}$ indicate that the run would fail its routability target if it continued. The false-abort rate, the probability of killing a run that would have succeeded, is $\FAR(\lambda)=\Pr\{\hat d(X)>\lambda\mid D=0\}$. We control it with \emph{label-conditional} calibration: $\hat\lambda$ is the conformal $(1-\alpha)$-quantile of $\hat d$ over the calibration runs with $D=0$ only.

\begin{proposition}[False-abort control]\label{prop:far}
If the units with $D=0$ are exchangeable (Assumption~\ref{ass:unit} conditional on $D=0$), then $\FAR(\hat\lambda)\le\alpha$, where the probability is also over the calibration set.
\end{proposition}

\proofidea Conditional on $D_{n+1}=0$ and on the number of good calibration units, the scores $\hat d$ of the good units and of the test unit are exchangeable, and the quantile lemma applies. This is the label-conditional (Mondrian) form of CRC with the 0--1 loss $L(\lambda)=\mathbf{1}\{\hat d>\lambda\}$ restricted to good runs~\cite{angelopoulos2024crc,vovk2013}. Because $D$ is itself random over nuisance draws (seeds in MiniFlow), a unit contributes one randomly chosen draw to the calibration set, which keeps the calibration units exchangeable; the guarantee then holds jointly over designs and nuisance draws. The guarantee leaves free the \emph{abort recall}, the fraction of doomed runs stopped early, which saves machine time.

\section{The ConformalEDA Calibration Layer}\label{sec:layer}
ConformalEDA wraps a trained predictor without retraining it. Its inputs are a score function and a unit identifier for every calibration sample, plus a family label when family-conditional or cross-family statements are wanted and several label draws per unit when the target is label-distribution coverage. Algorithm~\ref{alg:dc} states distribution calibration; Supplementary Material, Section S2 states the group-level and Mondrian rules and the two risk-controlled decisions of Section~\ref{sec:theory} as Algorithms S1 and S2.

\paragraph{Score functions}
For a scalar target we use three scores: the absolute residual $|y-\hat\mu(x)|$; the normalized residual $|y-\hat\mu(x)|/\hat\sigma(x)$, where $\hat\sigma$ comes from a likelihood head (CircuitNet) or from a cross-fitted residual model (MiniFlow); and the CQR score $\max\{\hat q_{\mathrm{lo}}(x)-y,\ y-\hat q_{\mathrm{hi}}(x)\}$~\cite{romano2019cqr}. For hotspot sets the score is implicit in the threshold family $\mathcal{H}_\lambda$.

\begin{algorithm}[t]
\caption{Distribution calibration (DC) from repeated label draws}\label{alg:dc}
\begin{algorithmic}[1]
\REQUIRE calibration units with $M$ label draws $Y_{i1..iM}$ each; content $\tau$; level $\alpha$; predictor $(\hat\mu,\hat s)$
\STATE $k\leftarrow\min\{k\le M:\delta_k\le\alpha/2\}$, where $\delta_k=\Pr[\Bin(M,\tau)\ge k]$; if none exists and $\tau^M<\alpha$, set $k\leftarrow M$; otherwise stop ($(\tau,\alpha)$ is not certifiable with $M$ draws, Cor.~\ref{cor:draws})
\STATE $\alpha'\leftarrow\alpha-\delta_k$
\FOR{each unit $i$}
\STATE $E_{ij}\leftarrow|Y_{ij}-\hat\mu(X_i)|/\hat s(X_i)$; $\hat R_i\leftarrow E_{i(k)}$ (the $k$-th smallest); if a unit has several inputs, take the max over them
\ENDFOR
\STATE $\hat q\leftarrow\Q_{1-\alpha'}(\hat R_1,\dots,\hat R_n)$
\RETURN $C(x)=[\hat\mu(x)-\hat q\hat s(x),\ \hat\mu(x)+\hat q\hat s(x)]$ \ (Thm.~\ref{thm:ld})
\end{algorithmic}
\end{algorithm}

\section{Experimental Setup}\label{sec:setup}
Supplementary Material, Section S2 gives the preprocessing, predictors, baselines, MiniFlow stages and ORFS settings; Section S9 describes the artifact.

\subsection{CircuitNet-N14: Commercial-Tool Labels}\label{sec:setup-cn}
We use the routability features of five CircuitNet-N14 designs~\cite{chai2023circuitnet,jiang2024circuitnet2}, whose labels come from a commercial flow at a 14\,nm FinFET node. The design families are Vortex-small (VS, 96 samples), nvdla-small (NV, 96), openc910-1 (OC, 96), Vortex-large (VL, 74, because 22 configurations are absent from the public archive) and zero-riscy (ZR, 3456), for 3818 samples in total. Every sample is one configuration of target frequency, macro placement, utilization, aspect ratio, power mesh and filler-insertion mode (\texttt{fi\_ap}/\texttt{fi\_ar}), which we read (from undocumented codes) as fillers inserted after placement and after routing.

\emph{Duplicate structure.} A SHA-1 hash of the 11 native-resolution placement-stage and early-global-routing input arrays shows that the 3818 samples contain only 1484 distinct inputs. The two \texttt{fi} variants of a configuration (1909 twin pairs) have bit-identical inputs in 1902 of the 1909 pairs; in zero-riscy, 1589 of 1728 twin pairs also have bit-identical \texttt{DRC\_all} labels. In addition, as found by our companion audit~\cite{leakaudit}, the zero-riscy configurations with macro-placement ids 1 and 3 are bit-identical in every input channel in all 864 pairs, so they are copies of one placement under two names. The exchangeable unit is therefore the exact-duplicate cluster, a connected component of the union of the twin relation and the identical-input relation. There are 1477 clusters (1045 of size 2 and 432 of size 4; none crosses families), and unless stated otherwise every training, calibration and test partition is made at the cluster level (Proposition~\ref{prop:group}). The twin pair, the unit that the file naming suggests, is finer and leaves exact copies on both sides of a split; Section~\ref{sec:res-twin} compares both.

\emph{Inputs, targets and predictors.} The inputs are seven placement-stage maps: macro region, cell density, RUDY (a wire-density estimate), long-net RUDY, short-net RUDY, pin RUDY and long-net pin RUDY, all average-pooled to $64\times64$. The early-global-routing and global-routing (GR) maps are excluded, because they are later-stage outputs. There are four targets: (i) pixel congestion $z=\log(1+1000\,o)$, where $o$ is the tile-mean of $\mathrm{GR_h}+\mathrm{GR_v}$ overflow; (ii) the congestion-hotspot set $\{g:o_g>10^{-3}\}$, which covers about 10\pct{} of tiles in most families; (iii) the DRC-hotspot set $\{g:\max\texttt{DRC\_all}>0\}$; (iv) the design-level scalars $\log(1+\text{total GR overflow})$ and $\log(1+\text{total DRC count})$. The main predictor is a RouteNet-style fully convolutional encoder--decoder~\cite{xie2018routenet} (CNN). It has pixel heads for the congestion mean and scale and for the two hotspot sets, and a scalar head that outputs a mean, a scale and four quantiles for each design-level target. A design-level gradient-boosted tree regressor (GBM) on per-channel summary statistics of the seven maps serves as a high-capacity contrast; it is fitted with little regularization and nearly interpolates its training set. The uncertainty baselines are the Gaussian interval $\mu\pm z_{1-\alpha/2}\sigma$ of the likelihood head~\cite{nix1994,kendall2017}, a deep ensemble~\cite{lakshminarayanan2017} and MC dropout~\cite{gal2016}. Naive CP is split CP calibrated by sample, ignoring duplicate clusters. For hotspot sets, the uncalibrated baseline thresholds probabilities at 0.5, and the pixel-pooled baseline calibrates micro recall over all calibration pixels.

\emph{Protocols.} In the \emph{in-distribution} (ID) protocol, half of the duplicate clusters of every family train the model and the other half form the calibration/test pool (4 training seeds). The \emph{sample-level} protocol (IDsample in Table S14) is a deliberately naive 50/50 split by sample that ignores duplicates (1 seed). In the \emph{leave-one-family-out} (LOFO) protocol, for each held-out family we train on the ID training half of the other four families (3 seeds), calibrate on their other half, and test on all of the held-out family. All CircuitNet results use the seed-0 CNN of each protocol (other seeds: ensemble and Section S4-C). On the pooled ID calibration/test pool, it reaches $R^2=0.85$ on $\log(1+\text{total GR overflow})$ but only 0.11 on $\log(1+\text{DRC count})$; its congestion-hotspot AUC is 0.80--0.90 across families and its DRC-hotspot AUC 0.39--0.88 (Section S7). We keep the weak DRC predictors deliberately: calibration must remain valid when the base model is poor, and the set sizes then show how poor it is.

\subsection{MiniFlow: Emulated Nuisance With Many Draws}\label{sec:setup-mf}
Label-distribution coverage needs many label draws per input, which CircuitNet does not provide. MiniFlow is a pure-Python flow with six checkpointable stages: floorplan (S1), global placement (S2), legalization (S3), detailed placement (S4), negotiated-congestion global routing (S5) and static timing analysis (S6). We use nine of its 12 netlists (1.3k--23.8k cells). Its global router routes in batches against stale usage snapshots and is thereby randomized by the seed and the thread count. This randomness is an \emph{emulation} of nuisance-induced label distributions; in the ORFS runs of Section~\ref{sec:setup-orfs}, such distributions arise only through input perturbations.

\emph{Placements, instances and draws.} Seeds and four variants of utilization and target density give 360 placements of the nine netlists. Each placement is routed at three uniform capacities, $\{12,13,14\}$ tracks per GCell edge, which gives 1080 instances. For every instance we re-run only stage S5 from the fixed S4 checkpoint under 20 seeds, with the thread count cycling over $\{2,4,8,16\}$; these are the \emph{A draws}. A further 20 seeds with the same thread cycle give the \emph{B draws}, for 43,200 global-routing runs in total. The input $x$ (the placement) is thus held fixed, and $Y\sim P(\cdot\mid x)$ varies only through the emulated nuisance, the seed and the thread count. The A draws train and calibrate. The B draws are never used for fitting and serve only to estimate the content $\pi(x)$ of test intervals; the two sets are independent given $x$.

\emph{Predictors and splits.} The interval predictor is a gradient-boosted tree ensemble on features of the S4 checkpoint for the mean of $\log(1+\text{hotspot count})$, with quantile ensembles for CQR and a cross-fitted scale model for normalized scores. The doom score of the abort experiment comes from a gradient-boosted classifier on the features of the decision stage. Units are placements: 40\pct{} of the placements train the predictors, and the remaining 60\pct{} are re-split 50/50 into calibration and test units in each repetition. A unit thus holds three capacity instances, and every calibration rule, DC and the three shortcuts of Section~\ref{sec:theory-ld} alike, takes the maximum of its instance scores over the three as the unit score.

\subsection{OpenROAD-flow-scripts: Real-Flow Nuisance}\label{sec:setup-orfs}
We ran ORFS~\cite{ajayi2019openroad,orfs} at commit \texttt{eda8e55} with \texttt{NUM\_CORES=4}, four runs in parallel. The designs are aes, ibex and jpeg on Nangate45 and aes and ibex on SKY130HD, with the stock ORFS configurations; we write them ng45/aes, ng45/ibex, ng45/jpeg, sky130/aes and sky130/ibex, and SKY130 for the second platform. Each design has one \emph{base} run and 16 \emph{perturbed} runs, in which the clock period of the timing constraints is multiplied by a factor drawn from $\mathcal{U}(0.995,1.005)$ with a seeded generator; together they form the 17 nuisance draws of the design. Each \emph{one-knob} run changes a single synthesis, floorplan, placement, clock-tree or global-routing setting. In total 146 runs completed (80 perturbed, 61 one-knob, 5 base; Section S2-D); one further one-knob run was terminated as a time-out after more than 40\,h and contributes no label. For Section~\ref{sec:res-budget}, nine further designs received a base run and 16 perturbed runs with the same build: aes, ibex and gcd on ASAP7, riscv32i, gcd and jpeg on SKY130HD, and dynamic\_node, gcd and picorv32 on Nangate45. As our first script missed the literal period of ng45/dynamic\_node, its 16 perturbed runs were repeated with the period of its real and virtual clock scaled. As every final DRC count is 0, our DRV label is the count after the first detailed-routing iteration ($\mathrm{DRV}_0$), a proxy for routing difficulty.

\emph{Interval task.} We predict three final labels from metrics available after detailed placement: log routed wirelength (WL), $\log(1+\mathrm{DRV}_0)$, and WNS divided by the clock period. The predictor is a ridge-regularized linear model, and the score is the absolute residual. Units are the exact-duplicate clusters of runs (Section~\ref{sec:res-orfsdup}). In the ID protocol, each design's units are split 40/30/30 into training, calibration and test sets. In the \emph{leave-one-design-out} (LODO) protocol, we train and calibrate on four designs (60/40) and test on the fifth, comparing pooled CP, the plug-in family-max rule (Section~\ref{sec:theory-fam}) over the $K=4$ calibration designs, and recalibration on a random half of the held-out design's units. In the plug-in rule each per-design quantile is capped at the largest calibration score of that design, so that it stays finite.

\subsection{Statistical Protocol}\label{sec:protocol}
Every reported coverage, risk, set size and width is a mean over $R=300$ random calibration/test splits of the units, with a 95\pct{} band. The band is the 2.5--97.5th percentile of the split distribution; it shows what a single deployment would see, not the standard error of the mean (Figs.~S1 and~S2: 10--90th percentile). Coverage is the fraction of test \emph{samples} that are covered, whereas Proposition~\ref{prop:group} bounds the probability that \emph{every} member of a test unit is covered; the two can differ in either direction. Where they differ visibly we also give \emph{unit-level} coverage, the fraction of test units with all members covered. On MiniFlow the $\tau$-content rate is likewise counted per instance, and Section~\ref{sec:res-mf} adds the rate per unit and the rate over units of a single instance. On ORFS every exact-duplicate unit enters as one sample, and the two bases coincide. Paired comparisons between methods use the same splits and the Wilcoxon signed-rank test on the per-split differences; because the splits share units, its $p$-values are descriptive. The levels are $\alpha\in\{0.1,0.2\}$, and for aborts also $0.05$.

\section{Results}\label{sec:results}
Unless stated otherwise, $\alpha=0.1$ and every calibration result is a mean over 300 unit-level splits. Sections, tables and figures numbered with the prefix S are in the Supplementary Material.

\subsection{The Exchangeable Unit Is the Exact-Duplicate Cluster}\label{sec:res-unit}

\subsubsection{Cluster-level calibration is valid}
With duplicate clusters as units, every CP variant covers $\log(1+\text{total GR overflow})$ at its nominal level in the ID protocol (Table S1): with normalized scores the coverage is 0.902 by sample and, across the three scores, 0.899--0.900 by unit (Section~\ref{sec:protocol}). Validity does not depend on predictor quality, but for the weak $\log(1+\text{DRC count})$ regressor ($R^2=0.11$) the basis of the count matters: its CP intervals cover 0.941--0.942 of the test samples and 0.901--0.902 of the test units. The DRC counts differ between the members of 19\pct{} of the clusters, and the unit score, a maximum, then over-covers the other members.

\subsubsection{A sample-level split lowers coverage to the leakage bound}
\begin{figure}[t]
\centering
\includegraphics[width=\columnwidth]{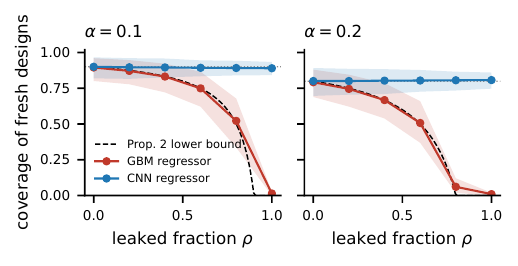}
\caption{Coverage of fresh designs follows the lower bound of Proposition~\ref{prop:leak} (dashed) as the fraction $\rho$ of calibration samples with an exact duplicate in training grows. Lines are means and bands are 2.5--97.5\% over 300 splits ($n_{\mathrm{cal}}=290$--318).}
\label{fig:leak}
\end{figure}

A 50/50 split by sample leaves a fraction $\rho=0.8075$ of the calibration samples with an exact duplicate in the training set. The design-level GBM fits those duplicates almost exactly (median training residual 0.001), so the calibration quantile collapses and fresh clusters are covered at only 0.505 (Table S2), against a bound of 0.480 from Proposition~\ref{prop:leak}. Calibration on leaked samples alone gives 0.013, and calibration on fresh clusters restores 0.906. When the leaked fraction is swept, coverage traces the curve $(1-\alpha-\rho)/(1-\rho)$ almost exactly (Fig.~\ref{fig:leak}), as expected in the extremal case of the proposition, in which leaked residuals vanish. The size of the loss depends on the model: the regularized CNN, which barely separates training samples from their held-out duplicates, loses little (0.894 against 0.909).

\begin{figure}[t]
\centering
\includegraphics[width=\columnwidth]{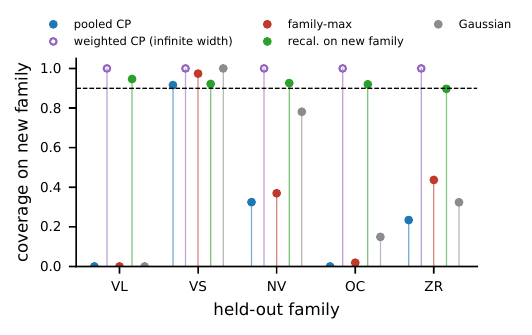}
\caption{Coverage on a held-out CircuitNet-N14 family (normalized scores, $\alpha=0.1$, seed-0 CNN): pooled and plug-in family-max calibration fail on most families. Open markers: weighted CP, whose intervals are infinite for all test samples. Dashed: nominal 0.9.}
\label{fig:lofo}
\end{figure}

\subsubsection{A twin-pair unit still leaks}\label{sec:res-twin}
Because the zero-riscy configurations with macro-placement ids 1 and 3 are also bit-identical, a split by twin pair leaves 428 of the 1910 samples in its ID calibration/test pool (22\pct) with an exact copy in the training set (Table S3), and Assumption~\ref{ass:unit} fails. With twin-pair units the pooled GBM coverage is nominal (0.902), but it averages two populations: samples with a copy in training are covered at 1.000, because the GBM reproduces their labels, and fresh placements at only 0.874 (split band 0.828--0.919). For DRC hotspot CRC the FNP on fresh samples is 0.113, above the 0.1 budget, and the regularized CNN is again affected less. With cluster units, every test sample is fresh by construction and every row meets its target. A nominal pooled number is therefore no evidence that the unit is right; the diagnostic that exposes a wrong unit is coverage on samples known to be absent from training.

\subsubsection{A real flow produces exact duplicates too}\label{sec:res-orfsdup}
In our ORFS runs, identical inputs reproduced bit-identical results, and many nominally different configurations proved to be identical inputs. Altogether 22 one-knob runs reproduce their base run bit-identically: in 10 the override never reached the router (Section S3), and in the other 12 the knob is inert on its design. Two perturbed runs produce identical quality-of-result (QoR) metrics exactly when their written clock periods agree after rounding to 0.1\,ps, a bijection that holds in all five designs (Section S3); 23 later runs on another run's grid point reproduced its labels exactly (periods written in ns; Section S3); on ng45/picorv32, the only design on which the perturbation changes the synthesized netlist (17 distinct synthesized instance counts in its 17 runs, a single count on each other design), two such pairs differ. The 17 nuisance draws of a design therefore contain only 14--17 distinct effective inputs, and the 146 runs form 118 exact-duplicate units, over which all ORFS calibration below is made (Proposition~\ref{prop:group}). A separate check of six exact repeats of ng45/aes at 4, 8 and 16 threads likewise reproduced every per-stage QoR metric; only run times differed.

\subsection{Coverage Does Not Transfer to a Design Without Its Own Calibration Data}\label{sec:res-family}

\subsubsection{Pooled calibration covers on average, not per family}
Even among families represented in the calibration set, a pooled threshold fails individual families: in the ID protocol, the lowest per-family mean coverage of pooled CP with absolute scores is 0.539 (Table S1) and that of the design-level GBM is 0.414 (Fig. S1), although both are nominal marginally. The base predictor captures mostly the level differences between families and has low or negative within-family $R^2$ for the small ones (Table S14), so a single pooled quantile is too tight for some families and too loose for others. Mondrian calibration, which needs only a family identifier at deployment, raises the worst family of CP with normalized scores from 0.782 to 0.903 at nearly the same mean width.

\subsubsection{Without new-family data, interval rules fail or become vacuous}
In the LOFO protocol the scalar error of the CNN grows sharply on the held-out family (for example, $R^2=-50.1$ on VL; Table S14), and no rule calibrated on the other families compensates for it (Table S4, Fig.~\ref{fig:lofo}). Pooled CP reaches the nominal level on 1 of 5 held-out families (0--1 over three training seeds) and covers VL at 0.000 for every seed. Weighted CP returns an infinite interval for every test sample: the domain classifier separates the new family from the calibration families almost perfectly, so the weight of the test point itself dominates. This output is correct when supports do not overlap, and uninformative. The plug-in family-max rule covers 1 of 5 (1--2 over seeds); on VS and NV both rules swing with the seed (pooled: 0.31--0.92 and 0.33--1.00). Proposition~\ref{prop:fam} does not protect it (Section~\ref{sec:theory-fam}): the rule has no confidence statement, and the predictor was trained on the calibration families. Coverage near zero on VL and OC, for every seed, lies far outside the estimation error of a quantile. The certified version of the rule, with $\delta=0.01$, is infinite: certifying a 0.9-quantile at that confidence needs $n_k\ge44$ calibration units, and every calibration family except ZR has fewer (15--19; ZR has 518).

Only recalibration on half of the new family's own clusters restores coverage with finite intervals, which are wide because the interval alone must absorb the bias of the predictor on the new family. By sample it reaches the nominal level on 4 of 5 families for $\alpha=0.1$ and 3 of 5 for $\alpha=0.2$ (Table S4; 4 and 2--3 over seeds); the shortfalls come from the basis of the count and from split noise. By unit the lowest family is zero-riscy at 0.903 for $\alpha=0.1$ and Vortex-small at 0.787 for $\alpha=0.2$; its exact mean over all splits is 0.800, so the gap is Monte Carlo error of the 300 splits (Section S4).

\subsubsection{Real-flow intervals show the same pattern}
The ORFS interval task (Section~\ref{sec:setup-orfs}) repeats both observations on real-flow labels (Table S5). Within the calibrated designs, pooled CP is nominal marginally for all three labels (0.92--0.93) but not per design: sky130/aes is covered at 0.79 for $\mathrm{DRV}_0$.

On a held-out design (Fig. S2), pooled CP reaches 0.9 on 0 of 5 designs for routed WL, with coverage as low as 0.09 (ng45/jpeg). The plug-in family-max rule over the $K=4$ calibration designs misses its 0.8 target on 4, 2 and 5 of 5 held-out designs for routed WL, $\mathrm{DRV}_0$ and WNS. One miss can be estimation error, since each per-design quantile is estimated from a few units, and one of the two $\mathrm{DRV}_0$ misses falls short of the target only in the second decimal (Table S5). The WNS misses in all five folds and most routed-WL misses are far larger than that error. Under one score function common to all folds, the event behind such a miss, $Q_{K+1}>\max_{k\le K}Q_k$, can occur in only one of the five folds; its occurrence in several shows that held-out scores are not exchangeable with calibration scores. Fitting each fold's predictor to its calibration designs explains this; design heterogeneity (two platforms, a $4.1\times$ range in median instance count) may add to it. Recalibration on half of the held-out design's own units reaches the 0.8 target on all 5 designs for all three labels (lowest coverage 0.80), at the cost of wider intervals. Both data sources agree: \emph{an interval-coverage claim about an unseen design requires either calibration data from that design or many more design families, held out from predictor training, than public datasets provide.}

\begin{figure*}[t]
\centering
\includegraphics[width=442pt]{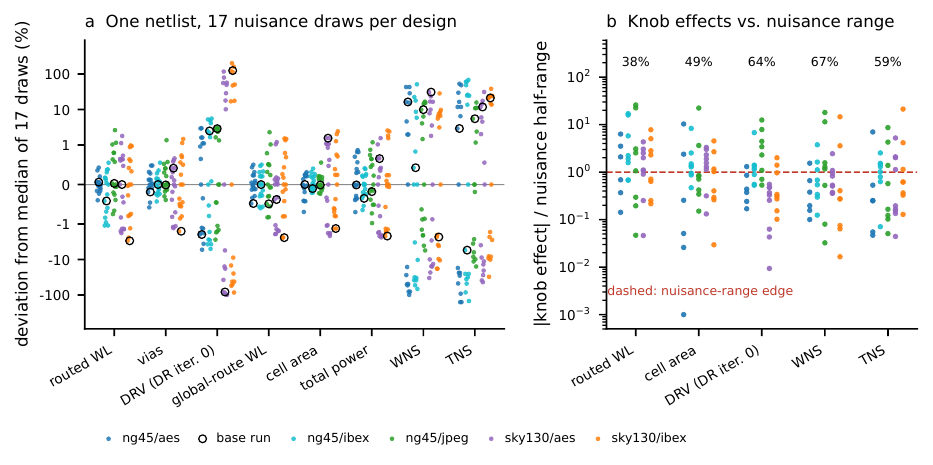}
\caption{Label distributions of a fixed netlist on the five ORFS designs of the interval study: timing and DRV labels spread far more than wirelength labels, and most one-knob effects on them lie inside the nuisance range. (a) Deviation of each of the 17 nuisance draws from the design's median, per label (symlog scale; open circles: base run). (b) Effect of each of the 39 one-knob runs not bit-identical to the base run: distance of its label from the median of the nuisance draws, divided by the distance from the median to the extreme draw on the same side. Values $\le1$ (dashed) lie inside the nuisance range; percentages give that fraction; exact ties with the median are drawn at $10^{-3}$.}
\label{fig:orfs}
\end{figure*}

\subsection{A Single Run Is One Draw From a Label Distribution}\label{sec:res-ld}

\subsubsection{Wirelength labels are nearly invariant; timing and DRV labels are not}\label{sec:res-ldspread}
The spread here is not run-to-run randomness (Section~\ref{sec:res-orfsdup}) but the response of the flow to a change of the clock period by at most $0.5\pct$ over the 17 runs of each of the fourteen designs, and it differs by orders of magnitude between labels (Table S6; Fig.~\ref{fig:orfs}a for the five designs of the interval study). Routed WL has a CV below 1.2\pct{} on ten of the fourteen designs and cell area below 1.4\pct{} on twelve, but routed WL reaches 4.8\pct{} on ng45/gcd (719 cells), where one run deviates from the median by 19\pct. $\mathrm{DRV}_0$, in contrast, has a CV of 2.0--4.8\pct{} on eight designs but 20--265\pct{} on the other six (asap7/gcd, ng45/gcd and the four larger SKY130 designs): the 17 runs of the sky130/aes netlist report between 7 and 1176 violations, a factor of 168, those of sky130/jpeg between 3 and 2144, one run more than six times the next largest (342), and the 0.9-content half-width $h_{0.9}$, the half-width of the smallest median-centered interval that contains 16 of the 17 draws, reaches 161\pct{} of the median on sky130/ibex and 434\pct{} on sky130/jpeg. Relative to their own magnitude, WNS (CV 1.2--49\pct) and the total negative slack (TNS, 0.8--67\pct) vary strongly except on the three designs that miss timing by half a period or more; a slack is a small difference between the period and an arrival time, and in units of the clock period the s.d.\ of WNS is 0.34--2.7\pct, 1.1--9.2 times the s.d.\ of the period. On ng45/picorv32 the netlist itself varies (Section~\ref{sec:res-orfsdup}), and its power CV of 8.2\pct{} is unrelated to the clock factor ($r^2=0.015$). For the ridge predictor of Section~\ref{sec:res-family}, $h_{0.9}$ places routed WL and WNS in the model-error-dominated regime of Section~\ref{sec:res-mf}; the pooled $\mathrm{DRV}_0$ intervals on sky130/aes, in contrast, contain only 0.74 of the held-out perturbed runs against 0.9, which the $(\tau,\alpha)$ target exposes (Section S5).

\subsubsection{The excess sensitivity arises after placement}
On the five designs of the interval study, part of this spread is a first-order response to the perturbation: power is largely a function of the clock factor on 2 designs ($R^2$ up to 0.84), and for those designs its variation is signal, not nuisance. $\mathrm{DRV}_0$ and WNS are not explained in this way ($R^2\le0.10$ and $\le0.20$), and subtracting the 1:1 shift of WNS with the period leaves an s.d.\ of 0.47--0.86\pct{} of the period. Across the 17 draws of a design, the placement-stage estimates explain at most 0.23 of the final-WNS variation and 0.16 of the $\mathrm{DRV}_0$ variation, against $r^2=0.06$--0.88 for routed WL (Section S5). The timing and DRV nuisance thus arises after placement, in clock-tree synthesis, repair and routing. To a placement-stage predictor it is irreducible label randomness.

\subsubsection{Most knob effects on timing and DRV labels lie inside the nuisance range}
For the 39 one-knob runs not bit-identical to their base run, Fig.~\ref{fig:orfs}b compares the effect of the knob with the nuisance range of the same design. The resulting value lies inside the range of the 17 nuisance draws for 67\pct{} of the knob changes in WNS, 59\pct{} in TNS and 64\pct{} in $\mathrm{DRV}_0$ over these five designs (88\pct{} on SKY130), against 38\pct{} in routed WL. For most timing and DRV labels, a single-run difference between two configurations is therefore indistinguishable from what one configuration produces under a $0.5\pct$ clock nudge.

\subsubsection{Multi-draw calibration meets the target on every counting basis}\label{sec:res-mf}
MiniFlow supplies what the ORFS runs cannot: enough units, each with enough draws, to compare the rules precisely, with the router seed and the thread count in the role of the nuisance perturbation. The predictor explains $R^2=0.775$ of $\log(1+\text{hotspot count})$ on held-out placements, and the within-instance standard deviation of the emulated noise is on average 0.269 of the total. Because a unit holds three capacity instances and every rule takes the maximum of their scores, Table~\ref{tab:basis} counts the \emph{$\tau$-content rate} (the fraction of test cases whose interval contains at least a fraction $\tau$ of their 20 independent B draws) on three bases at $M=20$: per instance, per unit (all three instances reach content $\tau$), and over units of one instance, where no maximum is taken.

DC meets the 0.9 target on all three bases at every feasible $\tau$. At $\tau=0.75$ ($k=19$, $\alpha'=0.076$) its rate is 0.989 per instance and 0.973 over single-input units, the two bases that its certificate covers (Section~\ref{sec:theory-ld}), and 0.976 per unit. Single-draw CP also exceeds the target per instance, but only because the three-instance maximum raises its marginal coverage of individual runs to 0.965. With single-input units its marginal coverage is 0.906, as its guarantee states, and its $\tau$-content rate falls below the target from $\tau=0.75$ on; per unit it does so from $\tau=0.8$ on. Seed-mean calibration, a natural ``denoising'' step, misses the target on every basis for $\tau\ge0.75$, and with single-input units it covers only 0.796 of the individual runs.

At $\tau=0.9$, $\alpha=0.1$, no rule with $M=20$ has a guarantee ($0.9^{20}=0.12>\alpha$, Corollary~\ref{cor:draws}); the plug-in score still reaches 0.963 per instance. The certificate costs width: DC intervals are 4.619 log units wide against 3.239 for single-draw CP at $\tau=0.75$, and 6--126\pct{} wider across the certified settings. The realized rates lie well above the target, which suggests that the union bound of Theorem~\ref{thm:ld} is loose here and part of this width could be recovered. Section S5 reports all rules with their split bands (Table S7), the sweep over $M$ (Fig.~S3), the three score functions, with each of which DC meets the target (Table S8), and a noise-dominated regime in which the 0.75-content rate of seed-mean calibration collapses to 0.319 while DC stays at 0.999 (Table S9); these analyses are per instance.

\begin{table}[t]
\caption{$\tau$-content rate on MiniFlow by counting basis ($M=20$ draws, normalized score): DC meets the target on all three bases; single-draw CP meets it per instance and, on the other bases, only at the lower content levels; seed-mean calibration misses it on every basis for $\tau\ge0.75$.}
\label{tab:basis}
\centering
\footnotesize
\setlength{\tabcolsep}{3.2pt}
\begin{tabular}{@{}llccccc@{}}
\toprule
 & & \multicolumn{4}{c}{$\alpha=0.1$ (target 0.9)} & $\alpha=0.2$\\
\cmidrule(lr){3-6}\cmidrule(l){7-7}
rule & basis & $\tau{=}0.5$ & 0.75 & 0.8 & 0.9 & $\tau{=}0.9$\\
\midrule
DC & instance & 0.988 & 0.989 & 0.993 & -- & 0.987\\
 & unit & 0.972 & 0.976 & 0.985 & -- & 0.972\\
 & single & 0.978 & 0.973 & 0.978 & -- & 0.968\\
\midrule
single-draw & instance & 0.985 & 0.963 & 0.948 & 0.918 & 0.811\\
 & unit & 0.964 & 0.914 & 0.885 & 0.818 & 0.592\\
 & single & 0.963 & 0.883 & 0.854 & 0.760 & 0.521\\
\midrule
seed-mean & instance & 0.964 & 0.882 & 0.854 & 0.765 & 0.549\\
 & unit & 0.909 & 0.753 & 0.688 & 0.526 & 0.282\\
 & single & 0.887 & 0.702 & 0.645 & 0.512 & 0.268\\
\bottomrule
\end{tabular}

\vspace{2pt}
\parbox{\columnwidth}{\scriptsize Means over 300 splits; target 0.8 for $\alpha=0.2$. Instance: per test instance, with the three-instance unit score (the basis of Table S7). Unit: all three instances of a test placement, same calibration. Single: one capacity instance per placement and no maximum, mean over the three capacities. --: not certifiable with $M=20$.}
\end{table}

\subsubsection{\texorpdfstring{On OpenROAD, calibration on fourteen designs certifies the target at $\alpha=0.1$}{On OpenROAD, calibration on fourteen designs certifies the target at alpha=0.1}}\label{sec:res-budget}
The $\tau$-content framework applies to ORFS with $P(\cdot\mid x)$ the law of $T(x\oplus\nu)$ over the clock-period perturbation. We use only the 16 perturbed runs as draws, because by construction the base run is not a random draw (factor exactly 1, stock constraints). With $M=16$, Corollary~\ref{cor:draws} allows $\tau<0.866$ at $\alpha=0.1$ ($\tau<0.904$ at $\alpha=0.2$; Table S10 gives the budget for 17 draws), so the binding constraint is the number of units: at $\tau=0.75$ a finite threshold needs $n\ge7$ units at $\alpha=0.2$ and $n\ge11$ at $\alpha=0.1$, which is 48--294 run-hours per ten units for the five original designs.

On the fourteen designs of Section~\ref{sec:setup-orfs}, the base run of each design supplies the predictor and its 16 perturbed runs the draws. Both predictors have no fitted parameters and, as the base run is deterministic, are fixed functions of the design: the \emph{placement} predictor reads the wirelength estimate and setup slack that ORFS reports after detailed placement; the \emph{rerun} predictor is the base run's own final label. At $(\tau,\alpha)=(0.75,0.1)$ ($k=16$, $\alpha'=0.090$) the threshold is still the largest of the fourteen unit scores (below it only from $n=22$ on); the certified half-widths are 0.611 log units for WL and 0.175 of the period for WNS with the placement predictor, and 0.208 (WL), 0.060 (WNS) and 5.11 ($\log(1+\mathrm{DRV}_0)$) with the rerun predictor. One sky130/jpeg run (2144 violations, against at most 342; Section~\ref{sec:res-ldspread}) sets this last width; without it, 3.83. At $\alpha=0.2$, fourteen units are the fewest for which the threshold is the second-largest unit score, so in every column the largest-score unit lies outside its interval (0, 3, 10, 10 and 14 of its 16 draws inside, in the above order: sky130/gcd, sky130/riscv32i, ng45/gcd, sky130/gcd, sky130/jpeg). This rank alone, not a lower score, makes the half-widths narrower than with twelve units: 0.493 and 0.135 (placement), 0.056, 0.046 and 2.49 (rerun). For one fitted interval the statement is weaker: for i.i.d.\ designs and continuous scores, the conformal step with the largest of fourteen scores as threshold follows a Beta(14,1) law, so at $\alpha=0.1$, with probability 0.9 over calibration sets, the interval reaches content 0.75 on at least a 0.83 fraction of new designs ($0.1^{1/14}=0.848$, less $\delta_{16}=0.010$) (training-conditional validity~\cite{vovk2013}). Single designs set the widths, the two gcd designs (545 and 719 standard cells, missing timing by 127\pct{} and 63\pct{} of the period) three of the five at $\alpha=0.1$ (Table S10b); without them, twelve units still certify $\alpha=0.1$, with placement-WL, rerun-WL and rerun-WNS half-widths of 0.496, 0.059 and 0.046. The certified intervals are wide: $\times0.54$--$\times1.84$ of the WL estimate with the placement predictor, which is biased per design by 0.10--0.60 log units against a within-design s.d.\ of 0.002--0.045, and, with the rerun predictor at $\alpha=0.1$, $\times0.81$--$\times1.23$ of the base run's WL and a factor of 165 either way in $1+\mathrm{DRV}_0$ (46 without the 2144-violation run; 12 at $\alpha=0.2$).

A leave-one-design-out check with thirteen calibration units repeats the MiniFlow comparison on real runs (Table S10c). DC (at both levels) and the plug-in rule (rank 13 of 13 at $\alpha=0.1$, 12 at $\alpha=0.2$) cover every held-out design whose own score is not among the largest one or two of the fourteen, so their counts (${\ge}13$ and ${\ge}12$) restate the rank argument; the informative rows are those of single-draw and seed-mean CP. With the placement predictor, model error sets every threshold, and all four rules reach content 0.75 on 11.5--13 of 14 designs. With the rerun predictor, nuisance sets them: seed-mean CP reaches 7 of 14 for WNS at both levels, 12 and 10 for $\mathrm{DRV}_0$ and 13 and 11 for WL at $\alpha=0.1$ and 0.2 (targets 12.6 and 11.2), and single-draw CP 10.4--12.7 on average; DC intervals are 1.1--2.9 and 1.4--3.2 times as wide as plug-in and single-draw ones. Each rate is coarse (at true content 0.75 a design shows ${\ge}12$ of 16 runs inside with probability 0.63), and averaging draws fails clearly for slack (a count of probability 0.0002 and 0.012 at true rates of 0.9 and 0.8 if outcomes were independent; the folds share calibration units) but not detectably for $\mathrm{DRV}_0$ and WL. Holding out whole RTL families (aes, ibex and gcd each across three platforms, jpeg across two) changes no DC or plug-in count and one seed-mean count by one (Section S5). Fresh runs (22--24 on each of eight designs, same build and nuisance law; Table S10e) keep the content of every calibration unit at 0.86 or more at $\alpha=0.1$, a check of the within-unit step of Theorem~\ref{thm:ld} only. At $\alpha=0.2$ the largest-score unit sky130/riscv32i (placement WNS) has 2 of its 22 fresh runs inside; the other contents are 0.77--1. Section S5 repeats the leave-one-design-out check on these runs.

DC also certifies a fitted predictor (Table S10d): the ridge model of the interval task, fitted to the one-knob runs of the five original designs. On the seven further designs other than ng45/picorv32 and sky130/jpeg, disjoint from its training data, $(0.75,0.2)$ is certified with half-widths 0.687 (WL), 1.333 (WNS) and 10.05 ($\log(1+\mathrm{DRV}_0)$), against 0.611 and 0.174 for the placement predictor on the same units; $\alpha=0.1$ needs $n\ge11$, and adding the training designs as units would violate Assumption~\ref{ass:unit}. Adding ng45/picorv32, also disjoint, leaves the WL and $\mathrm{DRV}_0$ half-widths unchanged (Section S5); the WNS column is not extended, because our refit does not reproduce the saved WNS fit (training $R^2$ 0.7196 in the author-supplied file, 0.23--0.69 in our refits). The model's bias on designs unlike its training set (ASAP7 and the gcd designs) sets the widths: the guarantee does not depend on the predictor, but its usefulness does.

\subsection{Risk-Controlled Flow Decisions}\label{sec:res-dec}

\subsubsection{CRC over cluster units keeps the hotspot miss rate within budget}
\begin{figure}[t]
\centering
\includegraphics[width=\columnwidth]{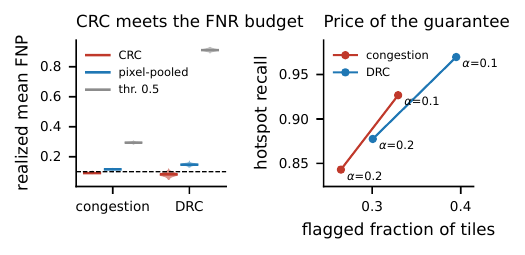}
\caption{Hotspot CRC on CircuitNet-N14 (ID protocol) meets the 0.1 FNP budget where pixel-pooled calibration and a 0.5 threshold do not, at the price of flagged area. Left: distribution of the realized mean FNP over 300 splits (dashed: budget). Right: recall against flagged area for CRC at $\alpha\in\{0.1,0.2\}$.}
\label{fig:crc}
\end{figure}

With an FNR budget of 0.1, CRC over cluster units gives a mean FNP of 0.091 for congestion and 0.082 for DRC hotspots (Table S11, Fig.~\ref{fig:crc}). Pixel-pooled calibration, which treats pixels as exchangeable, exceeds the per-design budget (0.117 and 0.148), because pixel-level recall is dominated by designs with many hotspots. A fixed threshold of 0.5 misses 0.294 of the congestion and 0.911 of the DRC hotspots; CRC corrects the poorly scaled DRC probabilities without retraining. The guarantee is on the mean over calibration sets: the DRC FNP exceeds $\alpha$ in 0.090 of the splits (97.5th percentile 0.107).

On a new family, pooled CRC fails as pooled CP does (worst held-out family: FNP 0.173 for congestion and 0.697 for DRC), whereas in-family recalibration stays within budget. So does the family-min rule, without data from the new family (worst family: 0.048 and 0.046). It is the only rule here that meets its budget on unseen families, but empirically, without a guarantee, and with the largest sets in Table S11.

\begin{figure}[t]
\centering
\includegraphics[width=\columnwidth]{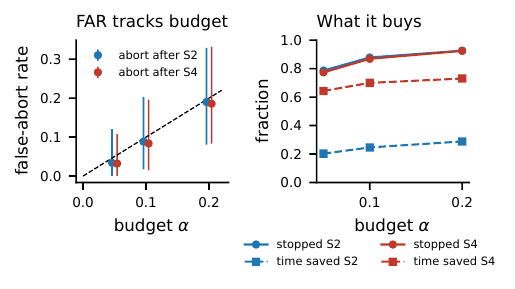}
\caption{Doomed-run abort on MiniFlow: the realized false-abort rate tracks the budget, and most doomed runs are stopped. Left: false-abort rate against the budget (mean and 2.5--97.5\% band over 300 splits; dashed: $y=x$). Right: fraction of doomed runs stopped and of downstream time saved.}
\label{fig:abort}
\end{figure}

The guarantee is expensive. At a 10\% per-design FNR, the congestion predictor recovers 0.927 of the hotspot tiles while flagging 0.329 of the die, and the DRC predictor recovers 0.970 while flagging 0.395, at low precision (Table S11). This gap measures the placement-only predictor, not the calibration; CRC exposes it as set size. A per-pixel guarantee would be the wrong target: CRC on per-image pixel miscoverage meets its budget (0.094) yet leaves 0.675 of the \emph{congested} tiles uncovered, because the 90\% of tiles with near-zero overflow dominate the average (Table S12).

\subsubsection{Label-conditional calibration bounds false aborts}
A MiniFlow run is \emph{doomed} if its routed hotspot count exceeds 20 GCells; 0.652 of the test runs are doomed. For a budget of 0.10, label-conditional calibration keeps the false-abort rate at 0.088 when the decision is taken after global placement (S2) and at 0.084 after detailed placement (S4), and it stops 0.878 and 0.869 of the doomed runs (Table S13, Fig.~\ref{fig:abort}). The uncalibrated threshold 0.5 lands at nearly the same operating point after S2 (FAR 0.116, recall 0.909), so calibration does not buy a better operating point here. It buys a level that is set in advance and holds in expectation: the fixed threshold exceeds the 0.10 budget on average and in 0.847 of the splits, against 0.353 of the splits for the calibrated rule, whose mean is within budget. Joint-loss CRC, which bounds $\Pr\{\text{abort}\wedge\text{good}\}$ rather than $\Pr\{\text{abort}\mid\text{good}\}$, has a conditional FAR of 0.257: choosing the right risk functional matters as much as calibrating it. A threshold on calibrated probabilities in the style of Gunter \emph{et al.}~\cite{gunter2024risk} (abort if the calibrated doom probability is at least $1-\alpha$; rerun with newer library versions) keeps the FAR at 0.009--0.052 for $\alpha=0.05$--0.2 and stops 0.70--0.83 of the doomed runs (Table S13): its FAR stays far below $\alpha$ instead of tracking it. The FAR split band is wide because each split has only $\approx38$ good calibration units.

In machine time, aborting after S2 at $\alpha=0.1$ removes 0.246 of the downstream (S3--S5) CPU time of all test runs but only 0.098 of the total flow time (Section S6).

\section{Implications for ML-EDA Practice}\label{sec:impl}
For designs from families with calibration data, ConformalEDA bounds three quantities that no point metric bounds: the per-design hotspot miss rate on CircuitNet-N14 and, on MiniFlow, the probability of aborting a run that would have succeeded and, given $M>\log\alpha/\log\tau$ label draws per calibration unit, the probability that the interval of a new design misses more than $1-\tau$ of its label distribution. The uncertainty baselines certify none of them. On the congestion target, Gaussian, ensemble and MC-dropout intervals over-covered in distribution at 1.7--2.1$\times$ the width of CP and under-covered badly on new families, and a 0.5 threshold missed 13--57\% of the congestion hotspots per design across the ID and LOFO protocols. Seven rules follow.
\begin{enumerate}
\item \emph{Split and calibrate by placement, never by sample.} Datasets that ship several samples per placement (filler variants, routing settings) violate sample exchangeability, and pooled coverage does not reveal it.
\item \emph{Merge duplicate runs before calibration}: on ORFS, inert knobs, overrides the flow ignores and clock periods equal to their written precision (0.1\,ps on the Nangate45 and SKY130 designs we checked whose synthesized netlist ignores the period, so not on ng45/picorv32) yield bit-identical runs that belong to one unit.
\item \emph{Report per-family coverage} alongside marginal coverage, and use Mondrian calibration whenever a family identifier is available at deployment.
\item \emph{Do not claim coverage on unseen designs} from fewer than about ten design families that the predictor was not trained on: with $K$ exchangeable families the family-max rule certifies at most $K/(K+1)$ confidence, and only if training treats calibration and new families alike.
\item \emph{Measure the nuisance distribution of each label before choosing the target.} On ORFS, routed wirelength and area are nearly invariant on most designs (not ng45/gcd), so single-run labels and marginal targets suffice there; WNS, TNS and, on six of the fourteen designs, $\mathrm{DRV}_0$ vary widely and need the label-distribution target and several draws per unit.
\item \emph{Do not average draws before calibrating}: calibrate on single draws for a marginal target, or use DC for a label-distribution target.
\item \emph{Choose the risk functional deliberately}: the conditional false-abort rate and the joint false-abort probability differ by a factor of three in our abort experiment.
\end{enumerate}

\section{Limitations and Threats to Validity}\label{sec:limits}
Section S10 gives further detail on each item.

\paragraph{Internal validity}
The hyperparameters of the CNN and the GBM were set once, not tuned per protocol; the guarantees do not depend on predictor quality. The 300 repetitions resample only the calibration/test partition of one fixed training split per protocol, so the bands exclude training variability; over the 4 ID and 3 LOFO training seeds (Section S4-C), ID coverage varies by at most 0.009 and the LOFO conclusions hold. The guarantees hold in expectation over calibration sets, so some split bands cross the nominal level (DRC CRC, false-abort rate) while the split means satisfy it. The MiniFlow draws are i.i.d.\ only if seeds are regarded as random labels for the router's schedule, the model behind Theorem~\ref{thm:ld}. Stratifying each set of 20 draws (five seeds at each of four thread counts) only lowers the upper tail of the Step-1 count in the proof of Theorem~\ref{thm:ld} under the uniform mixture over thread counts, so the theorem applies (Section S1); the thread count, a user setting, explains 62\pct{} of the within-instance sum of squares.

\paragraph{Construct validity}
\emph{Thresholds and losses.} The hotspot and doom thresholds of Section~\ref{sec:setup} are choices that change set sizes and recalls, not validity. The CRC losses count designs without hotspots as zero loss, which lowers the mean FNP relative to an FNR over designs that have hotspots.

\emph{Counting basis.} The CircuitNet tables report coverage by test sample, whereas Proposition~\ref{prop:group} bounds a unit-level probability; unit-level values are given in the text for Tables S1 and S4 only. On MiniFlow only Table~\ref{tab:basis} has the per-unit and single-input bases; the other analyses count per instance with the three-instance unit score, on which single-draw CP has a margin that single-input units do not give it. Contents are estimated from 20 independent draws on MiniFlow and from 17 draws (14--17 distinct inputs) on ORFS, which is coarse; eight ORFS designs add 22--24 fresh runs.

\emph{Nuisance family.} The coverage target is defined relative to a chosen nuisance distribution. On ORFS we used a single family, the clock-period scaling of Section~\ref{sec:setup-orfs}, which also scaled the input and output delays on every design whose constraint files we checked except ng45/dynamic\_node (Section S2-D); for ng45/picorv32 and sky130/jpeg it is unchecked, so their sharing the other designs' nuisance law is assumed, and on ng45/picorv32, whose netlist itself varies (timing-driven mapping may respond to the period), that law differs in kind. Part of the spread, in power above all, is a smooth response rather than nuisance (not on ng45/picorv32: $r^2=0.015$ against the clock factor), and other semantically equivalent perturbations (cell or net renaming, netlist reordering) may induce wider or narrower distributions; eight runs each of a 0.5--1.5\pct{} jitter of the placement density margin on two SKY130 designs give $\mathrm{DRV}_0$ CVs of 69\pct{} (clock family: 65--66\pct), and one run failed (Section S5). Timing CVs are relative to a slack that is small against the period and are not commensurable with wirelength CVs. On the two gcd designs and ng45/dynamic\_node, which miss timing by 50--127\pct{} of the period, a $0.5\pct$ period change is small against the violation, and the CV of WNS (1.2--2.1\pct) says little. We did not separate the WNS variance left by a linear response to the period into path changes and other causes, which needs the critical-path arrival times of each run.

\emph{Proxies and preprocessing.} $\mathrm{DRV}_0$ is a proxy for routing difficulty (Section~\ref{sec:setup-orfs}). For CircuitNet, the reading of the filler codes is inferred, the alignment of the early-global-routing and GR maps is assumed, and small negative values from the inherited bicubic resizing are clipped.

\paragraph{External validity}
\emph{CircuitNet-N14.} Our subset covers five of the eight N14 designs with unequal family sizes (zero-riscy contributes 3456 of the 3818 samples). The labels come from a commercial flow that we cannot rerun, and the dataset has neither multi-draw labels nor layouts. The weak placement-only predictors, trained on $64\times64$ maps for CPU budget, are the reason the guaranteed sets are large. The unit merges only bit-identical inputs and filler twins; near-duplicate placements remain in different units, and calibration at the coarser 1333-cluster grouping of our companion audit~\cite{leakaudit} is untested. No experiment tests Proposition~\ref{prop:fam} under its own premise: in every LOFO and LODO protocol the predictor is trained on the calibration families and $K=4$. A test needs mutually disjoint training, calibration and test families in numbers that make $K/(K+1)$ informative, for example all eight N14 designs together with a second dataset.

\emph{MiniFlow} is not a production flow: its netlists are small (nine of 12, up to 23.8k cells), pins sit at cell centers, there is no clock-tree synthesis, routing is 2-D with uniform capacity, the delay model is linear for cells and Elmore for wires, and its library is uncharacterized. Its seeds and thread counts emulate nuisance without being fitted to the real flow, although its spreads fall in the ORFS ranges (routed-wirelength CV 0.4--4.8\pct{} against 0.20--4.8\pct; hotspot-count CVs 7--160\pct{} against $\mathrm{DRV}_0$ CVs of 2.0--265\pct, a different quantity). The MiniFlow results therefore show that DC behaves as the theory predicts under emulated nuisance, and no more. Every MiniFlow test design also appears in training and calibration, so these results are in-distribution. Global placement dominates its runtime, so the saved-time fractions are not portable.

\emph{OpenROAD.} The ORFS runs cover five designs, and for the label-distribution study nine more, with one ORFS commit, OpenROAD build and thread setting and one nuisance family. The interval experiment uses a linear predictor and one draw per one-knob configuration; its leave-one-design-out numbers illustrate failure modes and are not estimates of cross-design accuracy. The fourteen-design certificate uses predictors without fitted parameters (a fitted ridge model is certified only at $\alpha=0.2$ on the seven or eight designs outside its training set, with wider intervals), and its comparison of rules rests on fourteen held-out designs, eight of them with fresh runs. The designs were chosen, not sampled, so the exchangeability of a new design with them is assumed, including the two small gcd designs that miss timing by over half a period and set three of the five widths at $\alpha=0.1$. The ORFS evidence does not cover hotspot CRC (no per-tile maps were extracted), doomed-run abort (the only doomed run is the time-out) or any result on CircuitNet labels, and we do not quantify the noise of any commercial tool. Larger designs, closed-loop use of the hotspot sets and of the abort rule, validation in a commercial flow, and the selection of timing-critical flip-flops remain open.

\section{Conclusion}
Whether a conformal guarantee holds for a physical-design predictor is decided by the unit over which it is calibrated. Samples must be grouped into exact-duplicate clusters, because a split through clusters can lower the coverage of new placements to $(1-\alpha-\rho)/(1-\rho)$, a bound that a public benchmark nearly reaches. Design families, not samples, limit cross-design statements: on commercial-tool labels and on 146 OpenROAD runs alike, only calibration data from a new design restored interval coverage on it. The label of a fixed design is a distribution under semantically irrelevant perturbations, narrow for routed wirelength and area on most designs but, for timing and, on six of fourteen designs, for DRVs, as wide as the effect of most single-knob changes where both were measured; multi-draw calibration certifies a coverage target for it given enough draws per unit and enough units. On fourteen OpenROAD designs it certifies $\tau=0.75$, $\alpha=0.1$ for a new design exchangeable with them, whereas, with a completed run as predictor, averaging the runs before calibration reaches content 0.75 for slack on only half of the held-out designs. Calibrated over these units, the layer met its coverage and risk budgets, where sample-level CP, ensembles, MC dropout and likelihood intervals missed them or met them without a guarantee. Evaluations of learned EDA predictors should report per-design coverage or risk on units known to be absent from training, and datasets should record their duplicate structure and, for timing and DRV labels, more than one run per configuration. The next experiments are enough units, disjoint from a fitted predictor's training set, that the threshold at $\alpha=0.1$ is no longer the largest score ($n\ge22$), and more than one nuisance family.

\section*{Acknowledgment}
Generative AI tools were used to polish the language of this manuscript.

\clearpage


\section*{Supplementary material}

# Supplementary Material for “ConformalEDA: Coverage-Guaranteed ML Predictors and Risk-Controlled Decisions in the Physical Design Flow”

Jeffery Wu
j.wu.nj2022@gmail.com

This document contains the material that the main paper refers to as Supplementary Material: the full proofs, the extended experimental protocol, and the secondary and per-design tables, figures and analyses. Its sections, tables and figures carry the prefix S. References without that prefix (for example Section VI, Table I, Fig. 3, Proposition 1, Theorem 1 and Algorithm 1) point to the main paper, and all symbols, abbreviations and protocols are those of the main paper.

## S1. Proofs

This section gives the full proofs of the formal statements of Section III, in the notation of that section.

### *A. Proof of Proposition 1 (Group-Level Validity)*

*Proof:* All members of unit $n+1$ are covered if and only if $\bar{S}_{n+1} \leq \hat{q}$. The unit scores $\bar{S}_1, \ldots, \bar{S}_{n+1}$ are exchangeable because they are the same symmetric function applied to exchangeable units. By the standard quantile lemma [1], [2], the rank of $\bar{S}_{n+1}$ among the $n+1$ unit scores is uniform on $\{1, \ldots, n+1\}$, up to ties broken in favor of coverage. Hence $\Pr\{\bar{S}_{n+1} \leq \hat{q}\} \geq \lceil (1-\alpha)(n+1) \rceil/(n+1) \geq 1-\alpha$. If $\alpha \geq 1/(n+1)$, then $\lceil (1-\alpha)(n+1) \rceil \leq n$ and $\hat{q}$ is the $\lceil (1-\alpha)(n+1) \rceil$-th smallest calibration score, so without ties $\Pr\{\bar{S}_{n+1} \leq \hat{q}\} = \lceil (1-\alpha)(n+1) \rceil/(n+1) < 1-\alpha+1/(n+1)$, which gives the upper bound. If $\alpha < 1/(n+1)$, then $\hat{q} = +\infty$ and the coverage is 1, so the upper bound needs this condition. ■

### *B. Proof of Proposition 2 (Duplicate-Leakage Coverage Bound)*

*Proof:* By continuity, $F_{\mathrm{cal}}(q^\star) = 1-\alpha$, so $F_F(q^\star) = (1-\alpha-\rho F_L(q^\star))/(1-\rho)$. The upper bound follows from $F_L \geq F_F$: $1-\alpha = F_{\mathrm{cal}}(q^\star) \geq F_F(q^\star)$. The lower bound follows from $F_L(q^\star) \leq 1$. ■

### *C. Proof of Proposition 3 (Family-Max Calibration)*

*Proof:* By exchangeability of $(Q_1, \ldots, Q_{K+1})$, which the premise on the training of the predictor provides, $\Pr\{Q_{K+1} \leq \max_{k \leq K} Q_k\} \geq K/(K+1)$, because the probability that the new family has the strict maximum is at most $1/(K+1)$. By a union bound, $\hat{q}_k^+ \geq Q_k$ holds for all $k \leq K$ with probability at least $1-K\delta$. On the intersection of the two events, $\hat{q}_{\max} \geq \max_k Q_k \geq Q_{K+1}$, so the conditional coverage on family $K+1$ is at least $1-\alpha$. For i.i.d. continuous $Q_k$, each of the $K+1$ families is the strict maximum with probability exactly $1/(K+1)$, which gives attainment. ■

### *D. Proof of Theorem 1 (Finite-Sample Label-Distribution Coverage)*

*Proof:* Define the hypothetical score $\hat{R}_{n+1}$ from $M$ draws at the test point. These draws are never observed; they are used only in the proof. *Step 1 (per-unit conservativeness).* For $q < r(x)$ we have $\Pr(E \leq q \mid x) < \tau$, so $p(x) := \Pr(E < r(x) \mid x) = \sup_{q<r(x)} \Pr(E \leq q \mid x) \leq \tau$. The event $\hat{R}_i < r(X_i)$ occurs if and only if at least $k$ of the $M$ residuals fall below $r(X_i)$. Given $X_i$, that count is $\mathrm{Bin}(M, p(X_i))$, so $\Pr\{\hat{R}_i < r(X_i) \mid X_i\} \leq \Pr\{\mathrm{Bin}(M, \tau) \geq k\} = \delta_k$ by stochastic monotonicity of the binomial in $p$. *Step 2 (conformal step).* The scores $\hat{R}_1, \ldots, \hat{R}_{n+1}$ are exchangeable, so $\Pr\{\hat{R}_{n+1} > \hat{q}\} \leq \alpha'$ by the quantile lemma. *Step 3 (combination).* If $\hat{R}_{n+1} \leq \hat{q}$ and $r(X_{n+1}) \leq \hat{R}_{n+1}$, then $r(X_{n+1}) \leq \hat{q}$, that is, $\pi_{C_{\hat{q}}}(X_{n+1}) \geq \tau$. A union bound gives $\Pr\{\pi < \tau\} \leq \alpha' + \delta_k$. ■

*Stratified draws.* On MiniFlow each set of 20 draws holds five seeds at each of four thread counts. Given $X_i$, the count in Step 1 is then a sum of independent Bernoulli variables with unequal probabilities $p_t(X_i)$ ($t = 1, \ldots, 4$, five each), whose mean $\bar{p}(X_i)$ is the probability under the uniform mixture over thread counts and is at most $\tau$ when the nuisance distribution is defined as that mixture. For such a Poisson-binomial count $S$, a classical comparison due to Hoeffding gives $\Pr\{S \geq k\} \leq \Pr\{\mathrm{Bin}(M, \bar{p}) \geq k\}$ whenever $k \geq M\bar{p}+1$ [54], and the right-hand side is at most $\delta_k$ by monotonicity. Every

MiniFlow setting of Table I satisfies $k \geq M\tau + 1$ ($k = 15$, 19, 20 and 20 against 11, 16, 17 and 19), so Step 1, and with it the theorem, holds for the stratified draws. A numerical check over 20,000 random choices of the four probabilities with mean $\tau$ gave a stratified tail of at most 0.999 times the binomial tail in each of these settings. The B draws are stratified in the same way, so the estimated content refers to the same mixture.

### *E. Proof of Corollary 1 (Draw Complexity)*

*Proof:* $\delta_k = \Pr\{\mathrm{Bin}(M, \tau) \geq k\}$ is non-increasing in $k$, so $\delta_k \geq \delta_M = \tau^M$ for every $k \leq M$. Theorem 1 certifies $(\tau, \alpha)$ label-distribution coverage only through $\alpha' = \alpha - \delta_k > 0$, that is, only if $\delta_k < \alpha$ for some $k$, which requires $\tau^M < \alpha$. Taking logarithms, with $\log \tau < 0$, gives $M > \log \alpha / \log \tau$. For $\alpha = 0.1$ the bound $\log 0.1 / \log \tau$ is 3.32, 8.00, 10.32 and 21.85 at $\tau = 0.5$, 0.75, 0.8 and 0.9, which gives the listed minima 4, 9, 11 and 22. ■

### *F. Proof of Proposition 4 (False-Abort Control)*

*Proof:* Conditional on $D_{n+1} = 0$ and on the number $n_0$ of good calibration units, the scores $\hat{d}$ of the good units and of the test unit are exchangeable. The quantile lemma gives $\Pr\{\hat{d}(X_{n+1}) > \hat{\lambda} \mid D_{n+1} = 0, n_0\} \leq \alpha$, and averaging over $n_0$ completes the proof. This is the label-conditional (Mondrian) form of CRC with the 0–1 loss $L(\lambda) = \mathbf{1}\{\hat{d} > \lambda\}$ restricted to good runs [3], [4]. ■

### *G. Remarks on Propositions 1 and 2 and on Weighted CP*

Replacing the maximum by the score of one randomly drawn member per unit gives exact marginal coverage for a random member, the subsampling method of Dunn *et al.* [5].

The lower bound of Proposition 2 applies the mixture argument of [6, Lemma 1] to the fresh component of the calibration mixture. The statement is about population quantiles; the finite-sample split-conformal threshold adds at most $1/(n+1)$ to the right-hand side. The lower bound is sharp: if $F_L$ is replaced by a point mass at the smallest attainable score (leaked samples are fitted perfectly) and $F_F$ is continuous, then $F_{\mathrm{cal}}(q^\star) = 1 - \alpha$ still holds for $\rho < 1 - \alpha$, $F_L(q^\star) = 1$, and the lower bound is attained.

*a) Weighted CP:* Pure covariate shift, the setting in which likelihood-ratio weighting restores coverage [7] (Section III-C), means that $P_{Y|X}$ is shared and only $P_X$ changes. The unlabeled test-family placements from which we estimate $w$ exist before the new design is routed.

## S2. EXTENDED EXPERIMENTAL PROTOCOL

This section completes Section V with the details that the main paper summarizes.

### *A. Calibration Procedures*

Algorithms S1 and S2 state the group-level and Mondrian rules and the two risk-controlled decisions analyzed in Section III; Algorithm 1 states distribution calibration. The Mondrian mode of Algorithm S1 is the appropriate tool when a design team recalibrates on a few placements of its own block.

**Algorithm S1** Group-level / Mondrian split CP

**Require:** calibration samples with scores $s_{ij}$, unit ids $i$, family ids $g_i$; level $\alpha$; mode $\in$ {pooled, Mondrian, family-max}<br>
$\bar{s}_i \leftarrow \max_j s_{ij}$ (unit score; duplicate cluster $\rightarrow$ one unit)<br>
**if** mode = pooled **then**<br>
    $\hat{q} \leftarrow \mathrm{Q}_{1-\alpha}(\{\bar{s}_i\})$<br>
**else if** mode = Mondrian **then**<br>
    $\hat{q}_k \leftarrow \mathrm{Q}_{1-\alpha}(\{\bar{s}_i : g_i = k\})$ for each family $k$; use $\hat{q}_{g(x)}$<br>
**else**<br>
    for each family $k$: $\hat{q}_k^+ \leftarrow$ the $\ell^\star$-th order statistic of $\{\bar{s}_i : g_i = k\}$, with $\ell^\star = \min\{\ell : \Pr[\mathrm{Bin}(n_k, 1 - \alpha) \geq \ell] \leq \delta\}$<br>
    $\hat{q} \leftarrow \max_k \hat{q}_k^+$ (Prop. 3)<br>
**end if**<br>
**return** $C(x) = \{y : S(x, y) \leq \hat{q}\}$

*a) Cost:* Calibration is a sort of $n$ unit scores, $O(n \log n)$, preceded for DC by one pass over the $M$ draws of each unit; inference is one comparison per sample or tile. The expensive part is the production of $M$ calibration labels per unit. This cost is paid once per technology and flow recipe, and regression runs that a design team already archives may cover part of it.

**Algorithm S2** Risk-controlled flow decisions

**Require:** **(a) hotspots:** per-tile probabilities $\hat{p}$, true sets $\mathcal{Y}$, units; **(b) abort:** doom scores $\hat{d}$ and outcomes $D$ for one run per calibration unit; level $\alpha$

**(a)** for a grid $t_1 > t_2 > \ldots$ of thresholds, compute $\bar{L}_i(t) = \mathrm{mean}_j \mathrm{FNP}_{ij}(t)$ per unit

$\hat{t} \leftarrow \max\{t : \frac{n}{n+1}\frac{1}{n}\sum_i \bar{L}_i(t) + \frac{1}{n+1} \leq \alpha\}$; output $\mathcal{H}(x) = \{g : \hat{p}_g \geq \hat{t}\}$ (Eq. (2))

**(b)** $\hat{\lambda} \leftarrow \mathrm{Q}_{1-\alpha}(\{\hat{d}_i : D_i = 0\})$; abort a new run iff $\hat{d}(x) > \hat{\lambda}$ (Prop. 4)

## *B. CircuitNet-N14*

*Inputs and targets.* Section V-A lists the seven placement-stage input maps and the four targets. We exclude the early-global-routing and GR maps on purpose: CircuitNet's reference DRC task feeds GR overflow maps to the DRC model, which uses a later-stage output as an input, a stage leakage that our companion audit studies [8]. The maps are resized to $256 \times 256$ as in CircuitNet, clipped at 0 to remove bicubic undershoot, average-pooled to $64 \times 64$, scaled per channel, $\log(1 + \cdot)$-transformed and standardized with training-set statistics. Three samples that lack DRC maps are excluded from the DRC tasks, and the design-level scalars are computed on native-resolution maps.

*Base predictors.* The main predictor is a RouteNet-style fully convolutional encoder–decoder [9] (CNN) with three resolution levels (16/32/64 channels), skip connections, and dropout $p = 0.1$ in the bottleneck and decoder. It has four pixel heads (congestion mean $\mu$, congestion log-scale $\log \sigma$, congestion-hotspot logit and DRC-hotspot logit) and a pooled-bottleneck MLP head that outputs, for each scalar, $\mu$, $\log \sigma$ and the quantiles $\{0.05, 0.10, 0.90, 0.95\}$. The loss sums Gaussian negative log-likelihood terms (congestion map and scalars), class-weighted cross-entropy terms (hotspot heads) and pinball losses (scalar quantiles). Training runs for 15 epochs of 640 family-balanced draws (sampling weight $\propto n_{\text{family}}^{-1/2}$) with AdamW, a one-cycle learning rate and horizontal flips, on CPU (4–40 minutes per model).

*Baselines.* The deep ensemble [12] averages the four ID seeds and uses the mixture variance, and MC dropout [13] uses $T = 10$ stochastic passes and adds the aleatoric $\sigma$ of the likelihood head [10], [11]. The other baselines are those of Section V-A.

## *C. MiniFlow*

Of the six MiniFlow stages of Section V-B, global placement (S2) is ePlace-style and electrostatic [14], [15], legalization (S3) uses the Tetris or the Abacus algorithm, and static timing analysis (S6) uses a linear, NLDM-free cell delay $d_{\text{cell}} = D_0 + R_{\text{drv}} C_{\text{load}}$ ($C_{\text{load}}$: wire capacitance of the net plus the input capacitances of its sinks) and an Elmore wire delay along the routed tree from the driver to each sink (wire resistance $0.004\,\mathrm{k\Omega}/\mu\mathrm{m}$, capacitance $0.20\,\mathrm{fF}/\mu\mathrm{m}$); Section VIII refers to this model. Our draws re-run only S5, so the delay model does not enter the label draws. Of its 12 ISCAS'85/'89 and EPFL netlists we use the nine with fast routing: c2670, c5315, c7552, s5378, s9234, s13207, s15850, s35932 and s38417 (1.3k–23.8k cells).

*Placements and draws.* The 360 placements come from 20 seeds of the default configuration (utilization 0.65, target density 0.80) and 5 further seeds under each of four variants, utilization $\in \{0.60, 0.70\} \times$ target density $\in \{0.75, 0.90\}$, which gives $9 \times (20 + 20) = 360$. The A draws use the router seeds $7000 + j$ and the B draws the seeds $8000 + j$, both with the thread count cycling over $\{2, 4, 8, 16\}$.

*Features.* The predictors of Section V-B use features of the S4 (or S2) checkpoint: design size, IO ratio, capacity, half-perimeter wirelength, density overflow, legalization displacement, and summary statistics of a capacity-normalized GCell RUDY map.

## *D. OpenROAD-flow-scripts*

All ORFS runs of Section V-C [16], [17], on all fourteen designs, used commit `eda8e55`; the runs of the twelve earlier designs ran under Ubuntu 24.04 (WSL2), and the run records of ng45/picorv32 and sky130/jpeg do not state the operating system; the floorplan log of every run reports OpenROAD 26Q4-518-gbc739caf43. The synthesis logs report Yosys 0.68+ for eleven designs; for asap7/aes, asap7/gcd and ng45/dynamic_node the kept synthesis log prints no version, although synthesis ran from the same checkout. Each of the five designs of the interval study has three kinds of run:

- one *base run* and 16 *perturbed runs* (clock period scaled by a factor from $\mathcal{U}(0.995, 1.005)$), which form the 17 nuisance draws of the design;
- *one-knob runs*, each of which changes a single flow setting: `ABC_AREA`, `SYNTH_HIERARCHICAL` (synthesis); `CORE_UTILIZATION±3` (floorplan); `PLACE_DENSITY_LB_ADDON±0.05`, `GPL_TIMING_DRIVEN=0`, `GPL_ROUTABILITY_DRIVEN=0` (placement); `CTS_CLUSTER_SIZE×0.5`/`×2` (clock-tree synthesis, SKY130 only); `ROUTING_LAYER_ADJUSTMENT±0.1` and `TNS_END_PERCENT` at 50 and 100 (global routing).

In total 146 runs completed (80 perturbed, 61 one-knob, 5 base); Table S15 lists the 62 one-knob runs by design. One further one-knob run, sky130/ibex with `GPL_ROUTABILITY_DRIVEN=0`, had not converged in detailed routing after more than

40 h and was terminated; we count it as a time-out, and it contributes no label. Every run reports the ORFS per-stage metrics, of which 497 are non-runtime quality-of-result (QoR) values; the mean wall time of the 17 nuisance draws of a design is 0.28–1.73 h (0.28–1.79 h over all of its runs), and 0.98 h over all 146 runs.

*Nine further designs.* The designs aes, ibex and gcd on ASAP7, riscv32i, gcd and jpeg on SKY130HD, and dynamic_node, gcd and picorv32 on Nangate45 (Section V-C) each have one base and 16 perturbed runs and no one-knob runs, 153 runs in all; the 16 perturbed runs of ng45/dynamic_node are the repeat made after the first script missed its literal period, and they replace the ineffective first set. The mean wall time per design is 0.03–1.39 h. All 153 runs completed with a final DRC count of 0, and none was excluded. sky130/jpeg has the RTL of ng45/jpeg; wherever design families are held out (Section S5), the two form one jpeg family.

*ng45/picorv32 and sky130/jpeg.* These two designs were run last, in one later campaign with the same commit, OpenROAD build (26Q4-518-gbc739caf43, Yosys 0.68+) and stock configurations; every one of the 34 command lines sets `NUM_CORES=4`, and all 34 runs returned code 0 and reached a final DRC count of 0. Their 16 perturbed runs each have clock factors in $[0.9956, 1.0048]$ (ng45/picorv32) and $[0.9952, 1.0045]$ (sky130/jpeg), and the scaled period is recorded for 16 of 16 runs of each design; every recorded period divided by its factor equals the base period (0.9 ns and 5.0 ns). The mean wall time over the 17 runs is 0.32 h for ng45/picorv32 (5.4 h in total) and 1.39 h for sky130/jpeg (23.6 h), 29.0 h for the 34 runs; how many of them ran concurrently is not recorded. Over the 16 perturbed runs, routed WL, WNS and $\mathrm{DRV}_0$ take 16, 16 and 16 distinct values on ng45/picorv32 and 15, 16 and 14 on sky130/jpeg; the final designs have about 18.7k and 46.3k standard cells (medians 18689 and 46340). On ng45/picorv32 alone the synthesized netlist changes with the perturbation: its 17 runs report 17 distinct synthesized instance counts (15854–16877 in the perturbed runs, 16738 in the base run), whereas each of the other 13 designs has one synthesized instance count and area over its 17 runs (script `analysis/review_fixes_r13.py`). Script: `analysis/check_new_r13.py`.

Every perturbed run of the fourteen designs passed a scaled copy of the design's constraint file as `SDC_FILE`. On 13 of the 14 designs (all but ng45/dynamic_node) the copy scaled the `set clk_period` statement. On the eleven others both `create_clock` statements (real and virtual clock) use this period and the input and output delays are set to 0.2 times it, so all of them scaled with the factor, whereas the clock latency on the virtual clock is a fixed value. For ng45/picorv32 and sky130/jpeg our run records hold the scaled period of every run, but not the scaled input and output delays; until then, that these two designs follow the nuisance law of the other designs is an assumption. The final constraint files confirm this; on ng45/aes, for example, a period of 0.8200 became 0.8217, the input/output delay 0.1640 became 0.1643, and the latency stayed 0.2100. The constraints of ng45/dynamic_node have no `clk_period`: the repeat scaled the two literal `create_clock -period` values (real and virtual clock), and its 1384 input and output delays, which are absolute values, stayed unchanged. Two checks of this path (script `analysis/r7_6_identity_r12.py`): a run with factor 1.0 that passes the scaled copy as `SDC_FILE` reproduces the base run bit-identically in all 517 metric columns that are not run times on both ng45/gcd and sky130/gcd (11 run-time columns, in seconds, differ), so the path itself changes nothing and the position of a base run relative to its perturbed runs is the response of the flow to the factor; and the base run of ng45/dynamic_node, re-run in the later campaign, equals the earlier base run in all 593 such columns (again only 11 run-time columns differ).

*Fresh runs (evaluation only).* Eight of the fourteen designs have further perturbed runs that enter no calibration set and no choice of a setting: 22 on each of asap7/aes, ng45/dynamic_node and sky130/riscv32i, and 24 on each of the five interval-study designs (22 from a separate random stream and the 17th and 18th draws of the original stream), 186 runs in all. Their clock factors lie in $[0.9950, 1.0050]$; each scaled the same constraint statement as the design's calibration runs (`set clk_period` on seven designs, the two literal `create_clock` periods with unscaled input and output delays on ng45/dynamic_node, as in its repeat); every period divided by its factor equals the design's base period; all runs used the same commit and OpenROAD build and completed with return code 0. For four ng45/aes and ng45/ibex runs the exported record of the scaled statement is empty; their command lines pass the per-run constraint file, and their labels differ from the base run's. Five runs (ng45/jpeg and sky130/aes blank00/01, sky130/ibex blank00) were resumed after an interruption (their stage logs before the resume reach detailed routing in four and the post-repair check in one); without them no DC count or minimum content of Table S10e changes, and three other deterministic cells move by one. The 11 fresh runs whose period falls on a calibration run's grid point reproduce that run's labels exactly (Section S3), which confirms that the recorded periods were applied. They are not pooled into the certificate either: Theorem 1 needs the same $M$ for every unit, the other six designs have no fresh runs, and the binding constraint is the number of units, not $M$. Section S5 uses them to re-estimate contents.

*Interval task.* The features of the three labels of Section V-C are read after detailed placement (ORFS stages 3_3–3_5): for log routed WL, the global- and detailed-placement wirelength estimates, utilization, core area and instance count; for $\log(1 + \mathrm{DRV}_0)$, the same features plus the estimated wire density; for WNS divided by the clock period, the placement-stage WNS, the post-resize WNS and the TNS. A platform indicator is included, and in the ID protocol also a design indicator. The ridge penalty is $\lambda = 10^{-2}$ on standardized features.

TABLE S15
THE 62 ONE-KNOB RUNS BY DESIGN: KNOB VALUES THAT WERE RUN, AND THE TIME-OUT.

| knob | ng45/aes | ng45/ibex | ng45/jpeg | sky130/aes | sky130/ibex |
|---|---|---|---|---|---|
| `ABC_AREA` | 1 | 1 | 0 | 1 | 1 |
| `SYNTH_HIER.` | 1 | 1 | 1 | 1 | 1 |
| `CORE_UTIL.` | – | 47, 53 | 77, 83 | 32, 38 | 47, 53 |
| `PLACE_DENS._LB` | 0.15, 0.25 | 0.15, 0.25 | 0.15, 0.25 | 0.15, 0.25 | 0.20, 0.30 |
| `GPL_TIMING` | 0 | 0 | 0 | 0 | 0 |
| `GPL_ROUTAB.` | 0 | 0 | 0 | 0 | 0 (time-out) |
| `CTS_CLUSTER` | – | – | – | 10, 40 | 10, 40 |
| `ROUT._LAYER_ADJ.` | 0.4, 0.6 | 0.4, 0.6 | 0.4, 0.6 | 0.4, 0.6 | 0.4, 0.6 |
| `TNS_END_PCT` | 50, 100 | 50, 100 | 50, 100 | 50, 100 | 50, 100 |
| completed | 10 | 12 | 12 | 14 | 13 |

Values as set in each run; –: not run for this design. `TNS_END_PERCENT`=100 repeats the default, so these five runs are the explicit duplicate configurations of Section S3. 61 runs completed; sky130/ibex with `GPL_ROUTABILITY_DRIVEN=0` timed out.

## S3. THE EXCHANGEABLE UNIT: ADDITIONAL RESULTS

### *A. In-Distribution Intervals*

Table S1 gives every rule of Section VI-A1. The Gaussian head, the deep ensemble and MC dropout over-cover $\log(1 + \text{total GR overflow})$ (0.992–0.997) at 1.7–2.1$\times$ the width of CP, because no calibration step adjusts their width to held-out data. Normalized scores give narrower intervals than absolute residuals in every one of the 300 splits (Wilcoxon signed-rank $p = 6.1 \times 10^{-51}$, the smallest value that the normal approximation of the test gives for 300 differences of one sign; since the splits share units, the $p$-value is descriptive). On $\log(1 + \text{total DRC count})$ the three baselines are close to the nominal level at $\alpha = 0.1$ and below it in their worst family, with no guarantee of either; the CQR intervals, about 7 log units wide, report that the predictor is uninformative.

### *B. Leakage Under a Sample-Level Split*

Table S2 lists, for the GBM and the CNN, the coverage of fresh clusters under the three calibration sets that Section VI-A2 compares.

For hotspot CRC with the CNN of this table, the single model trained on the sample-level split (IDsample in Table S14), calibrated and tested on fresh clusters, the loss depends on the task: it is immaterial for congestion (mean FNP of 0.080 under sample-level and 0.085 under cluster-level calibration). For DRC hotspots, sample-level calibration exceeds the 0.1 budget on fresh clusters (0.127 against 0.087).

### *C. Twin-Pair Units Against Cluster Units*

Table S3 gives every row of the comparison of Section VI-A3, for scalar intervals and for hotspot CRC.

### *D. Exact Duplicates in the ORFS Runs*

This section details Section VI-A4. The 5 explicit duplicate configurations (`TNS_END_PERCENT` 100 $\rightarrow$ 100) agree with their base runs in all 497 QoR metrics, and the 22 one-knob runs that reproduce their base run bit-identically include all 10 `ROUTING_LAYER_ADJUSTMENT` runs and 3 `ABC_AREA` runs. The two cases differ. The flow logs show that `ABC_AREA` reached Yosys in all five designs, so it is genuinely inert where the QoR is unchanged, whereas the `ROUTING_LAYER_ADJUSTMENT` override never reached the global router: all five designs lie on the Nangate45 and SKY130 platforms, whose platform configurations set `FASTROUTE_TCL` to a script that hard-codes the layer adjustment, and ORFS applies the variable only when that script is unset (the ASAP7 platform script, by contrast, reads it). These 10 runs are therefore repeats of the base configuration. The rounding rule for perturbed runs is sharp: periods that differ by as much as 0.066 ps can give identical results, whereas periods that differ by only 0.056 ps but straddle a 0.1-ps boundary do not. The fresh runs of Section S2-D extend both directions of the rule to a later campaign: 23 of them share a 0.1-ps grid point with an earlier calibration run (11 runs) or with another fresh run (6 pairs), and in all 18 such pairs routed WL, $\mathrm{DRV}_0$ and WNS agree exactly, whereas none of the 5982 pairs of runs with different periods (on that grid; to $10^{-4}$ ps on asap7/aes), over the 16 calibration and the fresh runs of the eight designs, agrees in all three labels. The 0.1-ps resolution applies to the designs whose constraints give the period in ns: on asap7/aes, whose period is in ps, 12 pairs of runs on a common 0.1-ps grid point, with periods as little as 0.004 ps apart, all differ. The rule does not carry over to ng45/picorv32, although its period (0.9 ns) is recorded in ns: its 16 perturbed runs fall on 14 grid points, and both pairs on a common grid point (0.8966 and 0.8993 ns; periods 0.023 and 0.021 ps apart) differ in routed WL, $\mathrm{DRV}_0$ and WNS and in 274 and 276 of the 456 QoR metrics present in at least one run of the pair (all 632 per-stage metric columns except 29 run-time columns, and except columns missing in both runs), from synthesis on; this is also the only design whose synthesized netlist changes with the period (Section S2-D). Either its constraint file passes the

TABLE S1
DESIGN-LEVEL INTERVALS ON CIRCUITNET-N14 (ID PROTOCOL): CLUSTER-LEVEL CP MEETS THE NOMINAL LEVEL MARGINALLY, WHILE UNDER POOLED CALIBRATION THE WORST FAMILY CAN FALL FAR BELOW.

| target | method | coverage [95% band] | worst fam. | width |
|---|---|---|---|---|
| $\log(1+$*total GR overflow*$)$, $\alpha = 0.1$ *(nominal 0.9)* | | | | |
| | CNN, CP abs (group) | 0.907 [0.864,0.946] | 0.539 (VL) | 1.27 |
| | CNN, CP norm (group) | 0.902 [0.858,0.945] | 0.782 (VL) | 1.13 |
| | CNN, CQR (group) | 0.902 [0.860,0.940] | 0.824 (VL) | 1.36 |
| | CNN, CP norm, Mondrian | 0.906 [0.859,0.948] | 0.903 (ZR) | 1.12 |
| | CNN, CQR, Mondrian | 0.907 [0.861,0.945] | 0.904 (ZR) | 1.39 |
| | GBM, CP abs (group) | 0.902 [0.859,0.940] | 0.414 (OC) | 1.09 |
| | GBM, CQR (group) | 0.907 [0.872,0.943] | 0.697 (VS) | 1.40 |
| | CNN, Gaussian $\mu \pm z\sigma$ | 0.992 [0.985,0.998] | 0.991 (ZR) | 2.05 |
| | Deep ensemble (4) | 0.993 [0.987,0.998] | 0.992 (ZR) | 1.87 |
| | MC dropout ($T$=10) | 0.997 [0.995,1.000] | 0.997 (ZR) | 2.37 |
| $\log(1+$*total GR overflow*$)$, $\alpha = 0.2$ *(nominal 0.8)* | | | | |
| | CNN, CP abs (group) | 0.807 [0.752,0.864] | 0.479 (VL) | 0.93 |
| | CNN, CP norm (group) | 0.800 [0.737,0.853] | 0.703 (VS) | 0.88 |
| | CNN, CQR (group) | 0.797 [0.740,0.854] | 0.731 (VS) | 0.92 |
| | CNN, CP norm, Mondrian | 0.804 [0.745,0.858] | 0.800 (ZR) | 0.88 |
| | CNN, CQR, Mondrian | 0.802 [0.746,0.864] | 0.798 (ZR) | 0.93 |
| | GBM, CP abs (group) | 0.803 [0.746,0.852] | 0.343 (OC) | 0.81 |
| | GBM, CQR (group) | 0.809 [0.748,0.863] | 0.552 (NV) | 0.99 |
| | CNN, Gaussian $\mu \pm z\sigma$ | 0.968 [0.955,0.983] | 0.837 (VL) | 1.59 |
| | Deep ensemble (4) | 0.976 [0.963,0.988] | 0.946 (VL) | 1.46 |
| | MC dropout ($T$=10) | 0.981 [0.972,0.991] | 0.918 (VL) | 1.84 |
| $\log(1+$*total DRC*$)$, $\alpha = 0.1$ *(nominal 0.9)* | | | | |
| | CNN, CP abs (group) | 0.941 [0.908,0.966] | 0.936 (ZR) | 10.56 |
| | CNN, CP norm (group) | 0.942 [0.913,0.966] | 0.900 (OC) | 10.60 |
| | CNN, CQR (group) | 0.942 [0.911,0.965] | 0.817 (OC) | 7.45 |
| | CNN, CP norm, Mondrian | 0.945 [0.915,0.968] | 0.933 (OC) | 10.75 |
| | CNN, CQR, Mondrian | 0.945 [0.918,0.968] | 0.942 (NV) | 7.51 |
| | GBM, CP abs (group) | 0.940 [0.906,0.966] | 0.794 (VL) | 8.33 |
| | GBM, CQR (group) | 0.933 [0.894,0.963] | 0.606 (VL) | 5.83 |
| | CNN, Gaussian $\mu \pm z\sigma$ | 0.904 [0.884,0.921] | 0.796 (OC) | 6.93 |
| | Deep ensemble (4) | 0.906 [0.887,0.923] | 0.897 (VL) | 6.75 |
| | MC dropout ($T$=10) | 0.906 [0.887,0.924] | 0.881 (OC) | 7.40 |
| $\log(1+$*total DRC*$)$, $\alpha = 0.2$ *(nominal 0.8)* | | | | |
| | CNN, CP abs (group) | 0.875 [0.829,0.909] | 0.689 (NV) | 4.85 |
| | CNN, CP norm (group) | 0.875 [0.831,0.908] | 0.678 (VL) | 4.93 |
| | CNN, CQR (group) | 0.873 [0.824,0.912] | 0.680 (NV) | 4.84 |
| | CNN, CP norm, Mondrian | 0.876 [0.824,0.914] | 0.858 (NV) | 3.98 |
| | CNN, CQR, Mondrian | 0.872 [0.820,0.912] | 0.855 (NV) | 4.66 |
| | GBM, CP abs (group) | 0.855 [0.807,0.897] | 0.574 (VL) | 4.34 |
| | GBM, CQR (group) | 0.859 [0.805,0.900] | 0.500 (VL) | 2.46 |
| | CNN, Gaussian $\mu \pm z\sigma$ | 0.881 [0.859,0.900] | 0.692 (OC) | 5.40 |
| | Deep ensemble (4) | 0.890 [0.869,0.907] | 0.820 (VL) | 5.26 |
| | MC dropout ($T$=10) | 0.888 [0.866,0.907] | 0.767 (VL) | 5.76 |

Coverage: fraction of test samples covered, mean over 300 cluster-level splits with the 2.5–97.5% split band. “Worst fam.”: $\min_f$ of the per-family coverage averaged over splits (not the split-average of the per-split minimum, which is lower because of small-family noise). Width: mean of the median per-split interval length in log units. “(group)”: unit-level calibration (Algorithm S1). CNN rows: seed-0 model; Table S4b gives the range over the four training seeds.

TABLE S2
DUPLICATE LEAKAGE UNDER A SAMPLE-LEVEL SPLIT: COVERAGE OF FRESH CLUSTERS COLLAPSES FOR THE GBM AND BARELY MOVES FOR THE CNN.

| model | score | group-level (fresh) | naive sample-level | leaked only |
|---|---|---|---|---|
| CNN | abs | 0.909 [0.849,0.962] | 0.894 [0.849,0.943] | 0.889 [0.855,0.930] |
| CNN | norm | 0.906 [0.838,0.962] | 0.901 [0.847,0.948] | 0.897 [0.862,0.936] |
| CNN | CQR | 0.904 [0.842,0.965] | 0.915 [0.864,0.955] | 0.919 [0.885,0.955] |
| GBM | abs | 0.906 [0.838,0.967] | 0.505 [0.294,0.690] | 0.013 [0.000,0.026] |
| GBM | CQR | 0.903 [0.831,0.966] | 0.589 [0.513,0.698] | 0.572 [0.510,0.632] |
| Prop. 2 lower bound at the naive mixture ($\rho = 0.8075$): 0.480 | | | | |

$\log(1 + \text{total GR overflow})$, $\alpha = 0.1$. Columns: calibration sets of equal size drawn from fresh clusters, from the sample-level mixture, and from leaked samples only. $\rho$: leaked fraction of the GBM’s sample-level calibration sets, averaged over the 300 splits (0.752–0.879 per split); the bound is $(0.9-\rho)/(1-\rho)$.

TABLE S3
TWO DEFINITIONS OF THE EXCHANGEABLE UNIT ON THE SAME DATA: WITH TWIN-PAIR UNITS, NOMINAL POOLED COVERAGE HIDES THE UNDER-COVERAGE OF FRESH SAMPLES.

| | twin-pair units | | | cluster units |
| --- | --- | --- | --- | --- |
| method | all | fresh | leaked | all (= fresh) |
| CNN CP-abs | 0.904 | 0.893 | 0.942 | 0.907 |
| CNN CP-norm | 0.902 | 0.897 | 0.922 | 0.902 |
| CNN CQR | 0.902 | 0.903 | 0.897 | 0.902 |
| GBM CP-abs | 0.902 | 0.874 | 1.000 | 0.902 |
| GBM CQR | 0.902 | 0.874 | 1.000 | 0.907 |
| congestion CRC (FNP) | 0.093 | 0.092 | 0.099 | 0.090 |
| DRC CRC (FNP) | 0.096 | 0.113 | 0.036 | 0.084 |

ID protocol, $\alpha = 0.1$, seed-0 models, 300 unit-level splits. “Fresh” samples have no exact duplicate in training, “leaked” samples have one; with cluster units every test sample is fresh. Scalar rows: coverage of $\log(1 + \text{total GR overflow})$ (target 0.9). CRC rows: mean per-design FNP (budget 0.1). The cluster-unit CRC values (0.090/0.084) come from the seed-0 ID model, which Table S11 evaluates on the same units with an independent set of 300 cluster splits (0.091/0.082), so the two differ only by Monte Carlo error (DRC split bands 0.054–0.114 here and 0.054–0.107 there). The 0.085/0.087 of Section S3-B come from a different model, the one trained on the sample-level split.

period to the tools with a written precision finer than 0.1 ps, or its runs are not reproducible from run to run; one exact repeat of a perturbed ng45/picorv32 configuration would decide. In the first case, timing-driven mapping in synthesis may be what responds to such small changes; we have not verified this. No two runs of ng45/picorv32 or sky130/jpeg (16 distinct grid points) with different grid points agree in all three labels (0 of 118 and 0 of 120 pairs; scripts `analysis/check_new_r13.py`, `analysis/grid_pairs_r13.py`). Besides `ABC_AREA`, the flow logs show that `TNS_END_PERCENT`=50 (ng45/ibex, ng45/jpeg, sky130/ibex) and `CTS_CLUSTER_SIZE`=40 (sky130/aes, where the 50-$\mu$m cluster-diameter limit binds) reached OpenROAD without changing the QoR, which with the 5 explicit duplicates makes the 12 inert runs. Of the 39 one-knob runs that are not bit-identical to their base run, one, ng45/aes with `GPL_ROUTABILITY_DRIVEN=0`, equals its base run in every QoR value and differs only in four placement-routability diagnostics that are not reported when the mode is off; without it, the fractions of Fig. 3b are 66 %, 58 %, 63 % and 37 % for WNS, TNS, $\mathrm{DRV}_0$ and routed WL (88 % for $\mathrm{DRV}_0$ on SKY130), against 67 %, 59 %, 64 % and 38 %.

## S4. CROSS-DESIGN COVERAGE: ADDITIONAL RESULTS

### *A. Per-Family Coverage in the ID Protocol*

Fig. S1 shows the per-family coverage behind Section VI-B1: pooled calibration with normalized scores (CNN) and absolute scores (GBM) against Mondrian calibration and the uncalibrated Gaussian head. Table S1 gives the worst-family value of every rule, and Section S7 relates the per-family failures to the within-family $R^2$ of the base predictor.

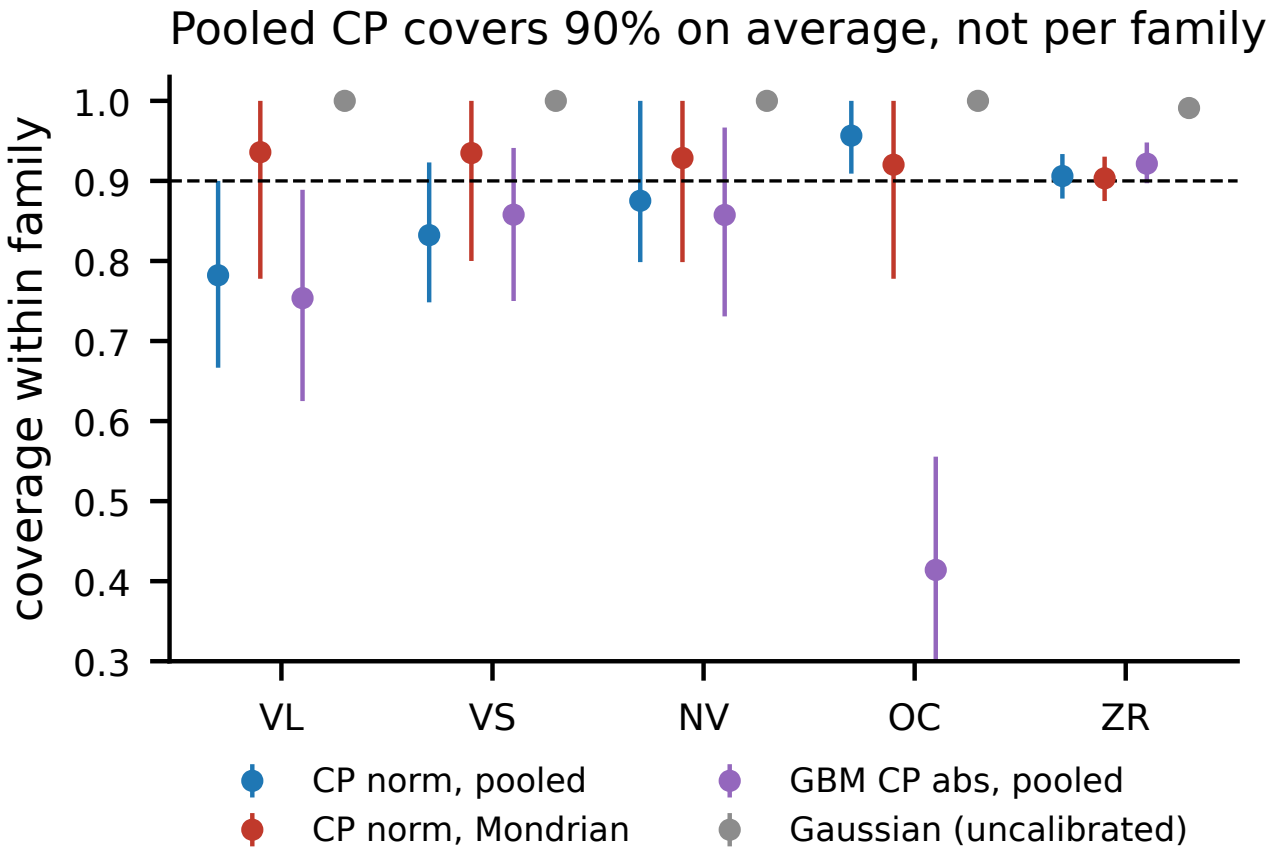


Fig. S1. Pooled calibration covers 90 % on average but not per family, whereas Mondrian calibration covers every family (CircuitNet-N14, ID protocol, $\log(1 + \text{total GR overflow})$, $\alpha = 0.1$). Points are means over 300 splits; bars are the 10–90% split range. VL/VS/NV/OC/ZR: Vortex-large/-small, nvdla-small, openc910-1, zero-riscy.

### *B. Held-Out Families (LOFO Protocol)*

Table S4 reports every rule of Section VI-B2 by sample. For the recalibration rule the two counting bases differ most on zero-riscy, which is covered at 0.897 by sample and 0.903 by unit (0.795 and 0.801 at $\alpha = 0.2$): its four-member clusters

are fully covered less often than its two-member clusters (0.880 against 0.914) and count twice by sample. Recalibration uses half of the held-out family's units: 18 of the 37 units of VL (19 test), 24 of the 48 units of VS, NV and OC, and 648 of the 1296 units of ZR. (The family-max rules instead use each other family's units in the calibration pool: 15 for VL, 19 each for VS, NV and OC, and 518 for ZR.) The lowest unit-level value, Vortex-small at 0.787 for $\alpha = 0.2$ (Section VI-B2), is Monte Carlo error of the 300 splits, not a failure of Proposition 1. All 48 units of VS are two-member clusters; each split calibrates on 24 and tests on 24, so the threshold is the 20th smallest of 24 calibration scores and the bound is $20/25 = 0.800$. On the 48 fixed unit scores the exact mean over all 24/24 splits equals this bound, 0.800 ($23/25 = 0.920$ at $\alpha = 0.1$). The 300-split mean, 0.7865, lies 0.0135 or 2.0 standard errors (0.0068) below it, one such deviation among the ten unit-level means of five families and two levels; at $\alpha = 0.1$ the 300-split mean is 0.922.

TABLE S4
A HELD-OUT DESIGN FAMILY ON CIRCUITNET-N14 (LOFO PROTOCOL): ONLY RECALIBRATION ON THE NEW FAMILY RESTORES COVERAGE WITH FINITE INTERVALS.

| held-out | pooled | weighted | fam.-max | fam.-max ($\delta$) | recal. (new fam.) | Gauss. | ens. |
| --- | --- | --- | --- | --- | --- | --- | --- |
| *coverage (median width)*, $\alpha = 0.1$ | | | | | | | |
| VL | 0.00 (1.2) | 1.00 ($\infty$) | 0.00 (1.8) | 1.00 ($\infty$) | 0.95 (6.6) | 0.00 (2.0) | 0.00 (2.4) |
| VS | 0.92 (2.4) | 1.00 ($\infty$) | 0.97 (3.1) | 1.00 ($\infty$) | 0.92 (2.5) | 1.00 (4.1) | 1.00 (4.0) |
| NV | 0.32 (2.1) | 1.00 ($\infty$) | 0.37 (2.1) | 1.00 ($\infty$) | 0.93 (4.3) | 0.78 (3.6) | 1.00 (3.9) |
| OC | 0.00 (1.4) | 1.00 ($\infty$) | 0.02 (1.7) | 1.00 ($\infty$) | 0.92 (7.0) | 0.15 (2.4) | 0.06 (2.6) |
| ZR | 0.23 (2.3) | 1.00 ($\infty$) | 0.44 (3.3) | 1.00 ($\infty$) | 0.90 (4.7) | 0.32 (2.7) | 0.32 (2.5) |
| # fam. $\geq 1 - \alpha$ | 1/5 | 5/5 | 1/5 | 5/5 | 4/5 | 1/5 | 2/5 |
| *coverage (median width)*, $\alpha = 0.2$ | | | | | | | |
| VL | 0.00 (0.9) | 1.00 ($\infty$) | 0.00 (1.1) | 0.99 ($\infty$) | 0.84 (6.1) | 0.00 (1.6) | 0.00 (1.9) |
| VS | 0.81 (1.9) | 1.00 ($\infty$) | 0.91 (2.4) | 1.00 ($\infty$) | 0.79 (1.8) | 0.98 (3.2) | 0.96 (3.1) |
| NV | 0.23 (1.6) | 1.00 ($\infty$) | 0.31 (2.1) | 1.00 ($\infty$) | 0.81 (3.7) | 0.57 (2.8) | 0.96 (3.0) |
| OC | 0.00 (1.1) | 1.00 ($\infty$) | 0.00 (1.6) | 1.00 ($\infty$) | 0.80 (6.3) | 0.02 (1.9) | 0.00 (2.0) |
| ZR | 0.15 (1.8) | 1.00 ($\infty$) | 0.28 (2.7) | 1.00 ($\infty$) | 0.79 (4.3) | 0.20 (2.1) | 0.20 (1.9) |
| # fam. $\geq 1 - \alpha$ | 1/5 | 5/5 | 1/5 | 5/5 | 3/5 | 1/5 | 2/5 |

Normalized scores unless noted. Entries: mean coverage by sample on the held-out family over 300 splits (median width); the text gives unit-level values for recalibration. The count row uses unrounded means: the recalibration coverage of ZR at $\alpha = 0.1$, shown as 0.90, is 0.897. “fam.-max ($\delta$)”: certified family-max rule with $\delta = 0.01$; “recal.”: calibration on half of the new family's clusters, test on the other half. Seed-0 CNN; Table S4c gives the range over the three training seeds.

## *C. Spread over Training Seeds*

Every CircuitNet result of the paper uses one CNN per protocol, the seed-0 model; the other training seeds (three more in the ID protocol, two more in LOFO) enter only the deep ensemble. To measure training variability, the scalar-interval analyses of Sections VI-A1, VI-B1 and VI-B2 were repeated with the model of each seed in place of the seed-0 model, on the same training split and the same 300 calibration/test splits, without retraining. The seed-0 run reproduces the published per-split results exactly; it gives every coverage of Table S1 and every entry of Table S4. Tables S4b and S4c give the spread. The GBM does not depend on the CNN seed, the ensemble averages all seeds, and MC dropout was evaluated for seed 0 only, so these rows are omitted. The hotspot sets (Table S11), the leakage and unit comparisons (Tables S2 and S3) and Table S14 were not repeated per seed.

In the ID protocol the training seed hardly matters for coverage: the mean coverage of each conformal CNN rule varies by at most 0.009 over the four seeds (s.d. at most 0.004), and the lowest per-seed means, 0.899 and 0.797 (CQR on GR overflow), lie within 0.004 of nominal. Widths vary more, with an s.d. over seeds of 0.015–0.069 log units for GR overflow and 0.070–0.86 for DRC. The Gaussian head over-covers GR overflow for every seed (0.989–0.992 at $\alpha = 0.1$). The worst-family values of Table S1 are not available per seed; on a split-wise statistic that is (the mean over splits of the lowest per-family coverage), Mondrian calibration raises the worst family of CP with normalized scores on GR overflow at $\alpha = 0.1$ for every seed, from 0.717–0.775 to 0.803–0.810.

In the LOFO protocol the held-out families split into two groups. With normalized scores, pooled and plug-in family-max coverage on VL and OC is at most 0.022 for every seed, and on ZR it stays between 0.11 and 0.44. On VS and NV it depends strongly on the seed: pooled CP covers VS at 0.313–0.916 and NV at 0.325–1.000 at $\alpha = 0.1$, so the seed-0 values of these two families in Table S4 are single draws from a wide range. The number of families at the nominal level therefore changes with the seed: 1, 0 and 1 of 5 for pooled CP (VS for seed 0, NV for seed 2), and 1, 2 and 1 of 5 for the plug-in family-max rule at $\alpha = 0.1$. Recalibration on the new family does not depend on the seed in coverage: 0.897–0.948 at $\alpha = 0.1$ and 0.787–0.843 at $\alpha = 0.2$ by sample over all families, seeds and the three scores, with 4 of 5 families at the nominal level for every seed at $\alpha = 0.1$ and 2–3 of 5 at $\alpha = 0.2$. Its widths do depend on the seed (for example 2.53, 2.15 and 4.77 on VS and 4.33, 2.75 and 1.80 on NV at $\alpha = 0.1$). Weighted CP and the certified family-max rule are infinite for every seed.

TABLE S4b
TRAINING-SEED SPREAD OF THE DESIGN-LEVEL INTERVALS ON CIRCUITNET-N14 (ID PROTOCOL, FOUR CNN SEEDS): THE COVERAGE OF THE CONFORMAL RULES VARIES BY LESS THAN 0.01 ACROSS SEEDS, THEIR WIDTHS BY MORE.

| target | method | coverage | range | width | range |
|---|---|---|---|---|---|
| $\log(1+$*total GR overflow*$)$, $\alpha = 0.1$ *(nominal 0.9)* | | | | | |
| | CP abs (group) | 0.908 | 0.907–0.909 | 1.28 | 1.23–1.32 |
| | CP norm (group) | 0.902 | 0.900–0.905 | 1.08 | 1.06–1.13 |
| | CQR (group) | 0.900 | 0.899–0.902 | 1.36 | 1.28–1.45 |
| | CP norm, Mondrian | 0.905 | 0.903–0.908 | 1.08 | 1.05–1.12 |
| | CQR, Mondrian | 0.906 | 0.904–0.907 | 1.39 | 1.32–1.48 |
| | Gaussian $\mu \pm z\sigma$ | 0.990 | 0.989–0.992 | 1.82 | 1.70–2.05 |
| $\log(1+$*total GR overflow*$)$, $\alpha = 0.2$ *(nominal 0.8)* | | | | | |
| | CP abs (group) | 0.810 | 0.807–0.816 | 0.92 | 0.90–0.93 |
| | CP norm (group) | 0.804 | 0.800–0.810 | 0.85 | 0.82–0.89 |
| | CQR (group) | 0.800 | 0.797–0.805 | 0.94 | 0.88–1.02 |
| | CP norm, Mondrian | 0.807 | 0.804–0.812 | 0.84 | 0.81–0.88 |
| | CQR, Mondrian | 0.805 | 0.802–0.808 | 0.95 | 0.91–1.02 |
| | Gaussian $\mu \pm z\sigma$ | 0.963 | 0.958–0.968 | 1.42 | 1.32–1.59 |
| $\log(1+$*total DRC*$)$, $\alpha = 0.1$ *(nominal 0.9)* | | | | | |
| | CP abs (group) | 0.940 | 0.939–0.941 | 10.68 | 10.58–10.73 |
| | CP norm (group) | 0.940 | 0.938–0.942 | 10.38 | 10.09–10.59 |
| | CQR (group) | 0.941 | 0.940–0.942 | 7.56 | 7.45–7.74 |
| | CP norm, Mondrian | 0.943 | 0.941–0.945 | 10.66 | 10.34–10.85 |
| | CQR, Mondrian | 0.943 | 0.942–0.945 | 7.58 | 7.48–7.75 |
| | Gaussian $\mu \pm z\sigma$ | 0.905 | 0.902–0.910 | 6.70 | 6.50–6.94 |
| $\log(1+$*total DRC*$)$, $\alpha = 0.2$ *(nominal 0.8)* | | | | | |
| | CP abs (group) | 0.875 | 0.874–0.876 | 5.06 | 4.02–6.10 |
| | CP norm (group) | 0.875 | 0.874–0.876 | 4.53 | 4.29–4.89 |
| | CQR (group) | 0.873 | 0.872–0.875 | 4.69 | 4.37–4.84 |
| | CP norm, Mondrian | 0.874 | 0.873–0.876 | 2.85 | 2.52–3.18 |
| | CQR, Mondrian | 0.873 | 0.872–0.876 | 4.53 | 4.33–4.61 |
| | Gaussian $\mu \pm z\sigma$ | 0.885 | 0.881–0.887 | 5.22 | 5.07–5.40 |

Coverage: mean over the four seeds of the 300-split mean coverage, with its minimum and maximum over seeds. Width: mean over seeds of the median over splits of the per-split median interval length (log units), with its range; Table S1 averages over splits instead, so its seed-0 widths can differ (most for DRC at $\alpha = 0.2$). The seed-0 coverages are those of Table S1.

TABLE S4c
TRAINING-SEED SPREAD ON A HELD-OUT CIRCUITNET-N14 FAMILY (LOFO PROTOCOL, THREE CNN SEEDS): POOLED AND FAMILY-MAX COVERAGE OF VS AND NV CHANGES WITH THE SEED, THE COVERAGE OF RECALIBRATION ON THE NEW FAMILY DOES NOT.

| held-out | pooled | fam.-max | recal. (new fam.) | Gauss. |
|---|---|---|---|---|
| *coverage: seed 0 (min–max over seeds 0–2)*, $\alpha = 0.1$ | | | | |
| VL | 0.00 (0.00–0.00) | 0.00 (0.00–0.00) | 0.95 (0.93–0.95) | 0.00 (0.00–0.00) |
| VS | 0.92 (0.31–0.92) | 0.97 (0.73–0.97) | 0.92 (0.91–0.92) | 1.00 (0.66–1.00) |
| NV | 0.32 (0.32–1.00) | 0.37 (0.37–1.00) | 0.93 (0.92–0.93) | 0.78 (0.78–1.00) |
| OC | 0.00 (0.00–0.00) | 0.02 (0.00–0.02) | 0.92 (0.92–0.92) | 0.15 (0.00–0.15) |
| ZR | 0.23 (0.19–0.23) | 0.44 (0.34–0.44) | 0.90 (0.90–0.90) | 0.32 (0.24–0.33) |
| # fam. $\geq 1 - \alpha$ | 1/5 (0–1) | 1/5 (1–2) | 4/5 (4–4) | 1/5 (1–2) |
| *coverage: seed 0 (min–max over seeds 0–2)*, $\alpha = 0.2$ | | | | |
| VL | 0.00 (0.00–0.00) | 0.00 (0.00–0.00) | 0.84 (0.83–0.84) | 0.00 (0.00–0.00) |
| VS | 0.81 (0.14–0.81) | 0.91 (0.25–0.91) | 0.79 (0.79–0.79) | 0.98 (0.43–0.98) |
| NV | 0.23 (0.23–0.96) | 0.31 (0.31–0.98) | 0.81 (0.81–0.81) | 0.57 (0.57–1.00) |
| OC | 0.00 (0.00–0.00) | 0.00 (0.00–0.00) | 0.80 (0.80–0.80) | 0.02 (0.00–0.02) |
| ZR | 0.15 (0.11–0.16) | 0.28 (0.20–0.28) | 0.79 (0.79–0.80) | 0.20 (0.16–0.22) |
| # fam. $\geq 1 - \alpha$ | 1/5 (0–1) | 1/5 (1–1) | 3/5 (2–3) | 1/5 (1–2) |

Normalized scores; mean coverage by sample over 300 splits, as in Table S4, whose seed-0 values the first number repeats. Count rows: families with coverage $\geq 1 - \alpha$ for seed 0, and the range over seeds. Weighted CP and the certified family-max rule (all intervals infinite, every seed) and the ensemble (one model for all seeds) are omitted.

### *D. ORFS Intervals in the ID and LODO Protocols*

Table S5 gives the coverage and the half-width of every rule of Section VI-B3 for the three labels, per design in the ID protocol and per held-out design in the LODO protocol, together with the nuisance floor $h_{0.9}$. Mondrian calibration meets the $\alpha = 0.2$ target in every design (lowest coverage 0.85). At $\alpha = 0.1$ it returns infinite intervals in every split, because each design contributes only 6–8 calibration units, fewer than the 9 needed.

TABLE S5
CONFORMAL INTERVALS FOR FINAL ORFS LABELS FROM PLACEMENT-STAGE METRICS: POOLED CALIBRATION IS NOMINAL ON AVERAGE BUT NOT PER DESIGN, AND ON A HELD-OUT DESIGN ONLY RECALIBRATION REACHES ITS TARGET.

| target | protocol / rule | ng45/aes | ng45/ibex | ng45/jpeg | sky130/aes | sky130/ibex |
|---|---|---|---|---|---|---|
| log routed WL | ID pooled, $\alpha$=0.1 | 0.97 (3.6 %) | 0.95 (3.6 %) | 0.86 (3.6 %) | 0.91 (3.6 %) | 0.93 (3.6 %) |
| | ID Mondrian, $\alpha$=0.2 | 0.86 (1.2 %) | 0.89 (2.2 %) | 0.87 (6.6 %) | 0.90 (5.3 %) | 0.89 (3.3 %) |
| | LODO pooled, $\alpha$=0.1 | 0.35 (3.8 %) | 0.49 (4.7 %) | 0.09 (3.6 %) | 0.67 (3.7 %) | 0.88 (4.3 %) |
| | LODO family-max, $\alpha$=0.2 | 0.40 (4.1 %) | 0.48 (4.5 %) | 0.08 (4.0 %) | 0.75 (4.3 %) | 0.87 (4.2 %) |
| | LODO recal., $\alpha$=0.2 | 0.80 (5.1 %) | 0.85 (6.2 %) | 0.83 (18.3 %) | 0.86 (3.6 %) | 0.85 (2.9 %) |
| | nuisance floor $h_{0.9}$ | (0.4 %) | (1.1 %) | (1.2 %) | (1.8 %) | (2.5 %) |
| $\log(1+\mathrm{DRV}_0)$ | ID pooled, $\alpha$=0.1 | 1.00 (1.41) | 1.00 (1.41) | 0.97 (1.41) | 0.79 (1.41) | 0.87 (1.41) |
| | ID Mondrian, $\alpha$=0.2 | 0.85 (0.11) | 0.88 (0.21) | 0.89 (0.35) | 0.88 (3.51) | 0.89 (1.75) |
| | LODO pooled, $\alpha$=0.1 | 0.98 (1.22) | 0.99 (1.54) | 0.63 (1.44) | 0.70 (0.97) | 0.81 (1.09) |
| | LODO family-max, $\alpha$=0.2 | 0.99 (1.54) | 1.00 (1.63) | 0.70 (1.62) | 0.79 (1.27) | 0.87 (1.33) |
| | LODO recal., $\alpha$=0.2 | 0.83 (0.33) | 0.85 (0.42) | 0.83 (1.10) | 0.87 (1.49) | 0.84 (1.29) |
| | nuisance floor $h_{0.9}$ | (0.04) | (0.05) | (0.03) | (3.90) | (1.10) |
| WNS/period | ID pooled, $\alpha$=0.1 | 0.95 (3.1 %) | 0.95 (3.1 %) | 0.90 (3.1 %) | 0.93 (3.1 %) | 0.89 (3.1 %) |
| | ID Mondrian, $\alpha$=0.2 | 0.88 (2.0 %) | 0.87 (1.9 %) | 0.86 (3.1 %) | 0.90 (2.8 %) | 0.89 (5.2 %) |
| | LODO pooled, $\alpha$=0.1 | 0.11 (2.6 %) | 0.34 (3.1 %) | 0.15 (2.6 %) | 0.56 (4.1 %) | 0.46 (2.7 %) |
| | LODO family-max, $\alpha$=0.2 | 0.13 (2.7 %) | 0.46 (3.9 %) | 0.18 (2.7 %) | 0.66 (4.3 %) | 0.60 (3.0 %) |
| | LODO recal., $\alpha$=0.2 | 0.81 (9.4 %) | 0.83 (5.3 %) | 0.82 (17.6 %) | 0.86 (5.1 %) | 0.86 (4.3 %) |
| | nuisance floor $h_{0.9}$ | (1.6 %) | (0.6 %) | (1.8 %) | (1.5 %) | (1.4 %) |

Entries: mean coverage over 300 unit-level splits (median interval half-width: relative for routed WL, in log units for $\mathrm{DRV}_0$, in % of the clock period for WNS); ID: per design, on the test units; LODO: on the held-out design. Last row of each block: nuisance floor $h_{0.9}$ in the same units, the half-width needed to contain 16 of the base configuration's 17 nuisance draws, the smallest count that reaches 90 % (Section VI-C1).

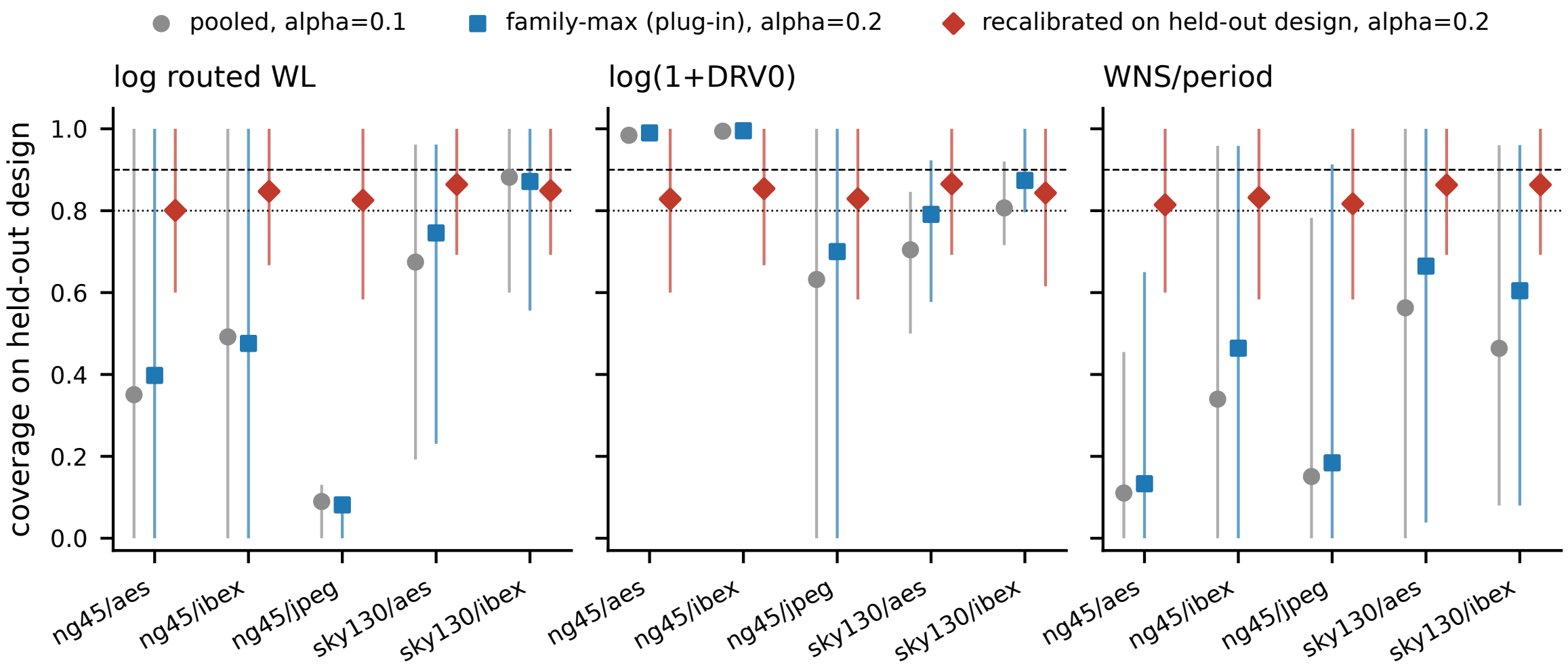


Fig. S2. Coverage on a held-out ORFS design (LODO protocol): pooled CP and the plug-in family-max rule fail on most new designs, whereas recalibration on half of the new design's units restores the 0.8 target on all five. Markers: mean over 300 splits; bars: 10–90 % split range. Dashed: 0.9; dotted: 0.8.

## S5. LABEL DISTRIBUTIONS: ADDITIONAL RESULTS

### *A. ORFS Label Distributions*

Table S6 gives the CV and the 0.9-content half-width $h_{0.9}$ of every label in every design, for the five designs of the interval study and, in a second block, for the nine further designs; Section VI-C1 summarizes both. A dataset with one run per configuration records one draw from this distribution. By construction the base run is not a random draw (its factor is exactly 1 and it uses the stock constraints), but its position is consistent with one. It lies outside the central 75 % of the 17 runs of its design (below the 12.5th or above the 87.5th percentile, with linear interpolation) in 2 of the 20 (design, label) cells of

the five designs for routed WL, $\mathrm{DRV}_0$, WNS and TNS, and in 14 of 56 cells over the fourteen designs, against 4.7 and 13.2 expected for a random draw. Over the fourteen designs it lies outside the range of the 16 perturbed runs in 7 of 42 cells for routed WL, WNS and $\mathrm{DRV}_0$, against 4.9 expected (binomial tail probability 0.22; script `analysis/spread14_r13.py`). On the five designs of the interval study a single draw is unrepresentative because the distribution is wide: the $\mathrm{DRV}_0$ of a base run deviates from the median by up to 125 % on SKY130, and over all draws single runs deviate by up to 202 % ($\mathrm{DRV}_0$) and 99 % (WNS).

*A second nuisance family.* On sky130/aes and sky130/ibex, eight further runs each left the clock unchanged and multiplied the placement density margin `PLACE_DENSITY_LB_ADDON` (0.20 and 0.25) by $1 \pm u$, $u \sim \mathcal{U}(0.005, 0.015)$ with a random sign, under the same build. Over these runs the CV of $\mathrm{DRV}_0$ is 68.5 % and 68.6 % (17 clock draws: 65 % and 66 %; with eight runs a CV is imprecise: eight of the 17 clock draws, resampled, give 39–94 % and 45–81 %, 10th–90th percentile), between 36 and 1140 violations on sky130/aes; the CV of routed WL is 0.98 % and 1.13 % (1.09 % and 1.15 %); and the s.d. of WNS is 0.011 and 0.012 of the period (16 clock draws: 0.008 and 0.009). One run on sky130/aes (margin 0.201) stopped in the final power-grid check (PSM-0069) after detailed routing, so its WNS is missing and failure is part of this family's label distribution, for which Theorem 1 needs a convention, such as counting a failed run as outside every interval; two runs on sky130/ibex with the same margin after rounding reproduced each other. Eight draws per design support no certificate, but on these two designs the spread of the timing and DRV labels is not specific to the clock family.

## *B. The Excess Sensitivity Arises After Placement*

This section details Section VI-C2. A $\pm 0.5\,\%$ period change is not perfectly semantics-free: the dependence of power on the clock factor on two designs (Table S6) is the one expected from frequency-proportional dynamic power. This smooth response does not describe ng45/picorv32: its power CV of 8.2 % is unrelated to the clock factor ($r^2 = 0.015$ over its 17 runs), consistent with a synthesized netlist that itself changes from run to run. An unchanged critical path would move WNS 1:1 with the period, a linear response that the fit includes, whereas on the five designs of the interval study the s.d. of WNS is 1.1–3.9$\times$ the s.d. of the period (1.1–9.2$\times$ over all fourteen designs). Subtracting the 1:1 shift from each draw leaves an s.d. of 0.47–0.86 % of the period, against 0.34–0.90 % before the subtraction. The $r^2$ values of Section VI-C2 compare each final label with its own detailed-placement estimate: the detailed-placement wirelength estimate for routed WL ($r^2 = 0.06$–$0.88$), the placement-stage WNS for the final WNS (at most 0.23), and the placement estimates for $\mathrm{DRV}_0$ (at most 0.16).

## *C. MiniFlow: All Rules, Draw Counts and Scores*

Table S7 gives the $\tau$-content rate, the marginal coverage and the width of the four rules at $M = 20$ with the normalized score, with split bands. All four rules take the maximum over the three capacity instances of a placement as the unit score, and the rates are counted per instance; Table I gives the two other counting bases. Tables S8 and S9 and Fig. S3 use the same per-instance basis. That maximum is the reason why the marginal coverage of single-draw CP is 0.965 and not close to the nominal 0.9; with one instance per unit it is 0.906, and that of seed-mean calibration falls from 0.907 to 0.796. At $\tau = 0.9$, $\alpha = 0.2$ the per-instance rate of single-draw CP is 0.811 against a target of 0.8, and it falls below the target in 0.363 of the splits, against 0.000 for DC (rate 0.987). The width cost of 6–126 % quoted in Section VI-C4 is taken over the certified settings, including $\alpha = 0.2$ settings not listed in Table S7. With every score function of Table S8 DC meets the target; the shortfall of seed-mean calibration is specific to the residual scores and disappears on average with CQR, whose intervals are wider.

The seed-mean failure becomes severe when label noise dominates model error. Table S9 isolates this regime with a predictor that is given 10 of the unit's own router draws ($\hat{\mu}$ and $\hat{s}$ are their mean and standard deviation), while the remaining A draws calibrate. At $(M, \tau) = (10, 0.75)$ the content rate is 0.999 for DC, 0.988 for single-draw CP (three-instance unit score, counted per instance) and only 0.319 for seed-mean calibration.

## *D. Draw and Unit Budget on ORFS*

Section VI-C5 applies the $\tau$-content framework to the ORFS distributions. For a single design, the 16 perturbed draws already support a distribution-free statement: their range $[\min, \max]$ contains at least a 0.78 fraction of the nuisance distribution with confidence 0.9 [18]; ties among draws, as on ng45/aes, can only increase the content of the closed range. Table S6 summarizes the spread through $h_{0.9}$, which for routed WL is at most 2.4 % on the five designs of the interval study and 4.1 % over all fourteen, and for $\mathrm{DRV}_0$ is of the order of the median itself on three of the four larger SKY130 designs and 4.3 times the median on sky130/jpeg, whose 17 runs report 3–342 violations except one with 2144 (CV 258 % over the 16 perturbed runs alone). Table S10 lists the budget of Section VI-C5 for every setting.

*End-to-end certificate on fourteen designs.* Each unit is one design; its base run supplies the predictor and its 16 perturbed runs are the draws ($M = 16$). Table S10b gives the per-design scores of the placement predictor, and Table S10c the leave-one-design-out check of Section VI-C5 (scripts and per-run data are in the artifact; for the fourteen units, the scripts `dc_checks_r13.py`, `tables_r13.py` and `theory_r13.py` in `analysis`). At $(\tau, \alpha) = (0.75, 0.1)$, $k = 16$ and $\alpha' = 0.090$, and at $(0.75, 0.2)$,

TABLE S6
NUISANCE-INDUCED LABEL DISTRIBUTIONS ON THE FOURTEEN ORFS DESIGNS: ON THE FIVE DESIGNS OF THE INTERVAL STUDY (UPPER PART) WIRELENGTH, VIA, AREA AND POWER LABELS VARY BY AT MOST 1.43 % (CV), WHEREAS WNS, TNS AND SKY130 $\mathrm{DRV}_0$ VARY FAR MORE; OF THE NINE FURTHER DESIGNS (LOWER PART), THE SMALL NG45/GCD IS THE EXCEPTION FOR WIRELENGTH, POWER VARIES BY 8.2 % ON NG45/PICORV32, WHOSE SYNTHESIZED NETLIST CHANGES WITH THE PERIOD, AND $\mathrm{DRV}_0$ IS WIDE ON ASAP7/GCD, NG45/GCD, SKY130/JPEG (ONE OUTLYING RUN) AND SKY130/RISCV32I BUT NOT ON SKY130/GCD.

| metric | ng45/aes | ng45/ibex | ng45/jpeg | sky130/aes | sky130/ibex |
|---|---|---|---|---|---|
| routed WL | 0.20 / 0.40 | 0.56 / 1.10 | 0.83 / 1.16 | 1.09 / 1.80 | 1.15 / 2.42 |
| vias | 0.28 / 0.48 | 0.25 / 0.43 | 0.42 / 0.57 | 0.67 / 1.22 | 0.80 / 1.48 |
| DRV (DR iter. 0) | 2.25 / 3.61 | 3.39 / 5.26 | 1.97 / 2.95 | 65 / 99 | 66 / 161 |
| global-route WL | 0.27 / 0.48 | 0.36 / 0.56 | 0.77 / 1.04 | 0.97 / 1.89 | 1.15 / 2.40 |
| cell area | 0.31 / 0.42 | 0.19 / 0.32 | 0.20 / 0.23 | 1.31 / 1.92 | 1.10 / 2.04 |
| total power | 0.49 / 0.82 | 0.31 / 0.54 | 0.62 / 0.98 | 1.31 / 2.21 | 1.43 / 2.41 |
| WNS | 38 / 80 | 27 / 53 | 7.91 / 15 | 17 / 31 | 11 / 18 |
| TNS | 51 / 158 | 54 / 84 | 8.86 / 16 | 19 / 39 | 19 / 31 |
| distinct inputs (of 17) | 14 | 16 | 15 | 17 | 17 |
| $R^2$ (power $\sim$ clock factor) | 0.84 | 0.19 | 0.07 | 0.72 | 0.01 |
| WNS s.d. / period s.d. | 3.4 | 1.1 | 3.9 | 2.6 | 3.5 |
| $r^2$(routed WL, DP est. WL) | 0.41 | 0.61 | 0.06 | 0.88 | 0.55 |
| $r^2$(WNS, DP WNS) | 0.03 | 0.01 | 0.00 | 0.23 | 0.14 |

| metric | asap7/aes | asap7/gcd | asap7/ibex | ng45/dyn._node | ng45/gcd | ng45/picorv32 | sky130/gcd | sky130/jpeg | sky130/riscv32i |
|---|---|---|---|---|---|---|---|---|---|
| routed WL | 0.51 / 0.91 | 1.54 / 2.29 | 0.37 / 0.60 | 0.35 / 0.62 | 4.78 / 3.64 | 1.57 / 2.73 | 1.16 / 2.39 | 0.81 / 1.44 | 2.35 / 4.13 |
| vias | 0.91 / 1.33 | 2.38 / 4.61 | 0.42 / 0.78 | 0.17 / 0.25 | 2.18 / 2.15 | 1.30 / 2.50 | 0.57 / 1.17 | 0.29 / 0.46 | 0.74 / 1.02 |
| DRV (DR iter. 0) | 2.75 / 4.80 | 20 / 33 | 4.29 / 6.85 | 4.09 / 11 | 33 / 53 | 4.31 / 6.13 | 4.79 / 9.52 | 265 / 434 | 73 / 157 |
| global-route WL | 0.59 / 0.93 | 1.52 / 2.48 | 0.30 / 0.54 | 0.38 / 0.61 | 3.73 / 4.29 | 1.32 / 1.98 | 1.30 / 2.66 | 0.67 / 0.97 | 1.99 / 3.35 |
| cell area | 0.69 / 1.02 | 1.08 / 2.02 | 0.31 / 0.56 | 0.98 / 1.75 | 2.17 / 3.94 | 1.44 / 2.81 | 0.56 / 1.17 | 0.47 / 0.67 | 0.98 / 1.31 |
| total power | 0.76 / 1.21 | 2.45 / 3.45 | 0.70 / 1.18 | 1.22 / 2.30 | 3.42 / 6.29 | 8.21 / 12 | 1.72 / 3.50 | 0.87 / 1.53 | 1.44 / 2.49 |
| WNS | 49 / 93 | 4.24 / 8.56 | 25 / 44 | 1.21 / 1.89 | 1.59 / 3.33 | 8.92 / 17 | 2.12 / 4.31 | 6.29 / 11 | 14 / 19 |
| TNS | 67 / 179 | 9.38 / 16 | 43 / 88 | 1.42 / 2.85 | 0.81 / 1.26 | 21 / 49 | 1.23 / 2.45 | 12 / 20 | 36 / 68 |
| WNS s.d. / period s.d. | 5.3 | 2.5 | 2.9 | 2.4 | 4.4 | 8.5 | 9.2 | 1.9 | 6.8 |
| median WNS / period | -0.02 | -0.14 | -0.04 | -0.50 | -0.63 | -0.30 | -1.27 | -0.10 | -0.12 |
| standard cells | 12647 | 425 | 21445 | 13670 | 719 | 18689 | 545 | 46340 | 7658 |

Each cell: CV / $h_{0.9}$ in % over the 17 nuisance draws of a design, where $h_{0.9}$ is the half-width of the smallest median-centered interval that contains 16 of the 17 draws (an empirical 0.9-content set), relative to the median. Lower block of the upper part: number of distinct effective inputs; $R^2$ of a linear fit of power on the clock factor; s.d. of WNS divided by s.d. of the period; $r^2$ across the 17 draws between final labels and the corresponding detailed-placement (DP) estimates. Lower part: the same CV / $h_{0.9}$ entries for the nine further designs, with the s.d. ratio, the median of WNS divided by the clock period (negative: timing missed) and the number of standard cells in the final design.

$k = 15$ and $\alpha' = 0.137$; with fourteen units the threshold is the $\lceil 15(1 - \alpha') \rceil$th smallest unit score, the 14th, the largest, at $\alpha = 0.1$ and the 13th, the second largest, at $\alpha = 0.2$. Fourteen is the smallest number of units for which the threshold at $\alpha = 0.2$ lies below the largest score; at $\alpha = 0.1$ this needs 22 units. At $\alpha = 0.2$ the unit with the largest score therefore lies outside its interval by construction, in every column: the interval contains 0, 3, 10, 10 and 14 of the 16 draws of sky130/gcd (placement WL), sky130/riscv32i (placement WNS), ng45/gcd (rerun WL), sky130/gcd (rerun WNS) and sky130/jpeg (rerun $\log(1 + \mathrm{DRV}_0)$), so only the last still reaches content 0.75. The half-widths at $\alpha = 0.2$ are narrower than with the twelve earlier units (0.611, 0.174, 0.069, 0.059 and 2.49) because of this rank alone: no unit score fell, and in every column the largest of the fourteen scores is at least the twelve-unit threshold (script `analysis/review_fixes_r13.py`). With the placement predictor, the certified half-widths at $\alpha = 0.2$ are 0.488, 0.493 and 0.496 log units for WL and 0.131, 0.135 and 0.135 of the period for WNS at $\tau = 0.5$, 0.75 and 0.8, each the second largest unit score. The training-conditional statement of Section VI-C5 is weaker at $\alpha = 0.2$: with the 13th of 14 scores as threshold the conformal step follows a Beta(13,2) law, whose 10th percentile is 0.749 (0.686 after subtracting $\delta_{15} = 0.064$). Without the gcd designs of Nangate45 and SKY130, the twelve other units certify $\alpha = 0.1$ ($n_{\min} = 11$) with half-widths 0.496 (placement WL), 0.175 (placement WNS), 0.059 (rerun WL), 0.046 (rerun WNS) and 5.11 (rerun $\log(1 + \mathrm{DRV}_0)$), set by sky130/riscv32i except the last two (ng45/picorv32 and sky130/jpeg); at $\alpha = 0.2$, where the threshold is again the largest of the twelve scores, they are 0.493, 0.174, 0.056, 0.046 and 3.27; without asap7/gcd as well, eleven units give the same half-widths at $\alpha = 0.1$. Using the base run as a 17th draw ($M = 17$; $k = 17$, $\alpha' = 0.0925$ at $\alpha = 0.1$ and $k = 16$, $\alpha' = 0.150$ at $\alpha = 0.2$) leaves the $\tau = 0.75$ half-widths unchanged at both levels. Because $k$ and $\alpha'$ change with $\tau$, the certified width is not monotone in $\tau$; at $\alpha = 0.1$ fourteen units certify $\tau = 0.75$ and $\tau = 0.8$ ($n_{\min} = 13$; with $k = 16$ in both cases the half-widths are the same), but not $\tau = 0.5$ ($n_{\min} = 16$). All 224 WL residuals of this predictor are positive, so a one-sided or bias-corrected score would be narrower, but it would need a fitted correction. The 16 perturbed runs of ng45/dynamic_node use the clock factors drawn for its first, ineffective perturbation. The base run of ng45/gcd has a lower routed WL than all 16 of its perturbed runs, which sets the rerun WL width at $\alpha = 0.1$; over the fourteen designs the base run lies outside the range of its 16 perturbed runs in 7 of 42 (design, label) pairs for WL, WNS and $\mathrm{DRV}_0$, against 4.9 expected if it were a 17th draw (binomial tail probability 0.22). It serves only as the predictor. With the rerun predictor at $\alpha = 0.1$ the $\log(1 + \mathrm{DRV}_0)$ threshold, 5.11, is set by sky130/jpeg, whose base run reports 12 violations

and its largest perturbed run 2144 (a factor of 165 in $1 + \mathrm{DRV}_0$; `analysis/check_new_r13.py`); its other 15 perturbed runs report at most 342, and without the 2144-violation run the threshold would be 3.83, set by sky130/riscv32i (a factor of 46), and the $\mathrm{DRV}_0$ CV of sky130/jpeg 114 % instead of 265 % (`analysis/review_fixes_r13.py`); at $\alpha = 0.2$ it is the score of sky130/aes (2.49). For ng45/dynamic_node both `create_clock` periods (real and virtual clock) were scaled and the input and output delays left unchanged. All 50 runs of the repeat and the gcd designs completed with zero final DRC count, and none was excluded. They ran five at a time with `NUM_CORES=4`, which changes only their wall time. Single-draw CP is averaged over 2000 random choices of the calibration draw, and widths are means over held-out designs and draw choices.

*Design families held out.* Holding out whole RTL families instead of single designs (aes, ibex and gcd on three platforms each; ng45/jpeg and sky130/jpeg as one jpeg family; dynamic_node, picorv32 and riscv32i alone) leaves 11–13 calibration units, for which DC again uses the largest calibration score at both levels and the other three rules the largest at $\alpha = 0.1$ and the second largest at $\alpha = 0.2$. The counts (lower part of Table S10c) equal those of the leave-one-design-out check in every DC and plug-in cell and in every seed-mean cell but rerun WL at $\alpha = 0.2$ (10 instead of 11); single-draw means move by at most 0.7 (rerun WL at $\alpha = 0.2$: 10.2 instead of 10.9), and no mean width grows by more than 0.001. In particular seed-mean CP with the rerun predictor still reaches content 0.75 for WNS on only 7 of 14 designs at both levels.

*A fitted predictor.* Table S10d repeats the certificate with the ridge model of the interval task (Section S2-D, with the feature sets of the LODO protocol: a SKY130 indicator and no design indicator), fitted to the 61 completed one-knob runs of the five interval-study designs (training $R^2$ 0.996 for log WL, 0.868 for $\log(1 + \mathrm{DRV}_0)$ and 0.720 for WNS/period). As for the placement predictor, the prediction for a design is computed from the placement metrics of its base run, and the scores of the unit are the absolute residuals of its 16 perturbed runs; predicting each run from its own placement metrics changes no threshold by more than 0.006. Of the nine further designs, the seven of the earlier campaigns and ng45/picorv32 are disjoint from the training data; sky130/jpeg is not, as its RTL family is in training (ng45/jpeg). Seven units cannot certify $\alpha = 0.1$ ($n_{\min} = 11$); at $(0.75, 0.2)$ ($k = 15$, $\alpha' = 0.137$, $n_{\min} = 7$) the threshold is the largest of the seven unit scores, and the certified half-widths are 1.13 and 7.65 times those of the placement predictor for WL and WNS. They are set by the design-level bias of the model, not by nuisance (lower part of Table S10d): the platform indicator separates only SKY130, so the three ASAP7 designs, a platform absent from training, enter the model as if they were Nangate45 designs and carry WL biases of $+0.42$ to $+0.68$ log units and $\log(1 + \mathrm{DRV}_0)$ biases of $+4.3$ to $+9.8$; the gcd designs carry the largest WNS biases ($-1.29$ periods on sky130/gcd, $-0.70$ on ng45/gcd). On its five training designs the biases stay within $\pm 0.03$ for WL and WNS and $\pm 0.3$ for $\log(1 + \mathrm{DRV}_0)$. A leave-one-design-out check over the seven units is possible only at $(0.5, 0.2)$, with six calibration units ($n_{\min} = 6$): the interval reaches content 0.5 on 6 of the 7 held-out designs for each label (target 5.6), missing asap7/ibex (WL), sky130/gcd (WNS) and asap7/gcd ($\mathrm{DRV}_0$), with mean widths 1.34, 2.48 and 19.4, against 1.19 and 0.33 with the placement predictor. The rows for the twelve earlier units ($^\dagger$) are not covered by Theorem 1. The five interval-study designs share their designs, though not their runs, with the training data, so their units are not independent of it (Assumption 1), and their scores are small. They leave the threshold unchanged, since a design outside the training set has the largest score in every column, but at $\alpha = 0.1$ the twelve-unit threshold is certified only formally; with the seven disjoint units alone it is infinite. Fitting the model to all 146 runs of the interval study instead of the one-knob runs gives wider intervals (at $(0.75, 0.2)$ on the seven disjoint units: 0.838, 1.390 and 9.41). For the two designs added last we reproduced the WL and $\log(1 + \mathrm{DRV}_0)$ fits exactly (training $R^2$ 0.9958 and 0.8682; unit scores of the twelve earlier designs within $2 \cdot 10^{-11}$ of the saved ones; script `analysis/trained_dc_r13.py`), but not the WNS fit: the author-supplied file gives a training $R^2$ of 0.7196, whereas our refits with the documented features (placement-stage WNS, post-resize WNS and TNS, each read at the possible placement stages, raw or divided by the period, and the SKY130 indicator; twelve variants) give 0.23–0.69 (`analysis/review_fixes_r13.py`), so they do not reproduce its unit scores; the WNS columns of Table S10d therefore stay on the twelve earlier designs. ng45/picorv32 has WL and $\log(1 + \mathrm{DRV}_0)$ biases of $-0.058$ and $-0.05$ and unit scores ($E_{(15)}$ 0.079 and 0.114) far below the thresholds, so with eight disjoint units the half-widths at $(0.75, 0.2)$ stay 0.687 and 10.05, and $\alpha = 0.1$ stays uncertifiable; a leave-one-design-out check over the eight at $(0.75, 0.2)$ reaches content 0.75 on 7 of 8 designs for both labels (target 6.4), missing asap7/ibex (WL, mean width 1.35) and asap7/gcd ($\log(1 + \mathrm{DRV}_0)$, 19.6). sky130/jpeg has biases of $-0.049$ and $-4.23$; with all fourteen units, not covered by Theorem 1, the WL and $\log(1 + \mathrm{DRV}_0)$ thresholds are 0.688 and 10.14 at $\alpha = 0.1$ and 0.575 and 7.88 at $\alpha = 0.2$. DC thus keeps its guarantee with a fitted predictor whenever the calibration units are disjoint from its training data; the usefulness of the certified interval depends on how well the predictor transfers to new designs.

*Fresh runs.* The contents above are estimated from the 16 draws that also calibrate, which is coarse near $\tau$ and, for the calibration units, optimistic. The fresh runs of Section S2-D give independent estimates for eight designs (Table S10e). Both predictors are fixed functions of the design, because the base run is deterministic, so a fresh run is scored against the same $\hat{\mu}$ as the calibration draws. On the fresh runs, the fourteen-unit certified intervals contain at least 0.86 of the runs of every one of the eight designs at $\alpha = 0.1$; the lowest value is that of sky130/riscv32i, which sets the placement-WNS threshold. At $\alpha = 0.2$ they contain 0.77–1 of them, except the placement-WNS interval on sky130/riscv32i, which contains 2 of its 22 fresh runs (0.09) and 3 of its 16 calibration draws: as the unit with the largest score it lies outside by construction once the threshold is the second largest score. All eight designs are calibration units whose own 16 draws lie inside the interval by construction (all 16 at $\alpha = 0.1$, where the threshold is the largest $E_{(16)}$; at least 15 at $\alpha = 0.2$ on every unit but sky130/riscv32i). The

check therefore tests only the within-unit step of Theorem 1 ($E_{(k)} \geq r(X_i)$), and sharply only on a unit that sets a threshold. For such a unit at $\alpha = 0.1$ the expected fresh content is about $16/17 = 0.94$ (5th percentile 0.83), against the observed 0.86 on sky130/riscv32i (placement WNS). It does not test the statement for a new design. The leave-one-design-out check of Table S10c does test that statement. There the held-out design's own 16 draws are independent of its threshold as well; the fresh runs raise their number to 22–24, or to 38–40 if both are pooled, which changes no DC count and moves five other deterministic cells (plug-in or seed-mean) by one, in both directions (script `analysis/verify_r13.py`). Its counts agree with those on the 16 calibration draws within one design in every cell. DC misses content 0.75 only on the design with the largest unit score of the fourteen (sky130/riscv32i for placement WNS at both levels, fresh content 0.09). For DC these counts restate the rank argument of Section VI-C5: a held-out design whose score is not the largest has at least $k$ (16 or 15) of its own 16 draws inside. Seed-mean CP with the rerun predictor misses it for WNS on asap7/aes, sky130/aes and sky130/riscv32i at both levels, with 13/22, 15/24 and 13/22 fresh runs inside ($\alpha = 0.1$) and 13/22, 15/24 and 12/22 ($\alpha = 0.2$). Individually their one-sided binomial $p$-values against content 0.75 are 0.03–0.12, and pooled with the 16 calibration draws 0.53–0.63 of 38–40 runs are inside ($p = 0.002$–$0.07$), so the fresh runs confirm the direction of the slack failure, most clearly on sky130/riscv32i, rather than establish it design by design.

### *E. Calibrated Widths Against the Nuisance Floor on ORFS*

The nuisance floor $h_{0.9}$ bounds from below how narrow an interval can be if it is to contain most runs of a configuration, and comparing it with the calibrated half-widths of Table S5 places each label in one of the two MiniFlow regimes. For routed WL and WNS, the pooled ID half-widths are 1.4–8.9$\times$ and 1.7–5.2$\times$ the floor. These labels are in the model-error-dominated regime, and the test intervals contain at least 0.97 of the held-out perturbed runs for routed WL. The exception is $\mathrm{DRV}_0$ on sky130/aes, where the pooled half-width (1.41 log units, against a floor of 3.90) is only 0.4$\times$ the floor. Its intervals cover 0.79 of the test units (Table S5) but contain only 0.74 of the held-out perturbed runs, against 0.9. This is the noise-dominated regime of Table S9 on a real flow: marginal coverage averaged over designs looks nominal, while the content for the one design with a wide label distribution falls short, which a label-distribution target detects and marginal coverage does not.

TABLE S7
Label-distribution coverage on MiniFlow with $M = 20$ calibration draws: counted per instance with the three-instance unit score, DC meets the 0.9 target wherever it is feasible, seed-mean calibration falls below it for $\tau \geq 0.75$, and single-draw CP exceeds it at every $\tau$ on this basis but not on the others at higher $\tau$ (Table I).

| $\tau$ | method | $\tau$-content rate [95% band] | marginal cov. | width |
|---|---|---|---|---|
| 0.50 | single-draw CP | 0.985 [0.969,0.997] | 0.965 | 3.239 |
| 0.50 | seed-mean CP | 0.964 [0.914,0.994] | 0.907 | 2.283 |
| 0.50 | plug-in $E_{(\lceil \tau M \rceil)}$ | 0.969 [0.940,0.994] | 0.913 | 2.324 |
| 0.50 | DC (ours) ($k$=15) | 0.988 [0.974,1.000] | 0.974 | 3.598 |
| 0.75 | single-draw CP | 0.963 [0.926,0.988] | 0.965 | 3.239 |
| 0.75 | seed-mean CP | 0.882 [0.778,0.977] | 0.907 | 2.283 |
| 0.75 | plug-in $E_{(\lceil \tau M \rceil)}$ | 0.964 [0.932,0.991] | 0.967 | 3.291 |
| 0.75 | DC (ours) ($k$=19) | 0.989 [0.972,1.000] | 0.990 | 4.619 |
| 0.80 | single-draw CP | 0.948 [0.901,0.981] | 0.965 | 3.239 |
| 0.80 | seed-mean CP | 0.854 [0.738,0.960] | 0.907 | 2.283 |
| 0.80 | plug-in $E_{(\lceil \tau M \rceil)}$ | 0.955 [0.921,0.985] | 0.971 | 3.414 |
| 0.80 | DC (ours) ($k$=20) | 0.993 [0.983,1.000] | 0.994 | 5.265 |
| 0.90 | single-draw CP | 0.918 [0.853,0.972] | 0.965 | 3.239 |
| 0.90 | seed-mean CP | 0.765 [0.611,0.918] | 0.907 | 2.283 |
| 0.90 | plug-in $E_{(\lceil \tau M \rceil)}$ | 0.963 [0.929,0.992] | 0.984 | 4.062 |
| 0.90 | DC (ours) | infeasible: $\tau^M = 0.122 \geq \alpha$ (Cor. 1) | | |
| 0.90 ($\alpha$=0.2) | single-draw CP | 0.811 [0.705,0.897] | 0.924 | 2.438 |
| 0.90 ($\alpha$=0.2) | seed-mean CP | 0.549 [0.387,0.656] | 0.816 | 1.730 |
| 0.90 ($\alpha$=0.2) | plug-in $E_{(\lceil \tau M \rceil)}$ | 0.906 [0.864,0.957] | 0.961 | 3.066 |
| 0.90 ($\alpha$=0.2) | DC (ours) ($k$=20) | 0.987 [0.972,1.000] | 0.995 | 5.521 |

$\log(1 + \text{hotspot count})$, normalized score, $\alpha = 0.1$ unless noted. The $\tau$-content rate and the marginal coverage are evaluated on 20 independent draws per test instance; means over 300 splits.

## S6. Flow Decisions: Additional Results

### *A. Hotspot Sets*

Table S11 gives the realized FNP, the set size, the recall and the precision of every hotspot rule of Section VI-D1 in the ID and LOFO protocols. Table S14 suggests why sets fare better than intervals: on a held-out family the pixel AUCs change far less than the scalar error, so the most cautious of four probability thresholds left enough margin for these five families.

TABLE S8
SCORE-FUNCTION ABLATION ON MINIFLOW ($\tau = 0.75$, $M = 20$, $\alpha = 0.1$): DC MEETS THE 0.9 TARGET WITH EVERY SCORE.

| score | DC rate / width | single-draw rate / width | seed-mean rate / width |
|---|---|---|---|
| abs | 0.999 / 5.22 | 0.959 / 4.04 | 0.794 / 2.41 |
| norm | 0.989 / 4.62 | 0.963 / 3.24 | 0.882 / 2.28 |
| CQR | 0.965 / 5.37 | 0.942 / 4.20 | 0.922 / 3.92 |
| uncalibrated quantile GBM $[q_{.05}, q_{.95}]$: marginal cov. 0.790, 0.75-content rate 0.857 | | | |

Entries: 0.75-content rate / mean width.

TABLE S9
NOISE-DOMINATED REGIME ON MINIFLOW: SEED-MEAN CALIBRATION COLLAPSES AS $\tau$ GROWS, AND DC DOES NOT.

| $(M, \tau)$ | DC (ours) | plug-in | single-draw | seed-mean |
|---|---|---|---|---|
| (5, 0.50) | 1.000 / 0.995 / 3.47 | 0.996 / 0.883 / 1.42 | 1.000 / 0.963 / 2.05 | 0.934 / 0.743 / 1.02 |
| (10, 0.50) | 1.000 / 0.982 / 2.47 | 0.983 / 0.813 / 1.17 | 1.000 / 0.964 / 2.06 | 0.829 / 0.640 / 0.83 |
| (10, 0.75) | 0.999 / 0.998 / 4.68 | 0.983 / 0.952 / 1.89 | 0.988 / 0.964 / 2.06 | 0.319 / 0.640 / 0.83 |

Predictor given 10 of the unit's own draws, $\alpha = 0.1$. Entries: $\tau$-content rate / marginal coverage / width.

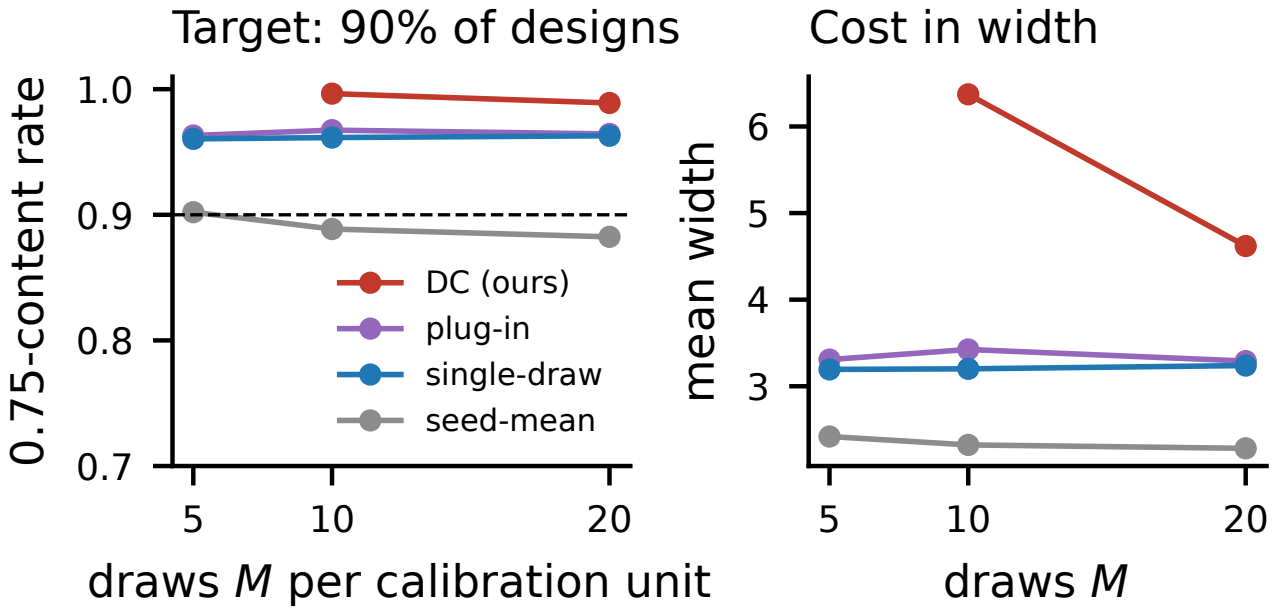


Fig. S3. On MiniFlow, DC exceeds the 0.9 target for every feasible number $M$ of calibration draws, seed-mean calibration stays at or below it, and the certificate costs width ($\tau = 0.75$, $\alpha = 0.1$). Left: 0.75-content rate (means over 300 splits; split bands in Table S7); DC is infeasible at $M = 5$ because $0.75^5 \geq \alpha$. Right: mean interval width.

TABLE S10
DRAW AND UNIT BUDGET OF DISTRIBUTION CALIBRATION WITH $M = 17$ ORFS DRAWS PER UNIT: THE NUMBER OF CALIBRATION UNITS, NOT OF DRAWS, IS THE BINDING CONSTRAINT. THE CERTIFICATE OF SECTION VI-C5 USES $M = 16$, FOR WHICH $(0.75, 0.1)$ NEEDS 11 UNITS.

| $\alpha$ | $\tau$ | $M_{\min}$ | $k$ ($M{=}17$) | $\alpha'$ | $n_{\min}$ | ORFS runs |
|---|---|---|---|---|---|---|
| 0.1 | 0.50 | 4 | 13 | 0.075 | 13 | 221 |
| 0.1 | 0.75 | 9 | 17 | 0.092 | 10 | 170 |
| 0.1 | 0.80 | 11 | 17 | 0.077 | 12 | 204 |
| 0.1 | 0.90 | 22 | not certifiable with $M = 17$ | | | |
| 0.2 | 0.50 | 3 | 12 | 0.128 | 7 | 119 |
| 0.2 | 0.75 | 6 | 16 | 0.150 | 6 | 102 |
| 0.2 | 0.80 | 8 | 17 | 0.177 | 5 | 85 |
| 0.2 | 0.90 | 16 | 17 | 0.033 | 30 | 510 |

Budget of Theorem 1. $M_{\min}$: smallest $M$ with $\tau^M < \alpha$ (Corollary 1). $k$, $\alpha'$: the selection rule of Section III-D. $n_{\min}$: fewest calibration units for which $\mathrm{Q}_{1-\alpha'}$ is finite. Last column: $17\,n_{\min}$ calibration runs.

## *B. A Per-Pixel Guarantee Is the Wrong Target for Congestion Maps*

Table S12 gives the pixel-level comparison of Section VI-D1: CRC on per-image pixel miscoverage meets its budget with both score forms and at both levels, while most congested tiles remain uncovered. This is why the decisions above use set-valued FNR control.

## *C. Doomed-Run Abort*

Table S13 gives the false-abort rate, the abort recall and the time fractions of every abort rule of Section VI-D2 at both decision stages. The small total saving of an abort after S2 (Section VI-D2) arises because global placement dominates the MiniFlow runtime and routing is cheap. Aborting after S4 saves 0.700 of the downstream (routing) time. In a production flow, detailed routing and DRC fixing would dominate instead. The portable quantity is therefore the fraction of doomed runs stopped at a certified FAR (0.878), not the MiniFlow seconds.

**TABLE S10b**
Per-design residuals of the parameter-free predictors on the fourteen ORFS units ($M = 16$ perturbed runs): for WL the design-level bias exceeds the within-design spread by about an order of magnitude or more except on ng45/gcd; for WNS it does so on sky130/riscv32i, which sets the $\alpha = 0.1$ threshold, while on most Nangate45 designs the two are comparable.

| | log routed WL | | | | WNS / period | | | |
|---|---|---|---|---|---|---|---|---|
| design | med. $\lvert E\rvert$ | s.d. | $E_{(15)}$ | $E_{(16)}$ | med. $\lvert E\rvert$ | s.d. | $E_{(15)}$ | $E_{(16)}$ |
| asap7/aes | 0.174 | 0.0053 | 0.179 | 0.179 | 0.0471 | 0.0122 | 0.0581 | 0.0629 |
| asap7/gcd | 0.211 | 0.0153 | 0.230 | 0.244 | 0.0206 | 0.0051 | 0.0248 | 0.0292 |
| asap7/ibex | 0.259 | 0.0038 | 0.265 | 0.265 | 0.0444 | 0.0091 | 0.0536 | 0.0537 |
| ng45/aes | 0.144 | 0.0021 | 0.148 | 0.149 | 0.0075 | 0.0087 | 0.0136 | 0.0172 |
| ng45/dynamic_node | 0.192 | 0.0035 | 0.198 | 0.200 | 0.0731 | 0.0073 | 0.0785 | 0.0821 |
| ng45/gcd | 0.148 | 0.0446 | 0.184 | 0.323 | 0.0104 | 0.0089 | 0.0189 | 0.0190 |
| ng45/ibex | 0.245 | 0.0058 | 0.249 | 0.250 | 0.0091 | 0.0035 | 0.0118 | 0.0151 |
| ng45/jpeg | 0.101 | 0.0085 | 0.112 | 0.127 | 0.0039 | 0.0091 | 0.0167 | 0.0182 |
| ng45/picorv32 | 0.142 | 0.0160 | 0.164 | 0.169 | 0.0304 | 0.0284 | 0.0592 | 0.0594 |
| sky130/aes | 0.205 | 0.0113 | 0.216 | 0.222 | 0.0824 | 0.0076 | 0.0909 | 0.0939 |
| sky130/gcd | 0.587 | 0.0118 | 0.611 | 0.611 | 0.1274 | 0.0313 | 0.1350 | 0.1352 |
| sky130/ibex | 0.267 | 0.0094 | 0.277 | 0.277 | 0.0445 | 0.0093 | 0.0509 | 0.0661 |
| sky130/jpeg | 0.156 | 0.0084 | 0.169 | 0.171 | 0.0319 | 0.0065 | 0.0411 | 0.0414 |
| sky130/riscv32i | 0.481 | 0.0229 | 0.493 | 0.496 | 0.1516 | 0.0160 | 0.1742 | 0.1753 |

med. $|E|$: median absolute residual over the 16 draws; s.d.: within-design standard deviation of the label; $E_{(15)}$, $E_{(16)}$: unit scores of DC at $\tau = 0.75$ for $\alpha = 0.2$ and $\alpha = 0.1$. With fourteen units the threshold is the largest unit score in the $E_{(16)}$ columns ($\alpha = 0.1$) and the second largest in the $E_{(15)}$ columns ($\alpha = 0.2$). With the rerun predictor (not tabulated) the thresholds are set at $\alpha = 0.1$ by ng45/gcd (WL), sky130/gcd (WNS) and sky130/jpeg ($\log(1 + \mathrm{DRV}_0)$), and at $\alpha = 0.2$ by sky130/riscv32i (WL), ng45/picorv32 (WNS) and sky130/aes ($\log(1 + \mathrm{DRV}_0)$). Script: `analysis/tables_r13.py`.

**TABLE S10c**
Leave-one-design-out check on ORFS ($M = 16$, $\tau = 0.75$, thirteen calibration designs): number of the fourteen held-out designs whose interval contains at least 75% of their perturbed runs, and mean interval width; holding out whole RTL families (lower part) changes no DC or plug-in count.

| predictor | label | DC | plug-in | single-draw CP | seed-mean CP |
|---|---|---|---|---|---|
| *Leave one design out (13 calibration units)* | | | | | |
| $\alpha = 0.1$ *($k = 16$; target $\geq 12.6$ of 14)* | | | | | |
| placement | log WL | 13 / 1.205 | 13 / 1.204 | 13.0 / 1.174 | 13 / 1.174 |
| placement | WNS/period | 13 / 0.345 | 13 / 0.330 | 12.9 / 0.301 | 13 / 0.301 |
| rerun | log WL | 13 / 0.394 | 13 / 0.135 | 12.1 / 0.122 | 13 / 0.105 |
| rerun | WNS/period | 13 / 0.117 | 13 / 0.107 | 12.0 / 0.082 | 7 / 0.038 |
| rerun | $\log(1+\mathrm{DRV}_0)$ | 14 / 10.029 | 13 / 4.286 | 12.7 / 4.702 | 12 / 2.955 |
| $\alpha = 0.2$ *($k = 15$; target $\geq 11.2$ of 14)* | | | | | |
| placement | log WL | 13 / 1.204 | 12 / 0.915 | 12.0 / 0.884 | 12 / 0.883 |
| placement | WNS/period | 13 / 0.343 | 12 / 0.250 | 11.5 / 0.216 | 12 / 0.207 |
| rerun | log WL | 13 / 0.136 | 12 / 0.097 | 10.9 / 0.071 | 11 / 0.065 |
| rerun | WNS/period | 13 / 0.116 | 12 / 0.068 | 10.4 / 0.055 | 7 / 0.037 |
| rerun | $\log(1+\mathrm{DRV}_0)$ | 14 / 6.433 | 12 / 3.644 | 11.4 / 3.096 | 10 / 2.377 |
| $\alpha = 0.1$ *leave one RTL family out (11–13 calibration units)* | | | | | |
| placement | log WL | 13 / 1.172 | 13 / 1.169 | 13.0 / 1.138 | 13 / 1.138 |
| placement | WNS/period | 13 / 0.345 | 13 / 0.330 | 12.9 / 0.302 | 13 / 0.301 |
| rerun | log WL | 13 / 0.352 | 13 / 0.130 | 11.9 / 0.115 | 13 / 0.099 |
| rerun | WNS/period | 13 / 0.114 | 13 / 0.102 | 11.9 / 0.079 | 7 / 0.037 |
| rerun | $\log(1+\mathrm{DRV}_0)$ | 14 / 9.847 | 13 / 4.211 | 12.8 / 4.570 | 12 / 2.917 |
| $\alpha = 0.2$ *leave one RTL family out (11–13 calibration units)* | | | | | |
| placement | log WL | 13 / 1.171 | 12 / 0.853 | 12.0 / 0.826 | 12 / 0.824 |
| placement | WNS/period | 13 / 0.343 | 12 / 0.237 | 11.5 / 0.206 | 12 / 0.200 |
| rerun | log WL | 13 / 0.132 | 12 / 0.093 | 10.2 / 0.067 | 10 / 0.064 |
| rerun | WNS/period | 13 / 0.113 | 12 / 0.066 | 10.1 / 0.053 | 7 / 0.036 |
| rerun | $\log(1+\mathrm{DRV}_0)$ | 14 / 6.321 | 12 / 3.408 | 11.4 / 2.871 | 10 / 2.268 |

Entry: designs at content $\geq 0.75$ (of 14) / mean width. Targets at the nominal rate: 12.6 of 14 ($\alpha = 0.1$, $k = 16$) and 11.2 of 14 ($\alpha = 0.2$, $k = 15$). Single-draw CP: mean over 2000 choices of the calibration draw. Placement: post-detailed-placement estimate of the base run; rerun: final label of the base run. At both levels DC misses sky130/gcd (placement WL, rerun WNS), sky130/riscv32i (placement WNS) and ng45/gcd (rerun WL). With thirteen calibration designs, DC uses the largest calibration score at both levels, and the other three rules use the largest at $\alpha = 0.1$ and the second largest at $\alpha = 0.2$; DC counts are therefore at least 13, and plug-in counts at least 13 and 12, by construction, and the information lies in the single-draw and seed-mean columns. RTL families: aes, ibex and gcd (two or three platforms each), jpeg (ng45/jpeg and sky130/jpeg), and dynamic_node, picorv32 and riscv32i alone. Script: `analysis/tables_r13.py`.

TABLE S10d
DISTRIBUTION CALIBRATION ON ORFS WITH A FITTED RIDGE PREDICTOR ($M = 16$, $\tau = 0.75$): IT IS CERTIFIED, BUT ITS WIDTHS ARE SET BY ITS BIAS ON DESIGNS OUTSIDE ITS TRAINING SET AND EXCEED THOSE OF THE PARAMETER-FREE PLACEMENT PREDICTOR.

| | | log routed WL | | WNS / period | | $\log(1+\mathrm{DRV}_0)$ |
|---|---|---|---|---|---|---|
| units | $\alpha$ | ridge | placement | ridge | placement | ridge |
| 7 disjoint | 0.1 | not certifiable ($n_{\min} = 11$) | | | | |
| 7 disjoint | 0.2 | 0.687 | 0.611 | 1.333 | 0.174 | 10.05 |
| 8 disjoint[‡] | 0.2 | 0.687 | 0.611 | – | 0.174 | 10.05 |
| 12[†] | 0.1 | 0.688 | 0.611 | 1.333 | 0.175 | 10.14 |
| 12[†] | 0.2 | 0.687 | 0.611 | 1.333 | 0.174 | 10.05 |

| | log routed WL | | | WNS / period | | | $\log(1+\mathrm{DRV}_0)$ | | |
|---|---|---|---|---|---|---|---|---|---|
| design | bias | $E_{(15)}$ | $E_{(16)}$ | bias | $E_{(15)}$ | $E_{(16)}$ | bias | $E_{(15)}$ | $E_{(16)}$ |
| asap7/aes | +0.568 | 0.575 | 0.575 | −0.017 | 0.039 | 0.042 | +6.71 | 6.74 | 6.75 |
| asap7/gcd | +0.422 | 0.440 | 0.453 | −0.312 | 0.318 | 0.322 | +9.84 | 10.05 | 10.14 |
| asap7/ibex | +0.681 | 0.687 | 0.688 | +0.033 | 0.044 | 0.044 | +4.33 | 4.37 | 4.38 |
| ng45/aes[*] | −0.016 | 0.019 | 0.020 | −0.018 | 0.030 | 0.034 | +0.16 | 0.19 | 0.19 |
| ng45/dynamic_node | −0.050 | 0.055 | 0.056 | −0.408 | 0.414 | 0.418 | −0.50 | 0.59 | 0.59 |
| ng45/gcd | −0.179 | 0.204 | 0.204 | −0.702 | 0.713 | 0.730 | +4.27 | 4.61 | 4.79 |
| ng45/ibex[*] | −0.003 | 0.012 | 0.012 | −0.002 | 0.006 | 0.008 | −0.14 | 0.18 | 0.19 |
| ng45/jpeg[*] | −0.005 | 0.016 | 0.018 | +0.011 | 0.025 | 0.026 | −0.04 | 0.06 | 0.07 |
| ng45/picorv32[‡] | −0.058 | 0.079 | 0.085 | – | – | – | −0.05 | 0.11 | 0.11 |
| sky130/aes[*] | −0.021 | 0.035 | 0.038 | −0.007 | 0.017 | 0.022 | +0.02 | 3.39 | 3.71 |
| sky130/gcd | +0.110 | 0.125 | 0.125 | −1.292 | 1.333 | 1.333 | +7.84 | 7.88 | 7.88 |
| sky130/ibex[*] | +0.028 | 0.038 | 0.039 | −0.003 | 0.018 | 0.019 | −0.29 | 1.02 | 2.11 |
| sky130/jpeg[§] | −0.049 | 0.059 | 0.068 | – | – | – | −4.23 | 6.90 | 6.90 |
| sky130/riscv32i | +0.118 | 0.141 | 0.144 | −0.076 | 0.098 | 0.101 | +1.04 | 2.23 | 2.43 |

Upper part: certified half-widths of DC. Ridge: the model of the interval task fitted to the 61 one-knob runs of the five interval-study designs, applied to the placement metrics of each design's base run; placement: the parameter-free predictor of Section VI-C5 on the same units (`analysis/s10d_place_r13.py`). 7 disjoint: the seven further designs of the earlier campaigns, none of which contributed training data. [‡]With ng45/picorv32, also disjoint from the training data; its WNS scores (–) are not available, as our refit does not reproduce the saved WNS fit (Section S5; `analysis/trained_dc_r13.py`). [§]sky130/jpeg shares its RTL family with the training design ng45/jpeg and enters no row of the upper part. [†]The twelve designs other than ng45/picorv32 and sky130/jpeg; the five interval-study designs ([*] in the lower part) share their designs, not their runs, with the training data, so these rows are not covered by Theorem 1 (see text). In every row the threshold is the score of asap7/ibex (ridge WL), sky130/gcd (ridge WNS, placement WL), asap7/gcd (ridge $\log(1+\mathrm{DRV}_0)$) or sky130/riscv32i (placement WNS). Lower part, ridge predictor: bias, mean signed residual (label minus prediction) over the 16 perturbed runs; $E_{(15)}$, $E_{(16)}$: unit scores of DC at $\tau = 0.75$ for $\alpha = 0.2$ and $\alpha = 0.1$.

TABLE S10e
CONTENTS ON ORFS RE-ESTIMATED FROM FRESH RUNS (EIGHT DESIGNS, 22–24 RUNS EACH, NEVER USED FOR CALIBRATION; $M = 16$, $\tau = 0.75$): ON THESE CALIBRATION UNITS THE FOURTEEN-UNIT INTERVALS KEEP CONTENT ABOVE 0.75, A CHECK OF THE WITHIN-UNIT STEP ONLY, EXCEPT FOR PLACEMENT WNS ON SKY130/RISCV32I AT $\alpha = 0.2$, THE UNIT WITH THE LARGEST SCORE, AND THE LEAVE-ONE-DESIGN-OUT COUNTS AGREE WITH TABLE S10C WITHIN ONE DESIGN.

| | | fourteen units | leave-one-design-out: designs at content $\geq 0.75$ (of 8) | | | |
|---|---|---|---|---|---|---|
| predictor | label | min. content | DC | plug-in | single-draw CP | seed-mean CP |
| $\alpha = 0.1$ | | | | | | |
| placement | log WL | 1.00 | 8 (8) | 8 (8) | 8.0 (8.0) | 8 (8) |
| placement | WNS/period | 0.86 (sky130/riscv) | 7 (7) | 7 (7) | 7.0 (7.0) | 7 (7) |
| rerun | log WL | 1.00 | 8 (8) | 8 (8) | 7.3 (7.2) | 8 (8) |
| rerun | WNS/period | 1.00 | 8 (8) | 8 (8) | 7.7 (7.7) | 5 (5) |
| rerun | $\log(1+\mathrm{DRV}_0)$ | 1.00 | 8 (8) | 6 (7) | 6.5 (7.1) | 6 (7) |
| $\alpha = 0.2$ | | | | | | |
| placement | log WL | 0.95 (sky130/riscv) | 8 (8) | 7 (7) | 7.0 (7.0) | 7 (7) |
| placement | WNS/period | 0.09 (sky130/riscv) | 7 (7) | 7 (7) | 6.6 (6.5) | 7 (7) |
| rerun | log WL | 0.95 (sky130/riscv) | 8 (8) | 7 (7) | 6.6 (6.3) | 7 (6) |
| rerun | WNS/period | 0.92 (sky130/aes) | 8 (8) | 8 (8) | 6.8 (6.9) | 5 (5) |
| rerun | $\log(1+\mathrm{DRV}_0)$ | 0.77 (sky130/riscv) | 8 (8) | 6 (7) | 5.8 (6.3) | 6 (5) |

Fresh runs: 22 on asap7/aes, ng45/dynamic_node and sky130/riscv32i, 24 on each interval-study design (Section S2-D). Fourteen units: lowest fraction of a design's fresh runs inside the certified interval of Section VI-C5 (design in parentheses; 1.00: all fresh runs of all eight designs inside). Leave-one-design-out: as Table S10c, thirteen calibration units, counted over the eight designs with fresh runs; entry: count with the content estimated from the fresh runs (in parentheses: from the 16 calibration draws, as in Table S10c). Single-draw CP: mean over 2000 choices of the calibration draw. Targets at the nominal rate: 7.2 of 8 ($\alpha = 0.1$) and 6.4 of 8 ($\alpha = 0.2$).

*Calibrated-probability baseline.* The lower part of Table S13 adds a threshold on calibrated probabilities in the style of Gunter *et al.* [51]. In each split the doom score is calibrated by Platt scaling or by isotonic regression on the calibration runs of our rule (one run per calibration placement, 108 placements), and a run is aborted when its calibrated doom probability is at least $1 - \alpha$, that is, when its calibrated probability of being good is at most $\alpha$; the calibrated 0.5 cut is given as well. This rule controls the confidence of each abort, not the FAR, and has no finite-sample guarantee on either. Its FAR is 0.009–0.052 for $\alpha = 0.05$–0.2 at both stages, far below $\alpha$, and exceeds $\alpha$ in at most 0.12 of the splits, against 0.22–0.42 for our rule in the same rerun; it stops 0.70–0.83 of the doomed runs, against 0.78–0.93. At matched FAR it is not worse: after S2, Platt calibration at $\alpha = 0.2$ has FAR 0.030 and recall 0.808, against 0.033 and 0.787 for our rule at $\alpha = 0.05$ in the rerun, and after S4 0.032 and 0.807 against 0.032 and 0.776. What it lacks is a level set in advance: its $\alpha$ does not determine its FAR, and only the label-conditional rule tracks the nominal level. The calibrated 0.5 cut aborts more good runs than the uncalibrated one (FAR 0.123–0.149 against 0.094–0.113 in the rerun).

The lower part was computed by the authors with current library versions (scikit-learn 1.7.2, NumPy 2.3.4) on the same 300 splits and doom labels as the upper part. The classifier's probabilities differ slightly from those of the original computation, and the rerun shifts the rules of the upper part as well, which we leave as originally computed. For example, the FAR of our rule at $\alpha = 0.05$ after S2 is 0.0334 in the rerun against 0.0338, and that of the 0.5 threshold after S4 is 0.0936 against 0.1130; over the ten rows of the upper part the rerun changes FAR by at most 0.019 (the S4 threshold) and recall by at most 0.011. The rerun leaves the S2 comparison of Section VI-D2 qualitatively unchanged (0.5 threshold: FAR 0.113, recall 0.904), but after S4 it puts the 0.5 threshold just within the 0.10 budget on average.

## S7. Base-Predictor Quality

The low or negative within-family $R^2$ of the small families (Table S14) explains why marginal coverage can be nominal while per-family coverage is not (Fig. S1).

TABLE S11
HOTSPOT SETS ON CIRCUITNET-N14: CRC OVER CLUSTER UNITS KEEPS THE PER-DESIGN FNP WITHIN BUDGET, WHEREAS PIXEL-POOLED CALIBRATION AND A 0.5 THRESHOLD EXCEED IT.

| task | method | mean FNP [95% band] | set size | micro recall | precision |
|---|---|---|---|---|---|
| *cong. hotspots, ID, FNR budget* $\alpha = 0.1$ | | | | | |
| cong. | CRC (ours) | 0.091 [0.087,0.094] | 0.329 | 0.927 | 0.289 |
| cong. | CRC on ensemble | 0.093 [0.077,0.099] | 0.316 | 0.923 | 0.299 |
| cong. | CRC, Mondrian | 0.084 [0.077,0.097] | 0.350 | 0.933 | 0.273 |
| cong. | pixel-pooled CP | 0.117 [0.099,0.122] | 0.310 | 0.905 | 0.300 |
| cong. | threshold 0.5 | 0.294 [0.286,0.304] | 0.213 | 0.747 | 0.359 |
| cong. | ensemble @0.5 | 0.195 [0.188,0.202] | 0.244 | 0.837 | 0.352 |
| cong. | MC dropout @0.5 | 0.301 [0.293,0.310] | 0.211 | 0.741 | 0.359 |
| *cong. hotspots, ID, FNR budget* $\alpha = 0.2$ | | | | | |
| cong. | CRC (ours) | 0.189 [0.182,0.196] | 0.265 | 0.843 | 0.327 |
| cong. | CRC on ensemble | 0.187 [0.156,0.202] | 0.248 | 0.843 | 0.348 |
| cong. | CRC, Mondrian | 0.179 [0.170,0.185] | 0.271 | 0.848 | 0.321 |
| cong. | pixel-pooled CP | 0.225 [0.205,0.245] | 0.246 | 0.811 | 0.338 |
| cong. | threshold 0.5 | 0.294 [0.286,0.304] | 0.213 | 0.747 | 0.359 |
| cong. | ensemble @0.5 | 0.195 [0.188,0.202] | 0.244 | 0.837 | 0.352 |
| cong. | MC dropout @0.5 | 0.301 [0.293,0.310] | 0.211 | 0.741 | 0.359 |
| *DRC hotspots, ID, FNR budget* $\alpha = 0.1$ | | | | | |
| DRC | CRC (ours) | 0.082 [0.054,0.107] | 0.395 | 0.970 | 0.127 |
| DRC | CRC on ensemble | 0.083 [0.055,0.107] | 0.390 | 0.966 | 0.128 |
| DRC | CRC, Mondrian | 0.083 [0.063,0.105] | 0.380 | 0.937 | 0.127 |
| DRC | pixel-pooled CP | 0.148 [0.132,0.163] | 0.321 | 0.904 | 0.145 |
| DRC | threshold 0.5 | 0.911 [0.897,0.927] | 0.002 | 0.011 | 0.235 |
| DRC | ensemble @0.5 | 0.921 [0.907,0.937] | 0.000 | 0.000 | 0.000 |
| DRC | MC dropout @0.5 | 0.914 [0.899,0.929] | 0.002 | 0.009 | 0.240 |
| *DRC hotspots, ID, FNR budget* $\alpha = 0.2$ | | | | | |
| DRC | CRC (ours) | 0.174 [0.144,0.210] | 0.301 | 0.878 | 0.151 |
| DRC | CRC on ensemble | 0.166 [0.144,0.205] | 0.320 | 0.895 | 0.144 |
| DRC | CRC, Mondrian | 0.181 [0.154,0.198] | 0.302 | 0.832 | 0.142 |
| DRC | pixel-pooled CP | 0.236 [0.220,0.250] | 0.263 | 0.811 | 0.159 |
| DRC | threshold 0.5 | 0.911 [0.897,0.927] | 0.002 | 0.011 | 0.235 |
| DRC | ensemble @0.5 | 0.921 [0.907,0.937] | 0.000 | 0.000 | 0.000 |
| DRC | MC dropout @0.5 | 0.914 [0.899,0.929] | 0.002 | 0.009 | 0.240 |
| *LOFO (new family),* $\alpha = 0.1$*: mean FNP / set size, averaged over the 5 held-out families* | | | | | |
| cong. | CRC pooled | 0.116 (worst 0.173) | 0.434 | 0.889 | 0.290 |
| cong. | CRC family-min | 0.029 (worst 0.048) | 0.582 | 0.973 | 0.241 |
| cong. | CRC recal. new fam. | 0.063 (worst 0.089) | 0.514 | 0.940 | 0.264 |
| DRC | CRC pooled | 0.262 (worst 0.697) | 0.528 | 0.731 | 0.112 |
| DRC | CRC family-min | 0.022 (worst 0.046) | 0.785 | 0.986 | 0.074 |
| DRC | CRC recal. new fam. | 0.068 (worst 0.096) | 0.671 | 0.941 | 0.101 |

Mean FNP: per-design false-negative proportion averaged over test designs (mean over 300 splits, with the split band). Set size: fraction of tiles flagged. Micro recall pools all hotspot tiles. ID rows: seed-0 ID model, the model of the cluster column of Table S3 with another set of 300 splits.

TABLE S12
PIXEL-LEVEL CONGESTION INTERVALS ON CIRCUITNET-N14 (ID PROTOCOL): THE PER-PIXEL MISCOVERAGE BUDGET IS MET WHILE MOST CONGESTED TILES (TILES WITH $o_g > 10^{-3}$) REMAIN UNCOVERED.

| method | pixel miscov. | miscov. on congested tiles | width |
|---|---|---|---|
| $\alpha = 0.1$ | | | |
| CRC, $\mu \pm \lambda$ | 0.095 [0.086,0.105] | 0.632 [0.610,0.654] | 1.37 |
| CRC, $\mu \pm \lambda\sigma$ | 0.094 [0.089,0.101] | 0.675 [0.665,0.686] | 0.51 |
| Gaussian $\mu \pm z\sigma$ | 0.036 [0.035,0.038] | 0.354 [0.348,0.360] | 0.95 |
| $\alpha = 0.2$ | | | |
| CRC, $\mu \pm \lambda$ | 0.194 [0.181,0.208] | 0.849 [0.839,0.858] | 0.79 |
| CRC, $\mu \pm \lambda\sigma$ | 0.188 [0.182,0.205] | 0.797 [0.792,0.805] | 0.36 |
| Gaussian $\mu \pm z\sigma$ | 0.052 [0.050,0.054] | 0.489 [0.483,0.494] | 0.75 |

TABLE S13
DOOMED-RUN ABORT ON MINIFLOW: LABEL-CONDITIONAL CALIBRATION (“OURS”) KEEPS THE MEAN FAR WITHIN EACH BUDGET; A THRESHOLD ON CALIBRATED PROBABILITIES (LOWER PART) STAYS FAR BELOW IT, SO ITS FAR DOES NOT TRACK $\alpha$.

| stage | rule | FAR [95% band] | abort recall | downstream saved | total saved | wasted |
|---|---|---|---|---|---|---|
| S2 | ours, $\alpha = 0.05$ | 0.034 [0.000,0.120] | 0.787 | 0.203 | 0.081 | 0.006 |
| S2 | ours, $\alpha = 0.10$ | 0.088 [0.017,0.203] | 0.878 | 0.246 | 0.098 | 0.024 |
| S2 | ours, $\alpha = 0.20$ | 0.190 [0.081,0.329] | 0.926 | 0.289 | 0.115 | 0.092 |
| S2 | joint-loss CRC, $\alpha = 0.10$ | 0.257 [0.125,0.434] | 0.942 | 0.308 | 0.123 | 0.141 |
| S2 | threshold 0.5 | 0.116 [0.086,0.147] | 0.909 | 0.258 | 0.103 | 0.026 |
| S4 | ours, $\alpha = 0.05$ | 0.032 [0.000,0.107] | 0.773 | 0.643 | 0.038 | 0.006 |
| S4 | ours, $\alpha = 0.10$ | 0.084 [0.014,0.196] | 0.869 | 0.700 | 0.041 | 0.023 |
| S4 | ours, $\alpha = 0.20$ | 0.186 [0.083,0.332] | 0.925 | 0.731 | 0.043 | 0.090 |
| S4 | joint-loss CRC, $\alpha = 0.10$ | 0.257 [0.120,0.443] | 0.945 | 0.741 | 0.044 | 0.132 |
| S4 | threshold 0.5 | 0.113 [0.085,0.141] | 0.902 | 0.719 | 0.043 | 0.037 |
| *Calibrated-probability threshold in the style of Gunter et al. (rerun with current library versions; FAR without band)* | | | | | | |
| S2 | Platt, $\hat{P} \geq 1 - \alpha$, $\alpha = 0.05$ | 0.009 | 0.712 | 0.167 | 0.067 | 0.001 |
| S2 | Platt, $\hat{P} \geq 1 - \alpha$, $\alpha = 0.10$ | 0.015 | 0.757 | 0.185 | 0.074 | 0.002 |
| S2 | Platt, $\hat{P} \geq 1 - \alpha$, $\alpha = 0.20$ | 0.030 | 0.808 | 0.210 | 0.084 | 0.005 |
| S2 | isotonic, $\hat{P} \geq 1 - \alpha$, $\alpha = 0.05$ | 0.021 | 0.752 | 0.186 | 0.074 | 0.003 |
| S2 | isotonic, $\hat{P} \geq 1 - \alpha$, $\alpha = 0.10$ | 0.030 | 0.785 | 0.200 | 0.080 | 0.005 |
| S2 | isotonic, $\hat{P} \geq 1 - \alpha$, $\alpha = 0.20$ | 0.052 | 0.832 | 0.222 | 0.088 | 0.010 |
| S2 | Platt, $\hat{P} \geq 0.5$ | 0.126 | 0.904 | 0.262 | 0.105 | 0.043 |
| S2 | isotonic, $\hat{P} \geq 0.5$ | 0.140 | 0.903 | 0.266 | 0.106 | 0.057 |
| S4 | Platt, $\hat{P} \geq 1 - \alpha$, $\alpha = 0.05$ | 0.010 | 0.704 | 0.600 | 0.036 | 0.002 |
| S4 | Platt, $\hat{P} \geq 1 - \alpha$, $\alpha = 0.10$ | 0.019 | 0.756 | 0.633 | 0.037 | 0.004 |
| S4 | Platt, $\hat{P} \geq 1 - \alpha$, $\alpha = 0.20$ | 0.032 | 0.807 | 0.666 | 0.039 | 0.006 |
| S4 | isotonic, $\hat{P} \geq 1 - \alpha$, $\alpha = 0.05$ | 0.021 | 0.743 | 0.625 | 0.037 | 0.005 |
| S4 | isotonic, $\hat{P} \geq 1 - \alpha$, $\alpha = 0.10$ | 0.032 | 0.775 | 0.645 | 0.038 | 0.007 |
| S4 | isotonic, $\hat{P} \geq 1 - \alpha$, $\alpha = 0.20$ | 0.051 | 0.826 | 0.676 | 0.040 | 0.013 |
| S4 | Platt, $\hat{P} \geq 0.5$ | 0.123 | 0.898 | 0.716 | 0.042 | 0.048 |
| S4 | isotonic, $\hat{P} \geq 0.5$ | 0.149 | 0.905 | 0.720 | 0.043 | 0.066 |

Doomed: more than 20 hotspot GCells. S2, S4: decision after global and after detailed placement. FAR: $\Pr\{\text{abort} \mid \text{good}\}$; abort recall: $\Pr\{\text{abort} \mid \text{doomed}\}$. Time fractions are of downstream CPU time (stages after the decision) and of total flow time; “wasted” is the full cost of falsely aborted runs. Lower part: $\hat{P}$ is the doom probability after Platt or isotonic calibration on the calibration runs of each split; abort if $\hat{P} \geq 1 - \alpha$ or $\hat{P} \geq 0.5$. Computed with scikit-learn 1.7.2 and NumPy 2.3.4, which shift the upper-part rules slightly when rerun (Section S6-C); split bands were not exported.

TABLE S14
BASE-PREDICTOR QUALITY ON CIRCUITNET-N14 EVALUATION SAMPLES (SEED-0 MODELS): WITHIN-FAMILY $R^2$ IS LOW OR NEGATIVE, AND THE SCALAR ERROR GROWS SHARPLY ON HELD-OUT FAMILIES.

| protocol | family | $n$ | MAE / $R^2$ GR | MAE / $R^2$ DRC | AUC cong. | AUC DRC |
|---|---|---|---|---|---|---|
| ID | VL | 38 | 0.68 / -4.61 | 1.87 / -0.10 | 0.826 | 0.612 |
| ID | VS | 48 | 0.43 / -0.30 | 1.11 / -0.13 | 0.846 | 0.503 |
| ID | NV | 48 | 0.33 / -0.53 | 2.22 / -1.44 | 0.839 | 0.878 |
| ID | OC | 48 | 0.59 / 0.36 | 1.57 / -0.10 | 0.798 | 0.387 |
| ID | ZR | 1722 | 0.28 / 0.69 | 1.36 / -0.01 | 0.902 | 0.865 |
| IDsample | VL | 37 | 0.80 / -6.12 | 1.89 / -0.14 | 0.826 | 0.621 |
| IDsample | VS | 48 | 0.38 / -0.40 | 0.95 / -0.25 | 0.841 | 0.523 |
| IDsample | NV | 48 | 0.53 / -1.62 | 2.72 / -0.50 | 0.838 | 0.863 |
| IDsample | OC | 48 | 0.47 / 0.46 | 0.99 / -0.04 | 0.786 | 0.475 |
| IDsample | ZR | 1728 | 0.28 / 0.68 | 1.40 / -0.02 | 0.893 | 0.853 |
| LOFO Vortex-large | VL | 74 | 2.67 / -50.13 | 2.82 / -1.51 | 0.819 | 0.630 |
| LOFO Vortex-small | VS | 96 | 0.62 / -2.16 | 1.38 / -0.89 | 0.840 | 0.493 |
| LOFO nvdla-small | NV | 96 | 1.30 / -12.92 | 4.83 / -5.56 | 0.834 | 0.860 |
| LOFO openc910-1 | OC | 96 | 2.27 / -7.23 | 1.41 / -0.02 | 0.770 | 0.443 |
| LOFO zero-riscy | ZR | 3456 | 1.64 / -6.72 | 2.10 / -0.49 | 0.854 | 0.743 |

MAE and $R^2$ are within-family values for log(1+total GR overflow) and log(1+total DRC); AUCs are pixel-level. IDsample is the sample-level protocol.

## S8. Extended Related Work

This section adds to Section II the works that the main paper omits for space; it does not repeat the discussion there.

*a) Learned predictors in physical design:* Besides RouteNet [9], which predicts design-rule-check (DRC) hotspots, the Net2 estimators of net length and timing before placement [21], [22], the sub-10 nm DRV predictor of Liang *et al.* [23] and the CircuitNet datasets [24], [25] discussed in Section II, congestion has also been predicted on graphs, by CongestionNet [19] and LHNN [20]. Like the works covered by the surveys [26], [27] and the analysis of graph neural networks for EDA [28] cited in Section II, these predictors are evaluated by point metrics and carry no finite-sample guarantee.

*b) Uncertainty quantification and conformal prediction in design automation:* An example of the Bayesian uncertainty estimates used in EDA is Gaussian-process confidence for lithography hotspot detection [29]; like our baselines (deep ensembles [12], MC dropout [13] and likelihood heads [10], [11]), it carries no finite-sample guarantee. Of the conformal applications listed in Section II, the minimum-operating-voltage predictor of [30] handles process-variation shift by calibrating on a few additional chips, the hardware-Trojan work [31] places Mondrian predictors around the detectors, the metrology study [32] works from scanning-electron-microscope images, and [33] and [34] use conformal intervals for circuit-level performance prediction and a conformal filter in architecture search.

*c) Clustered data and leakage:* Split CP originates in the inductive confidence machines of Papadopoulos *et al.* [35]; Angelopoulos and Bates [36] give a tutorial introduction to it and to its variants [1]–[3], [7], [37]. The hierarchical [5], [38], grouped-split [39] and non-exchangeable [40], [41] works on which Propositions 1–3 build are discussed in Section II.

*d) Tool noise and labels that are distributions:* Building on the inherent-noise measurements of Kahng and Mantik [42], Chan *et al.* [43] showed that such noise sets a floor under the accuracy of interconnect prediction, the counterpart of the nuisance floor $h_{0.9}$ of Section VI-C. The works on non-deterministic engines [17], [44], [45], on noisy-label conformal prediction [46], on Monte Carlo CP [47], on repeated measurements [38] and on tolerance regions [18] are compared with label-distribution coverage in Section II. The target is also unrelated to distributional conformal prediction [48], which builds conformity scores from an estimated conditional distribution of a single label.

*e) Calibration-conditional guarantees, tolerance intervals and flow tuning:* Theorem 1, like split CP, is marginal over the calibration set. Training-conditional (PAC-type) statements, which hold with high probability over the calibration set, are studied by Vovk [3]; Section VI-C5 gives the corresponding statement for the fourteen ORFS units. In classical statistics, a $\beta$-content tolerance interval for a new group under a one-way random-effects model is the parametric counterpart of label-distribution coverage for a new design; DC needs no distributional model and pays with $M$ draws per unit and enough units. Flow tuning, the subject of METRICS2.1 [45], compares configurations through QoR metrics; Section VI-C3 shows that, for timing and DRV labels, most single-run differences between configurations lie within the nuisance range.

*f) Risk control and early termination:* Section II discusses the risk-control methods [4], [49] and the early-termination work [26], [50]–[53] in full. Of these, the confidence-calibration approach of Gunter *et al.* [51] is the closest alternative to our abort rule; Table S13 compares our rule with a threshold on calibrated probabilities in its style.

## S9. Reproducibility

The artifact contains the MiniFlow flow and its drivers, the CNN trainer, the conformal library, the experiment drivers and the per-split results. One script regenerates every CircuitNet and MiniFlow table, figure and in-text number from the per-split results, and a second does the same for the ORFS results from the merged per-run metrics. A third recomputes, from the saved predictions, the stored label draws and the per-run metrics, the unit-level coverage values, the MiniFlow content rates on the per-unit and single-input bases, the share of the thread count in the MiniFlow label spread and the WNS spread in units of the period. The ORFS runs were produced at commit `eda8e552974d47a12616294dddf4012d892548d3` [16], with the perturbation factors seeded by design name. The exported per-run tables carry, for every run, the OpenROAD version and, where the synthesis log prints one, the Yosys version, read from the run's logs, and the ORFS commit, which is mapped from the OpenROAD build because the logs do not print it.

## S10. Further Threats to Validity

This section details Section VIII.

*Internal validity.* All CircuitNet tables use the seed-0 CNN of each protocol; Section S4-C gives the spread over training seeds for the interval results, and the hotspot-set and leakage results rest on one model each. In Table S3, the cluster column uses CNNs retrained on the cluster-level split, so its difference from the twin-pair columns mixes the effect of the unit with that of retraining; the decomposition into fresh and leaked samples uses one set of models and is free of this confound. The MiniFlow A and B draws use the same seed lists for every instance. The ORFS analysis reads the merged table of per-run metrics assembled from the metrics file of each run, not the run directories, and the thread-count repeats and the time-out are taken from the run records.

*Construct validity.* Congestion hotspots are tiles with mean overflow above $10^{-3}$, DRC hotspots are $4 \times 4$ tile blocks with any DRC violation, and a MiniFlow run is doomed above 20 hotspot GCells. The content of a MiniFlow test interval is estimated from 20 independent draws; the estimate is noisy near $\pi = \tau$, which biases the $\tau$-content rate in both directions by a small

amount. On ORFS the 0.9-content set of 17 draws is the 16th order statistic. The CircuitNet tables have not been regenerated on the unit basis. On MiniFlow, the other draw counts, the score ablation, the noise-dominated regime and the plug-in rule are reported per instance; the per-unit rates of DC are empirical, since its certificate is a statement per input. In units of the clock period the s.d. of WNS (0.34–2.7 % over the fourteen designs) is of the same order as the CV of routed wirelength (0.20–4.8 %); WNS is distribution-valued because that spread is large against the slack and against the effect of a flow knob.

*External validity.* Because CircuitNet-N14 has no multi-draw labels, label-distribution coverage cannot be studied on it. Near-duplicate placements, such as configurations that differ in one knob, remain in different units, so exchangeability holds only to the extent that they are as dissimilar as fresh designs; our companion audit [8] shows that a perceptual threshold merges the 1484 input classes into 1333 clusters at cosine 0.99. MiniFlow uses a NanGate45-inspired library; its units are placements of only nine designs and its splits are random over placements, and no leave-one-design-out MiniFlow protocol was run. The ORFS evidence establishes the label distributions, the duplicate units, the per-design and new-design coverage failures and the run budget of DC, and it extends to the certificate of Theorem 1 end to end on fourteen designs, checked on 186 fresh runs of eight of them, which test the within-unit step on these calibration units and the new-design statement only through the leave-one-design-out check (Section S5). Closed-loop use of the hotspot sets for cell inflation and of the abort rule in a regression farm remains open.


\end{document}